\documentclass[12pt]{article}
\usepackage{natbib}
\usepackage{amsmath}
\usepackage{amsthm}
\usepackage{amssymb}
\usepackage{bbm}
\usepackage{dsfont}

\usepackage{graphicx}
\usepackage{sidecap}
\usepackage{subcaption}
\usepackage{caption}
\usepackage{comment}
\usepackage{float}
\usepackage{pdflscape}

\usepackage{tikz}
\usepackage{pgf, pgfplots}
\pgfplotsset{compat=1.17} 
\usepackage{xcolor}
\usetikzlibrary{arrows}
\usetikzlibrary{calc}
\usetikzlibrary{positioning}
\usetikzlibrary{automata}
\usetikzlibrary{shapes}
\usetikzlibrary{shapes.geometric}
\usetikzlibrary{decorations.markings}

\usepackage{rotating}
\usepackage{array}
\usepackage{multirow}
\usepackage{booktabs}
\usepackage{threeparttable}
\usepackage{tabularx}
\usepackage{longtable}
\usepackage{tablefootnote}

\usepackage{setspace}
\usepackage{fullpage}
\usepackage{pdfpages}
\usepackage{import}
\usepackage{hyperref}
\usepackage{cleveref}
\hypersetup{
    colorlinks=true,
    linkcolor=blue,
    citecolor=blue,
    urlcolor=blue
}

\usepackage[T1]{fontenc}
\usepackage[utf8]{inputenc}
\usepackage{lmodern}

\newtheorem*{thm*}{Theorem}
\newtheorem{prop}{Proposition}
\newtheorem*{prop*}{Proposition}

\newtheorem*{lem*}{Lemma}

\newtheorem{rem}{Remark} 
\newtheorem*{rem*}{Remark} 

\newtheorem{ass}{Assumption}

\definecolor{green}{HTML}{51A351}
\definecolor{myblue}{HTML}{2F96B4}
\definecolor{gray}{HTML}{BCBCBC}

\newcommand{\tabdash}{--}

\newcolumntype{L}[1]{>{\raggedright\arraybackslash}p{#1}}

\newcolumntype{C}[1]{>{\centering\arraybackslash}p{#1}}

\title{Rights à la Carte} 
\author{Toke Aidt \and Margarita Gatsou \and Alastair Langtry \and Timo Wochner\footnote{TA: University of Cambridge and Jesus College, MG: LMU Munich, AL: University of Bristol, TW: ETH Zurich. We are grateful to Jean Paul Carvalho, Matthew Elliott, Lukas Freund, Mark Gradstein, Gilat Levy, Marcel Schlepper, Julia Shvets, Uwe Sunde, Ronny Razin, Lukas Rosenberger, Gerrit Meyerheim, Nicola Persico, Niklas Potrafke, David Weil, Stephane Wolton, and Alfred Zhang for insightful comments and discussions, and to seminar participants at the University of Cambridge, LMU Munich, the LSE Young Theorists Conference, the Silvaplana Workshop on Political Economy, and the 2026 European Meeting of the Econometric Society.}}

\date{
\today
\\[4mm]
}

\begin{document}

\maketitle
\onehalfspacing
%\doublespacing
\begin{abstract}
\singlespacing
This paper examines when and why ruling elites grant property rights separately from political rights. Our theory shows that such `unbundling' %--- separation of property rights extensions from political rights extensions --- 
can arise from the elite's fiscal incentives. When non-elites anticipate expropriation, they do not invest. Extending property rights to part of the non-elite can commit the elite to shift from expropriation to taxation and public good provision.
%can make expropriation sufficiently unattractive that the elite credibly stop expropriating and switch to taxation and public good provision. 
%This switch induces investment by all agents---even by those who remain without formal protection. Property-rights reform can therefore generate broad investment incentives without democratisation. 
This induces investment by all agents---even by those who remain without formal protection---without requiring democratisation.
A bundled reform, combining property rights with political rights, can also achieve this, but unbundling is more attractive for the elite when public goods are costly. %Empirically, cross-country event-study patterns are consistent with the model's mechanism, 
Consistent with the theory, cross-country event studies show that property-rights reforms are followed by increases in taxation and public-good provision, and case studies of women's rights in England and the United States and of economic reform in China illustrate the historical relevance of unbundling.%the importance of unbundling of economic and political rights historically.
\vspace{0.75cm}
\thispagestyle{empty}

\end{abstract}

\newpage
\setcounter{page}{1}

\begin{flushright}
\begin{minipage}{0.7\textwidth}
\itshape
``When people find themselves every moment in danger of being robbed of all they possess, they have no motive to be industrious.''

\vspace{0.5em}
\raggedleft
\upshape --- Adam Smith, \textit{Lectures on Jurisprudence} (1763–-64) %\footnotemark
\end{minipage}
\end{flushright}
%\footnotetext{\citealp[LJ(B), p.~522]{smith1978jurisprudence}.}

\section{Introduction}
Economic and political life is structured by the institutions that define rights, constrain behaviour, and shape incentives. In Douglass North's classic formulation, institutions are the “rules of the game”: the formal and informal constraints that govern human interaction \citep{north1981structure}. A large literature, including the seminal work by \citet{engerman2002factor}, \citet{NorthWallisWeingast2009Violence}, and \citet{acemoglu2012nations}, builds on this insight by characterising institutional orders in terms of bundles of political and economic rights that determine who can participate, own, contract, organise, and exercise power. Yet, throughout history, elites have often extended these rights incrementally rather than as a bundle.

\begin{figure}[ht!]
    \centering
        \caption{Co-occurrence of Property and Political Rights Extensions}
    \includegraphics[width=\linewidth]{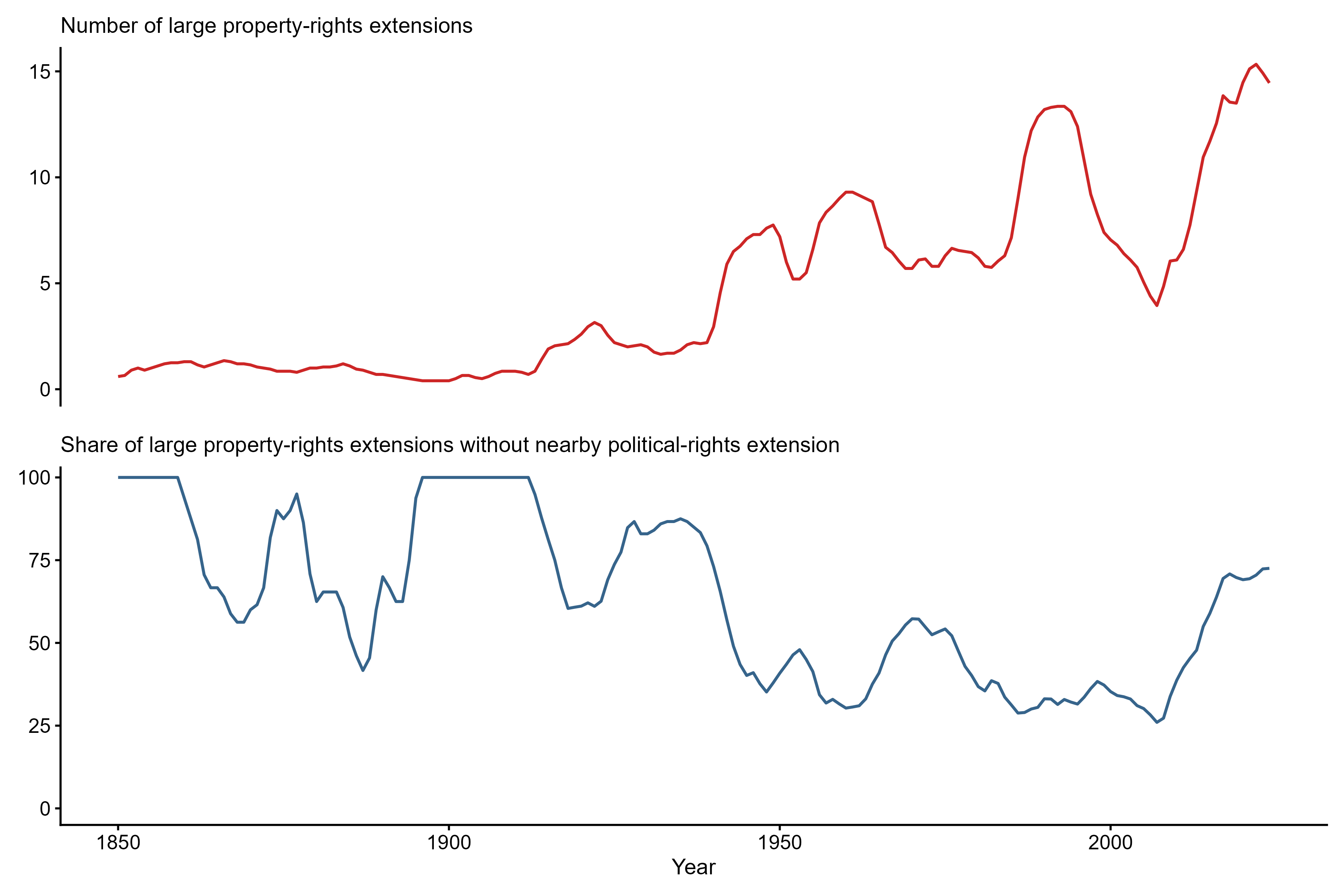}
    \label{fig:mot_figure_new}
    \justify
    \vspace{-0.75cm}\footnotesize{{\emph{Note}: The red line in the top panel plots the number of countries experiencing a large year-on-year increase in property rights, smoothed using a ten-year centred moving average. The blue line in the bottom panel plots the share of those extensions not accompanied by a large increase in political rights within five years before or after the reform year, also smoothed using a ten-year centred moving average. We classify year-on-year changes as `large' if they are at least one SD above the mean of the distribution. Property rights are measured using the V-Dem index. Political rights are measured as the product of the V-Dem suffrage share and the Clean Elections Index. %, which captures the extent to which elections are free from fraud, intimidation, vote buying, irregularities, and electoral violence. 
    The sample covers 175 countries over up to 174 years. For data details, see Appendix \ref{sec:AppB}.}}
\end{figure}

This paper studies one important form of institutional unbundling: the extension of economic rights separate from the extension of political rights. Figure \ref{fig:mot_figure_new} documents the prevalence of this pattern across countries from 1850 to 2024, by plotting the frequency of major property-rights reforms and the share of these reforms not accompanied by political liberalisation. Two stylised facts stand out from these data. First, major property-rights reforms occurred regularly throughout the sample period, with their frequency increasing substantially after World War II.
Second, property-rights reforms are often adopted within existing political structures, rather than being bundled with political-rights reforms. Indeed, up to World War II, more than three-quarters of all large property-rights reforms occurred in isolation from political-rights reforms, while in the post-war period about 45 percent of reforms were unbundled. This raises two important questions: why would a ruling elite choose to extend economic (property) rights to the non-elite without also granting political rights, and under which circumstances would they prefer to extend both rights as a bundle?

To answer these questions, we build a rational-choice model that highlights a novel channel through which it can be in the strict interest of a ruling elite to share property rights but not political rights with non-elite groups (an unbundled rights reform), while also explaining when the ruling elite will voluntarily share both property \textit{and} political rights with others (a bundled rights reform). The starting point is that secure (enforceable) property rights create incentives to invest \citep{north1973rise,besley1995property,field2005property}. Since the ruling elite benefits from the economic expansion generated by non-elite investment, it has an incentive to create institutions that encourage such investment. However, doing so is costly because property rights not only tie the elite's hands by limiting expropriation but also, to some extent, constrain taxation of those who get the rights. The elite would therefore prefer to protect the property rights of only a subset of the non-elite. The challenge is to credibly commit not to expropriate investments by agents without formal property-rights protection. The model shows that the fiscal incentive to shift away from expropriation towards tax-funded public good provision is central to understanding how this problem is resolved. Intuitively, new investment expands the tax base, but it will only be forthcoming if agents expect their investments not to be expropriated. Granting secure property rights to some non-elite agents encourages \textit{them} to invest, thereby expanding the tax base. This, in turn, enables greater provision of public goods. The resulting increase in the returns to public good provision tilts the elite's incentives away from expropriating investments made by non-elite agents \textit{without} property-rights protection --- taking a large share of a small pie --- and towards public good provision financed from an expanded tax base --- taking a smaller share of a larger pie. In short, the model demonstrates how securing the rights of \textit{some} agents can be sufficient to unlock investment by \textit{all} agents, including those who are not formally protected by these rights. This crowding-in effect is what gives the elite the incentive to extend rights to a subset of the non-elite while leaving many without \textit{de jure} protection.

In our model, a politically dominant elite choose whether to extend rights --- property and/or political rights --- to a subset of the non-elite and invest in state capacity, creating a bureaucracy that can raise tax revenue from non-elite groups used to fund public goods and/or a militia that can expropriate non-elite groups to fund elite rents. Agents are either elite (holding both rights), secure (holding only property rights), or insecure (holding neither). The elite first decide how many insecure agents to grant property and/or political rights. Property rights protect agents from expropriation and provide some protection against taxation (secure agents cannot be taxed as heavily as insecure agents), while political rights additionally give agents a say in choosing how to invest in state capacity and protect them more effectively from taxation (in the extreme, elite agents cannot be taxed). Second, all agents choose how much costly effort to invest in production. Third, the elite exercise their political rights and build state capacity: they allocate a fixed `budget' between a bureaucracy that collects taxes from the secure and insecure agents and provides public goods and a militia that expropriates income from the insecure to fund private rents for the elite. 

Initially, the elite invest exclusively in the militia and expropriate the insecure, who consequently refrain from investing. To unlock investment, the elite must credibly commit to a tax-and-spend bureaucracy rather than to the militia. The elite can do this in two ways: they can unbundle rights and extend property rights only, or they can bundle rights and extend both property and political rights to a subset of the non-elite. Both types of reform reduce the size of the insecure group and thereby make elite investment in the militia less attractive. A bundled extension additionally weakens the expropriation incentive because it expands the size of the elite and therefore dilutes the per capita share of expropriated income received by its members. 

Extending rights is, however, costly because agents who receive rights also become, to varying degrees, protected against taxation, thereby shrinking the tax base from which public goods can be funded. The elite's choice between an unbundled and a bundled rights reform reflects this trade-off. Unbundled reforms require granting rights to more agents, but the resulting loss of tax revenue per agent is smaller. Bundled reforms require extending rights to fewer agents but entail greater revenue losses per recipient because new elite members cannot be taxed.
We show that it is cheaper for the elite to unbundle rights and create a class of secure agents with property rights but no political rights when the difference between the maximum tax rates that can be levied on secure and insecure agents is small relative to the unit cost of providing public goods. When this difference is large, it is cheaper for the elite to adopt a bundled reform and avoid creating a separate class of secure agents. Consequently, an unbundled rights reform that creates a class of agents with property rights but no political rights is more likely when the unit cost of public goods is high and when secure and insecure agents can be levied similar tax rates. As the unit cost of public goods falls or tax evasion opportunities for agents with property rights widen (so they have to be taxed less), it becomes more likely that the elite will choose a bundled rights reform.

To assess the model's empirical relevance, we complement the theory with descriptive cross-country evidence and two case studies. First, a central feature of the model is that extensions of property rights are associated with a tax-and-spend bureaucracy regime: following property rights reforms, governments experience an increase in tax revenue and subsequently shift expenditure towards greater public good provision. Using a stacked event-study approach on a large cross-country panel covering the period from 1789 to 2024, we document precisely these patterns in the data. In addition, consistent with the model's prediction, we find that bundled reforms occur more often in states with greater fiscal capacity. Second, while the theory can also accommodate reforms that bundle property and political rights, its distinctive feature is that it can explain why property rights may be extended without political rights and that the motivation for this is to expand the economy by encouraging investment. We present two case studies that illustrate these possibilities. The first considers women's rights in the United States and England, while the second examines the evolution of economic and political rights in China. In both cases, property and other economic rights were extended without political rights, and the historical record suggests that expanding economic activity was an important motivation. Evidence from regressions using the staggered adoption of women's rights acts in the United States supports a key feature of our model, namely that stronger property rights foster economic activity. These pieces of evidence illustrate that key features of the model are present in important real-world episodes of rights expansion.

%%The rest of the paper is organised as follows. \Cref{sec:literature} discusses the related literature and places our contribution within it. \Cref{sec:model} sets out the model. \Cref{sec:results} shows when and why the elite chooses to extend property rights -- either on their own or alongside political rights -- and discusses how this depends on the primitives of the model. \Cref{sec:descriptive_evidence} presents descriptive evidence that  cross-country empirical patterns are consistent with the model's mechanism. \Cref{sec:case_study} presents the two case studies. \Cref{sec:conclusion} concludes with a discussion of how the model can be extended to accommodate identity groups and growth dynamics.

\section{Related Literature}\label{sec:literature}

This paper contributes to two main strands of literature. First, it contributes to the theoretical literature on endogenous political and property-rights institutions. The key question is how societies come to adopt institutions that protect property rights when those protections constrain politically powerful groups ex post. Most closely related to our work are \citet{Gradstein2004Governance,gradstein2007inequality} and \citet{cervellati2008hobbes}.\footnote{For other theories of endogenous property rights, see \citet{Skaperdas1992Cooperation} and \citet{GrossmanKim1995Swords}.} Like us, they treat property-rights protection as an endogenous political outcome. In \citet{gradstein2007inequality}, an autocratic elite faces a commitment problem: ex post rent seeking discourages investment. Democratisation solves this problem by transferring political power to middle-income groups that favour stronger property-rights protection. In contrast, our mechanism does not require democratisation. \citet{cervellati2008hobbes} also show that democratisation is not necessary for property-rights protection. Their theory distinguishes between political regimes (oligarchy and democracy) and economic institutions (with and without property-rights protection). Oligarchy can sustain secure property rights when it is the only regime capable of preventing expropriation and is therefore supported by all parties.\footnote{These theories focus on investment, but similar problems arise with respect to education and labour-market institutions when weak property rights discourage non-elites from investing in human capital or exerting effort \citep{bourguignon2000oligarchy,ashraf2025structural}.} Our mechanism differs in that selectively protecting some non-elites changes the elite's incentives to expropriate and thereby induces investment even by agents whose property rights remain formally unprotected.

A related theory of voluntary rights extension is developed by \citet{DoepkeTertilt2009}.\footnote{\citet{TertiltDoepkeHannuschMontenbruck2022} provide a broader discussion of the economics of women's rights, distinguishing between different dimensions of rights and examining their evolution over time.} They explain why men, who held political power, granted married women greater legal and economic rights long before extending the franchise. In their model, men trade off control over their wives against the benefits of improving their daughters' position and encouraging investment in human capital. As in our theory, those holding political power voluntarily extend economic rights without granting political rights, but their mechanism operates through intra-household incentives rather than the ruling elite's incentives to expropriate.

The question of commitment is also central to \citet{acemoglu2000did, acemoglu2006economic}, but in their theory of democratisation, it is the property rights of the elite, rather than those of the non-elite, that are threatened. Democracy serves as a commitment device for future redistribution, thereby pre-empting revolution and protecting the elite's property. Our theory instead focuses on protecting the property of non-elite agents, potentially without extending political rights. \citet{MukandRodrik2020} enrich the \citet{acemoglu2006economic} framework by unbundling `democracy' by distinguishing between political rights and civil rights. Our distinction is instead between political rights and the property rights of the non-elite, whose protection is central to generating broad-based investment incentives.
\citet{lizzeri2004did} emphasise a trade-off between targeted expropriation-cum-transfers and public goods that is also central to our theory. In their model, the elite voluntarily extend the franchise to overcome electoral incentives for targeted redistribution at the expense of public goods. In ours, the trade-off is central to making non-expropriation credible: extending property rights, with or without political rights, can induce a shift from expropriation towards public-good provision. 

A further distinction from existing theories of democratisation concerns the role of political preferences. In \citet{acemoglu2000did} and \citet{Boix2003}, franchise extension is driven by distributional conflict between the elite and the non-elite, while \citet{llavador2005partisan} emphasise conflicts within the elite over the policy preferences of newly enfranchised voters. We deliberately abstract from these channels by assuming that newly enfranchised agents share the policy preferences of the existing elite. Nevertheless, extending the franchise can be optimal because it provides a cost-effective way of making the commitment not to expropriate those without formal property rights credible. Since sharing political power is costly, the elite extend the franchise, if at all, only to the minimum number needed to achieve this commitment. Our theory thus identifies a rationale for limited franchise extension that does not rely on changes in the policy preferences represented in the political system.

Second, we contribute to the broader literature on the institutional foundations of long-run development, which has traditionally treated contracting institutions, protection against expropriation, and political institutions as a broad cluster \citep[e.g.,][]{north1973rise,north1981structure,acemoglu2001colonial}. \citet{acemoglu2005unbundling} show that these dimensions are conceptually and empirically distinct and that property-rights institutions, rather than contracting institutions, are the primary determinants of long-run development. We also emphasise the importance of unbundling institutions, but focus on the distinction between political and property rights, documenting that they are often introduced separately. Our theory shows that the elite can induce investment by all agents either by granting property rights to a relatively large subset of the non-elite or by extending a bundle of property and political rights to a smaller subset. Political rights \textit{per se} do not generate investment incentives without property-rights protection.\footnote{This is not inconsistent with evidence that democracy promotes economic growth \citep{papaioannou2008democratisation,acemoglu2019democracy}, since democracy can affect growth through other channels and political and property rights are often extended together.}

\section{Model}\label{sec:model}
In this section, we develop a theory of why the elite extend property rights and when they also choose to share political power. We focus on how granting rights to some members of the non-elite can make a commitment not to expropriate the rest credible.

\paragraph{Agents and endowments.} There is a unit mass of agents, with typical agent $j$. Each $j$ \emph{invests} $I_j \in [0,1]$ units of effort, which yields \emph{income} $Y_j = A \, I_j + M$, with baseline income $M>0$ and productivity of investment $A > 1$.\footnote{The baseline income $M$ represents the income that agents receive regardless of their effort. It gives the elite something to expropriate regardless of an agent's investment choices.} The economy has three groups of agents, which we call \emph{elite}, \emph{secure} and \emph{insecure}, respectively. In an abuse of notation, we use $e,s$  and $d$, respectively, to refer to typical agents in each of these groups.
Initially, a fraction $E^0 \in (0,1)$ of agents are elite, none are secure agents, and a fraction $1 - E^0$ are insecure.\footnote{The fraction of initially secure agents, $S^0$, is therefore zero. This is for convenience. The insights would not be changed with any $E^0 > 0, S^0 \geq 0$ such that $E^0 + S^0 < 1$. The fraction of insecure agents would then be $1 - E^0 - S^0$.} 

\paragraph{Rights and taxes.} Elite agents have property rights and political rights. Secure agents have property rights only. Insecure agents have neither. Property rights protect agents from outright expropriation. Political rights let agents (i) decide on how state capacity should be divided between a tax-and-spend bureaucracy that collects taxes and provides public goods and a militia that expropriates the income of the insecure non-elite without protected property rights, and (ii) share in any expropriated income. For simplicity, we assume that all agents with political rights get an equal share of any expropriated income.\footnote{It would be straightforward to relax this, and allow an exogenous sharing rule. This would require that the vote for choosing policy is by majority rule, rather than unanimous.}

Additionally, rights affect the maximum tax rate that can be imposed on an agent. For insecure agents with no rights, the maximum tax rate is $\tau_d$. For the secure and the elite, the maximum tax rates are $\tau_s$ and $\tau_e$, respectively, with $\tau_e<\tau_s<\tau_d$. This captures, in a stylised way, the idea that the deadweight loss is a convex function of the tax rate. Below the maximum feasible tax rate, there is no deadweight loss; once the maximum is exceeded, the marginal deadweight loss becomes infinite. The different maximum tax rates reflect systematic differences in substitution and tax-evasion possibilities across the three types of agents. Agents with more rights can use these rights to avoid or evade taxation at lower cost, which reduces the point at which the marginal deadweight cost of taxing them becomes infinite.\footnote{Here, we treat these maximum feasible tax rates as exogenous. It would be straightforward to micro-found them by adding an evasion decision as a fourth stage of the game, following the elite's choice of taxation in stage three. \citet{acemoglu2000did} provide such a micro-foundation, but, unlike them, we allow tax rates to differ across groups.} For convenience, we assume that the  elite agents' maximum rate is zero, i.e., $\tau_e=0$.

\paragraph{Timing and decisions.} 
\emph{Stage one.} The elite agents vote on whether to grant elite status or secure status to insecure agents. The initial elite acts collectively to choose $E \in [E^0, 1]$ and $S \in [0,1 - E^0]$ as if they were the pivotal voter, subject to $E + S \leq 1$ (the fraction of insecure agents, $D$, is implied by this choice). We assume the elite breaks indifference in favour of granting more rights.\footnote{When indifferent between two rights allocations in stage one, the initial elite chooses the allocation with the larger $E$; if the two allocations have the same $E$, it chooses the allocation with the larger $S$. Because all members of the initial elite have identical preferences, sincere voting---with each voter acting as if pivotal---would produce unanimous choices. So treating the initial elite as a collective decision-maker suppresses an inessential voting game.} Insecure agents are selected uniformly at random to gain elite/secure status.

\emph{Stage two.} All agents simultaneously choose their effort investment $I_j \in [0,1]$. 

\emph{Stage three.} The current elite vote sincerely on how to allocate a fixed amount of state capacity between a \emph{bureaucracy} and a \emph{militia}.\footnote{\citet{besley2011pillars} focus on the intertemporal dimension of state-capacity investment and the risk that future governments, with policy preferences different from those of the current government, may misuse the capacity that has been created. This risk does not arise in our model. Instead, we focus on different types of state capacity designed for different purposes and used for those purposes by the current government. Sincere voting assumes agents vote as if they are pivotal, and rules out equilibria in weakly dominated strategies.} The bureaucracy collects taxes and spends that tax revenue on providing public goods. Public goods are produced with a linear production technology. Formally, $x$ units of tax revenue generate $G x$ units of the public good, with  $G > 0$.  The militia expropriates those without property rights and gives any expropriated income to the elite, who share it equally among themselves. Formally, the elite choose to devote a fraction $B \in [0,1]$ of state capacity to a bureaucracy and $(1-B)$ to a militia. The elite also choose tax rates $t_{s} \in [0, \tau_s]$ and $t_{d} \in [0,\tau_d]$ for the bureaucracy to levy on the secure and insecure agents, respectively. We assume elite agents resolve indifferences in favour of allocating state capacity to the bureaucracy.\footnote{If this tie-breaking rule would prevent an equilibrium from existing, we instead resolve indifferences in a way that ensures existence.}

\paragraph{Payoffs.} Agents care only about their own material payoffs. All agents of a given type are identical, so we index payoffs by type. The payoffs are: 
\begin{align}\label{eq:prefs}
    \Pi_d &= - I_d + G \cdot \text{tax} + B (1 - t_d) Y_d  \\
    \Pi_s &= - I_s + G \cdot \text{tax} + (1 - B t_s) Y_s  \\
    \Pi_e &= - I_e + G \cdot \text{tax} + Y_e + (1-B) D Y_d \frac{1}{E}
\end{align}
where $\text{tax} = B (D \, t_{d} \, Y_{d} + S \, t_{s} \,  Y_{s})$. Recall that $E,S,D$ are the fractions of elite, secure, and insecure agents, respectively, and that expropriated income is divided evenly among the elite.

\paragraph{The Game.} The game is one of complete information. We look for Pure Strategy Subgame Perfect Nash Equilibria (\emph{equilibria}, for convenience), and solve by Backwards Induction.

\paragraph{Two simplifying assumptions.}
First, we assume that $\tau_{d} < 1 - \frac{1}{A}$. This is sufficient to ensure that all agents have incentives to invest \emph{if} they are certain the elite will provide public goods, rather than expropriating them. Second, we assume that $E^0 < \frac{1}{G \tau_d}$. This ensures that the elite prefer to expropriate in the third stage and devote the entire state capacity budget to the militia if they did not extend property rights in the first stage. 

\begin{ass}\label{ass}
    (i) $\tau_{d} < 1 - \frac{1}{A}$ and (ii) $E^0 < \frac{1}{G \tau_d}$
\end{ass}

\noindent We maintain this assumption throughout and will not restate it for each result. Dropping either part of the assumption is straightforward, but creates cases with no additional insights. 
\section{Results}\label{sec:results}
In the third stage, when the elite vote on how to allocate a state-capacity budget of 1 between the tax-and-spend bureaucracy ($B$) and the militia ($1-B$), the group sizes $(E,S,D)$, as well as investments and hence incomes $(Y_e,Y_s,Y_d)$, are fixed. The payoff of a member of the elite is $
\Pi_e = -I_e + Y_e + B \, G (D t_d Y_d + S t_s Y_s) + \tfrac{D}{E} (1-B) Y_d.$
It is immediate that the elite will unanimously request that the bureaucracy collects the highest possible tax rates, so that $t_d^* = \tau_d$ and $t_s^* = \tau_s$. We also note that $\Pi_e$ is linear in $B$ and that $B^* = 1$ if $\tfrac{d \Pi_e}{d B} \geq 0$ and $B^* = 0$ otherwise. Thus, the elite voters will allocate the entire state capacity budget  to the bureaucracy ($B^* = 1$) and eliminate the militia if and only if
\begin{align}\label{eq:choose_PG}
    G \cdot (D \, \tau_{d} \, Y_{d} + S \, \tau_{s} \, Y_{s}) \geq   \tfrac{D}{E} Y_d.
\end{align}
\noindent Insecure agents anticipate this and therefore invest in the second stage so long as condition \eqref{eq:choose_PG} is satisfied.\footnote{Note that the insecure agents' investment choices may determine whether or not this condition is satisfied. In such a case, the insecure agents will invest as much as they can subject to condition \eqref{eq:choose_PG} not being violated. This can lead to an interior investment choice (strictly between $0$ and $1$).}
This ensures that state capacity will be used to provide tax-funded public goods in the third stage. Agents with property rights --- the secure and the elite --- invest regardless, as their rights protect them directly from expropriation.  It is only the insecure agents' investments that depend on the choice of the elite.

At the initial allocation of rights ($E^0$ elite agents, no secure agents, and $1-E^0$ insecure agents), condition \eqref{eq:choose_PG} is not satisfied.\footnote{This follows from the assumption that $E^0<1/(G\tau_d)$.} Consequently, the elite choose to build a strong militia ($B^*=0$) and expropriate all income, and the insecure agents, anticipating this, do not invest. While the elite expropriate the entire pie, the pie is small. Extending rights can allow the elite to credibly commit not to expropriate anyone and instead build a bureaucracy to provide public goods funded by taxation of a larger pie. Granting property rights to some agents means that the elite cannot expropriate them and so makes expropriation less attractive overall --- simply because fewer agents can be expropriated. Granting political rights additionally makes expropriation less attractive by forcing the initial elite to share expropriated income with all those who have political rights.

A strategic expansion of rights can therefore effectively commit the elite to taxation and public good provision rather than expropriation. In turn, this induces investment by everyone, including the insecure --- increasing the size of the pie and, therefore, the tax revenue available to fund public goods. This gives the elite a reason to switch from using state capacity for expropriation to using it for public good provision, but any strategic expansion of rights is costly. This is because agents with more rights cannot be taxed as heavily. The elite will therefore never extend rights by more than is needed to credibly commit to devote all state capacity to public good provision and unlock investment by the insecure, i.e., to satisfy condition \eqref{eq:choose_PG}. We can summarise this as: 

\begin{rem}\label{rem:1} 
    In any equilibrium, the elite either choose $(E^*,S^*)$ such that condition \eqref{eq:choose_PG} holds with equality, or they preserve the status quo and choose not to extend any rights, i.e., $(E^*,S^*) = (E^0,0)$. 
\end{rem}

\medskip

\noindent Suppose that the elite want to commit to public good provision ($B^*=1)$. They must strategically extend rights to achieve this. There are many different ways to do so: any combination of $(E,S)$ that satisfies condition \eqref{eq:choose_PG} will work. We can define the `rights exchange rate', $\underline{S}(E) $, as the minimum value of $S \ge 0$ that, for a given value of $E \ge E^0$, satisfies condition \eqref{eq:choose_PG} when the insecure agents invest in stage 2.\footnote{The precise expression for the rights exchange rate is defined in equation \eqref{eq:S_lower_bound} in Appendix \ref{sec:proof}.} In short, this exchange rate tells us how much smaller the secure group can be if the elite group is expanded marginally while still allowing the elite to commit to public good provision. When designing the optimal rights extension, the elite consider the following trade-off. On the one hand, moving `one agent' from the insecure group to the elite (and providing both political and property rights to that individual) entails a direct revenue loss (proportional to $\tau_d$ because elite agents cannot be taxed). On the other hand, there is an indirect revenue gain arising from the fact that some agents can be moved out of the secure group and back into the insecure group without violating condition (\ref{eq:choose_PG}). The revenue gain is proportional to $\tau_d-\tau_s$ times the rights exchange rate, which captures how easy or difficult it is to swap individuals between the elite and the secure group while still achieving commitment to public good provision. If the benefit is larger than the cost, it is optimal for the elite to commit by extending rights as a bundle of political and property rights; if not, it is optimal to unbundle rights and extend only property rights and create a group of secure agents. This is formalised in the next proposition.

\begin{prop}\label{prop:1} %[Bundled vs Unbundled Rights]
    If $(\tau_d - \tau_s) < \frac{1}{G}$, then the elite never extend political rights ($E^* = E^0$). If $(\tau_d - \tau_s) \geq \frac{1}{G}$, then the elite never extend property rights alone ($S^* = 0$).
\end{prop}
\begin{proof}
    See Appendix \ref{sec:proof}.
\end{proof}
\medskip

\noindent In equilibrium, if the elite want to create an institutional environment with commitment, then their choice is a simple binary one between an \emph{unbundled} and a \emph{bundled} rights extension. First, they can unbundle rights and extend only property rights (i.e., keep $E^* = E^0$). The cost of this approach is that secure agents (with property rights) cannot be taxed as much as insecure agents. Second, they can bundle rights and extend property and political rights together (i.e., set $S^* = 0$). The cost of this approach is that creating new elite agents with `full' rights (both property and political) means that they cannot be taxed at all to fund public goods. However, this second approach provides a `stronger commitment' against expropriation --- because adding agents to the elite dilutes the share of expropriated income that each initial member of the elite would receive were they to choose expropriation (this is captured by the size of the rights exchange rate). 

Proposition \ref{prop:1} shows how this binary choice between extending property rights alone or bundling them with political rights is governed by the fiscal technology --- the rates at which the secure and the insecure can be taxed ($\tau_d$ and $\tau_s$) and the tax cost per unit of public goods ($\frac{1}{G}$). When the tax loss from moving an agent from the insecure to the secure group ($\tau_d - \tau_s$) is larger than the unit cost of public goods ($\frac{1}{G}$), the elite does not want to add any agents to the group of secure agents ($S^*=0$), and it is better to extend rights as a bundle of political and property rights than to unbundle them. If, on the other hand, the tax cost of creating secure agents is smaller than the unit cost of public goods, it is better for the elite to unbundle rights and not add any agents to the elite. In other words, it is cheaper for the elite to adopt an unbundled rights reform than to introduce a bundled reform with `full' property and political rights when secure and insecure agents have similar tax evasion opportunities (such that the maximum tax rates are similar) and the unit cost of public goods is high. As the unit cost of public goods falls, it becomes more likely that the elite would choose a bundled rights reform.

The discussion above assumed that the elite would, in fact, extend rights, one way or the other, to credibly commit to public good provision and unlock investment by the insecure agents. The final question for the elite is whether this is worthwhile. To determine this, the elite compares what they would obtain by preserving the status quo, expropriating the insecure, and accepting a small pie with what they would obtain by making the cheapest credible extension of rights (Proposition \ref{prop:1}) and benefiting from public goods funded by a larger pie. This comparison yields a simple threshold condition. The exact form of the threshold condition depends on whether a bundled or an unbundled rights extension is the better way to commit to building the bureaucracy capable of providing public goods and eliminating the militia. The following proposition characterises equilibrium behaviour.

\begin{prop}\label{prop:main}
There is a unique equilibrium outcome. Elite and secure agents always invest ($I_e^\ast=I_s^\ast=1$); insecure agents invest if and only if they anticipate that the elite will eliminate the militia and devote all state capacity to public-good provision. The elite's choice is as follows.

\medskip
\noindent\emph{(a) Unbundled rights.} If $\tau_d-\tau_s< \frac{1}{G}$, the elite never extend political rights ($E^\ast=E^0$). If and only if
\begin{equation}\label{eq:threshold}
  GE^0\Big(\tau_d+\tau_s\,\tfrac{A}{M}\Big)\ \ge\ 1,
\end{equation}
they devote all state capacity to public goods ($B^\ast=1$) and extend property rights to
\begin{equation}\label{eq:secure}
  S^\ast = (1-E^0)\,\frac{1-GE^0\tau_d}{1-GE^0(\tau_d-\tau_s)}
  \in(0,1-E^0).
\end{equation}
Otherwise, they establish a militia to expropriate ($B^\ast=0$) and extend no rights ($S^\ast=0$).

\medskip
\noindent\emph{(b) Bundled rights.} If $\tau_d-\tau_s\geq \frac{1}{G}$, the elite never extend property rights alone ($S^*=0$). If and only if
\begin{equation}\label{eq:threshold_bundle}
  \frac{E^0}{1 - E^0}\,(\frac{A}{M}+1)\,(G\tau_d-1)\ \ge 1,
\end{equation}
they devote all state capacity to public goods ($B^\ast=1$) and enlarge the size of the elite (extending both political and property rights) to
\begin{equation}\label{eq:franchise}
    E^\ast=\frac{1}{G\tau_d}>E^0.
\end{equation}
Otherwise, they establish a militia to expropriate ($B^\ast=0$) and extend no rights ($E^\ast=E^0$).
\end{prop}

\begin{proof}
See Appendix \ref{sec:proof}.
\end{proof}

A key insight of the model is that the elite can use the expansion of rights --- whether bundled or unbundled --- to commit to taxation and public good provision. Crucially, this changes the investment incentives of the \emph{insecure} agents, even though they themselves are not protected by the expansion of rights. In other words, securing the rights of \textit{some} agents is sufficient to unlock investment by \textit{all} agents. Agents do not need to have any control over government policy themselves. They only need to be confident that the elite, controlling government policy, prefer public good provision to expropriation and tailor the use of state capacity to that. Expanding rights can therefore unlock investment by the insecure, increasing the size of the pie. It is the opportunity to obtain a share of this larger pie that motivates the elite to share rights with other groups.\footnote{\citet{olson1993dictatorship} builds on a similar logic in his theory of roving versus stationary bandits.} 

Whether the elite prefer to do this by bundling property and political rights together or by expanding property rights alone depends on how `expensive' it is to grant property rights. When it is `expensive' --- in the sense of the public goods lost because of the foregone tax revenue --- it is better to extend political rights bundled with property rights. This minimises the number of people who need \emph{any} rights to credibly commit the elite to public good provision. But when property rights are `cheap' for the elite to hand out -- because they do not give up much tax revenue by doing so -- this is what the elite will do. In other words, the advantage of expanding political rights along with property rights is that it allows the elite to commit to public good provision by granting rights to fewer agents than would have to be made secure to achieve commitment with an unbundled rights extension.\footnote{Using equations \eqref{eq:secure} and \eqref{eq:franchise}, we see that $E^*-E^0 < S^*$ when $\tau_d-E^0\tau_s>\frac{1}{G}$, which is implied by $\tau_d-\tau_s>\frac{1}{G}$.}

\Cref{prop:main} highlights the important role that a `productive' public goods technology --- as captured by the size of $G$ --- plays in determining the type of rights extension favoured by the elite. In fact, $G>1$ is a necessary condition for the extension of {bundled property and political} rights. First, since it must be true that $\tau_d -\tau_s <1$, $G>1$ is necessary for the elite to prefer a bundled extension of rights over an unbundled extension (see \Cref{prop:1}). Second, since $\tau_d<1$, $G>1$ is also necessary to satisfy condition \eqref{eq:threshold_bundle} --- and hence for the elite to choose a bundled extension over the status quo of no rights extension. In contrast, unbundled rights extensions can occur when $G\leq 1$. The elite may choose to extend property rights and provide public goods even when the public goods technology is `unproductive', but they would never want to extend both types of rights in that case.

\subsection{Comparative Statics}\label{sec:comparative-statics}

We now discuss how changes in the key parameters ($A$, $M$, $\tau_d$, $\tau_s$, $G$, and $E^0$) affect three choices: whether to extend rights and provide public goods at all; whether, conditional on extending rights, to bundle or unbundle property and political rights; and how many agents to grant rights to.

\paragraph{Production technology.} The productivity of investment $A$ and baseline income $M$ \emph{only} affect the choice of whether or not the elite wants to extend rights at all rather than preserve the status quo (equations (\ref{eq:threshold}) and (\ref{eq:threshold_bundle})). The ratio $\frac{A}{M}$ captures the relative benefit of unlocking investment by the insecure agents --- which can only be achieved by extending rights in order to credibly commit to public goods provision. A larger $A$ or a lower $M$ makes some extension of rights more likely. However, since these parameters do not affect the cost of extending rights --- which is the foregone opportunity to tax/expropriate some agents --- they do not affect the other choices, including the choice \textit{between} bundled and unbundled extensions of rights (Proposition \ref{prop:1}) or how many agents the elite need to give rights to (equations (\ref{eq:secure}) and (\ref{eq:franchise})). In other words, as a society becomes more productive, the likelihood that the elite will share rights with others increases, but the type or size of the reform is unaffected.

\paragraph{Fiscal technology.} The fiscal technology constrains the elite's ability to tax and determines the unit cost of providing public goods. The two maximum possible tax rates, $\tau_d$ and $\tau_s$, and the unit cost, $G$, affect all choices. Importantly, they are the \emph{only} parameters that determine whether political and property rights are granted as a bundle or the elite prefer to unbundle (Proposition \ref{prop:1}). A higher $G$ (a lower unit cost of providing public goods) and a larger gap between the maximum tax rates that can be imposed on secure and insecure agents, $(\tau_d - \tau_s)$, make it more attractive for the elite to keep the pool of insecure agents as large as possible as a source of tax revenue to fund public goods. This is achieved by extending a bundle of rights because doing so provides a `stronger' commitment to public good provision than an unbundled extension, and therefore allows rights to be extended to `fewer' agents while still maintaining commitment.

Suppose that $(\tau_d - \tau_s) < \frac{1}{G}$ so that the elite prefers an unbundled extension to a bundled extension. At the same time, a lower unit cost of public goods ($G$ higher) and/or higher maximum tax rates on either secure or insecure agents make it more likely that the elite will also favour the unbundled extension over the status quo with expropriation (equation \eqref{eq:threshold}). Under Assumption \ref{ass}, it follows from equation \eqref{eq:secure} that when the fiscal technology improves, the elite can achieve commitment by extending unbundled property rights to fewer insecure agents ($S^*$ is smaller). Intuitively, a better fiscal technology increases the benefit to the elite of providing public goods without affecting the benefits of expropriation. If, on the other hand, $(\tau_d - \tau_s) \ge \frac{1}{G}$ and the elite prefer a bundled extension to an unbundled one, it remains true that a higher $G$ or a larger $\tau_d$ makes it more likely that the elite will prefer extending rights and that they can achieve commitment by accepting fewer agents into the elite ($E^*-E^0$ is smaller). The only difference is that the maximum tax rate of the secure group ($\tau_s$) does not play any role for these choices, simply because there are no secure agents.

\paragraph{The size of the initial elite.} The size of the initial elite ($E^0$) does not affect the choice between the two rights-extension strategies (Proposition \ref{prop:1}), but it does affect whether the elite prefer the least costly extension of rights to the status quo and how large an extension is required. As the size of the initial elite increases, the elite are more likely to prefer either the bundled or the unbundled extension (equations (\ref{eq:threshold}) and (\ref{eq:threshold_bundle})) to the status quo, simply because there are more elite agents among whom any expropriated income must be shared. This weakens the temptation to expropriate. For the same reason, it becomes easier for the elite to commit not to expropriate, and they can therefore induce the insecure agents to invest by granting rights (either as a bundle or as property rights only) to fewer agents (equations \eqref{eq:secure} and \eqref{eq:franchise}). Put another way, a narrow elite rarely share rights of any type, but when they do, they reform broadly and share rights with a large subset of the population.

\section{Property-Rights Extensions, Taxation, and Public Goods}\label{sec:descriptive_evidence}

In this section, we present descriptive evidence that empirical patterns in real-world data are consistent with the fiscal mechanism outlined in our model. Specifically, we show that large extensions in property rights are followed by an increase in the tax revenue collected by the state, and that such reforms are also accompanied by a systematic shift towards the provision of public goods. We also find that the share of bundled rights extensions varies systematically with governments' fiscal capacity, as suggested by the model's comparative statics. 

%-----------------------------------
\paragraph{Data.} 
We combine data from the Varieties of Democracy (V-Dem) project \citep{vdem2025} and the OECD's Global Revenue Statistics database \citep{oecd_grs}. The V-Dem dataset allows us to track property and political rights for 175 countries from 1789 to 2024, yielding 25,850 country-year observations. 
% 25,850 distinct country-year obs, 25,608 consecutive-year changes in property rights 
%We measure fiscal extraction using the OECD's Global Revenue Statistics Database.
To measure our main fiscal outcome, we rely on the OECD database, which reports total general-government tax revenue (including social security contributions), expressed as a percentage of GDP. The revenue series covers 142 countries between 1990 and 2024, of which 128 can be matched to the property and political rights data. To examine the expenditure side of our mechanism, we take V-Dem's measure of the public-goods orientation of social and infrastructure spending in national budgets (available from 1789 to 2024). Higher values indicate that expenditures are more public-good oriented rather than being particularistic, clientelistic, or narrowly targeted. For more details on the data, see Appendix \ref{sec:AppB}.

%----------------------------------- 
\paragraph{Identifying extensions in rights.} We use `large' year-on-year changes in the property- and political-rights measures to identify substantive institutional reforms.  Specifically, we consider a year-on-year change to be `large' if it exceeds the mean of the distribution of non-negative annual changes by at least one standard deviation. We define \emph{unbundled} property rights extensions as `large' extensions in property rights that did \emph{not} coincide within a $\pm 5$-year window of a `large' extension in political rights. This restriction separates major property-rights extensions from episodes accompanied by comparably large political-rights reforms, which can separately affect outcomes.

%-----------------------------------
\paragraph{Estimation.}
To examine how tax revenues and the public-goods orientation of government spending evolve around large unbundled extensions of property rights, we adopt the event-specific stacked approach by \citet{cengiz2019effect}. Let event $e=(r,y)$ denote country $r$ experiencing a stand-alone (unbundled) property-rights extension in year $y$. For each focal event, we construct an event-specific panel containing observations from calendar years $\{y-5,...,y+5\}$. The control group consists of country-spells observed over the same calendar years that do not experience any large property-rights extension during that window. We construct one sub-experiment for every qualifying focal event and stack the resulting event-specific panels. This allows us to estimate a single event-study regression on the stacked dataset: 
\begin{equation}\label{eq:stacked}
Y_{cet} = \sum_{\substack{k = -5 \\ k \neq -1}}^{5} \beta_k \mathds{1}\{t-y_e = k\} \cdot \text{Reform}_{ce} + \alpha_{ce} + \gamma_{et} + \varepsilon_{cet},
\end{equation}
where $Y_{cet}$ denotes the outcome (tax revenues and the public-goods orientation of government spending)  of country $c$ in calendar year $t$. % as it appears in sub-experiment $e$. 
The indicator `Reform'$_{ce}$ is equal to one if country $c$ implemented a `large' stand-alone property rights extension in event $e$, and zero otherwise. $\alpha_{ce}$ is a country-by-event fixed effect, $\gamma_{et}$ is an event-by-calendar-year fixed effect, $y_e$ is the year of event $e$, and $\beta_k$ are the event-study coefficients. We omit $k=-1$ so that each coefficient is interpreted relative to the year immediately preceding the event. Standard errors are clustered at the country level. 

%-----------------------------------
\begin{figure}[ht!]
\begin{center}
    \caption{Fiscal Outcomes around Unbundled Property Rights Reforms}
    \label{fig:main_fig}
    \begin{subfigure}[t]{0.48\linewidth}
        \vspace{0pt}
        \centering
        \caption{Tax revenues}
        \includegraphics[width=\linewidth]{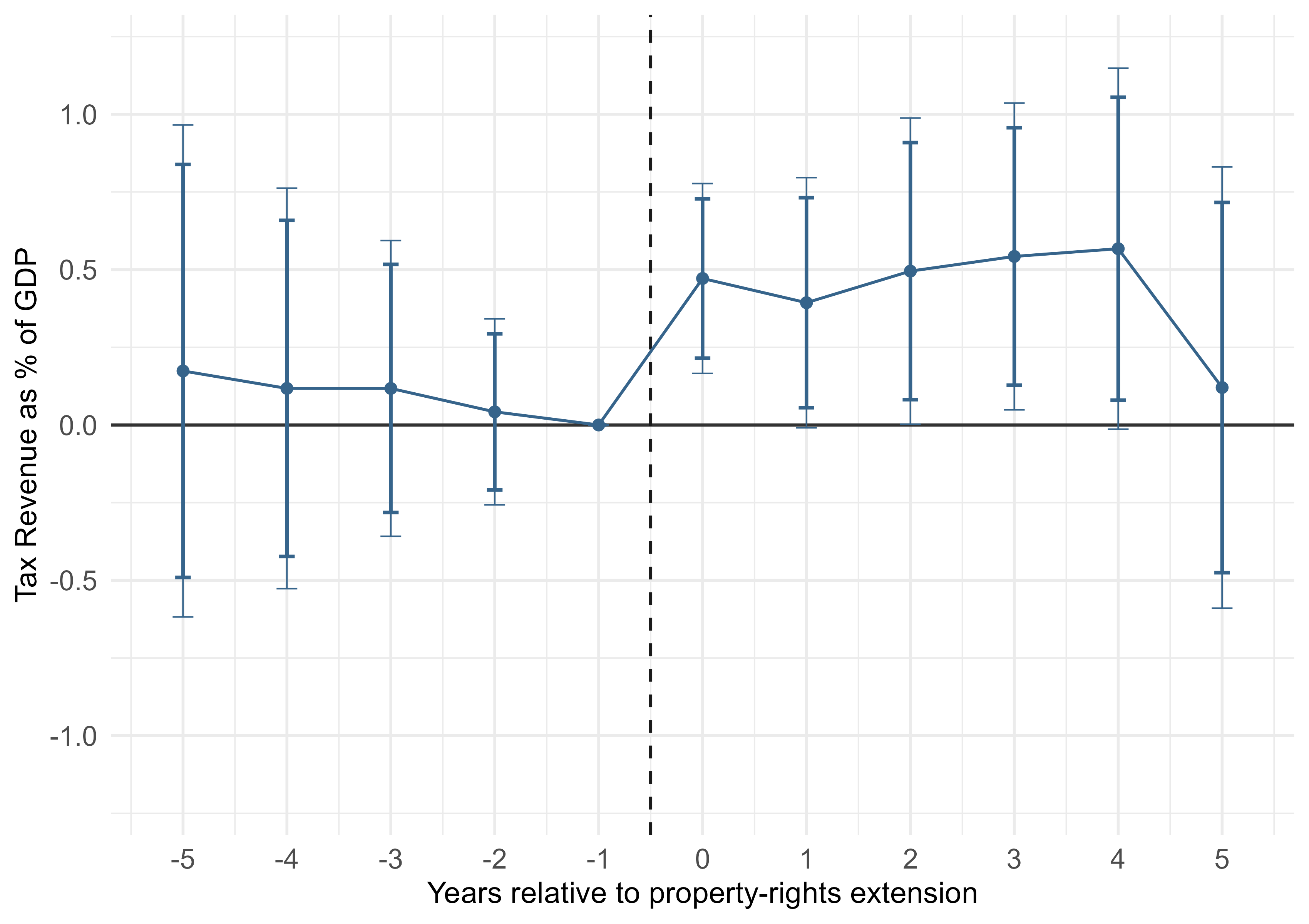}
    \end{subfigure}
    \hfill
    \begin{subfigure}[t]{0.48\linewidth}
        \centering
         \caption{Public-goods spending}
        \includegraphics[width=\linewidth]{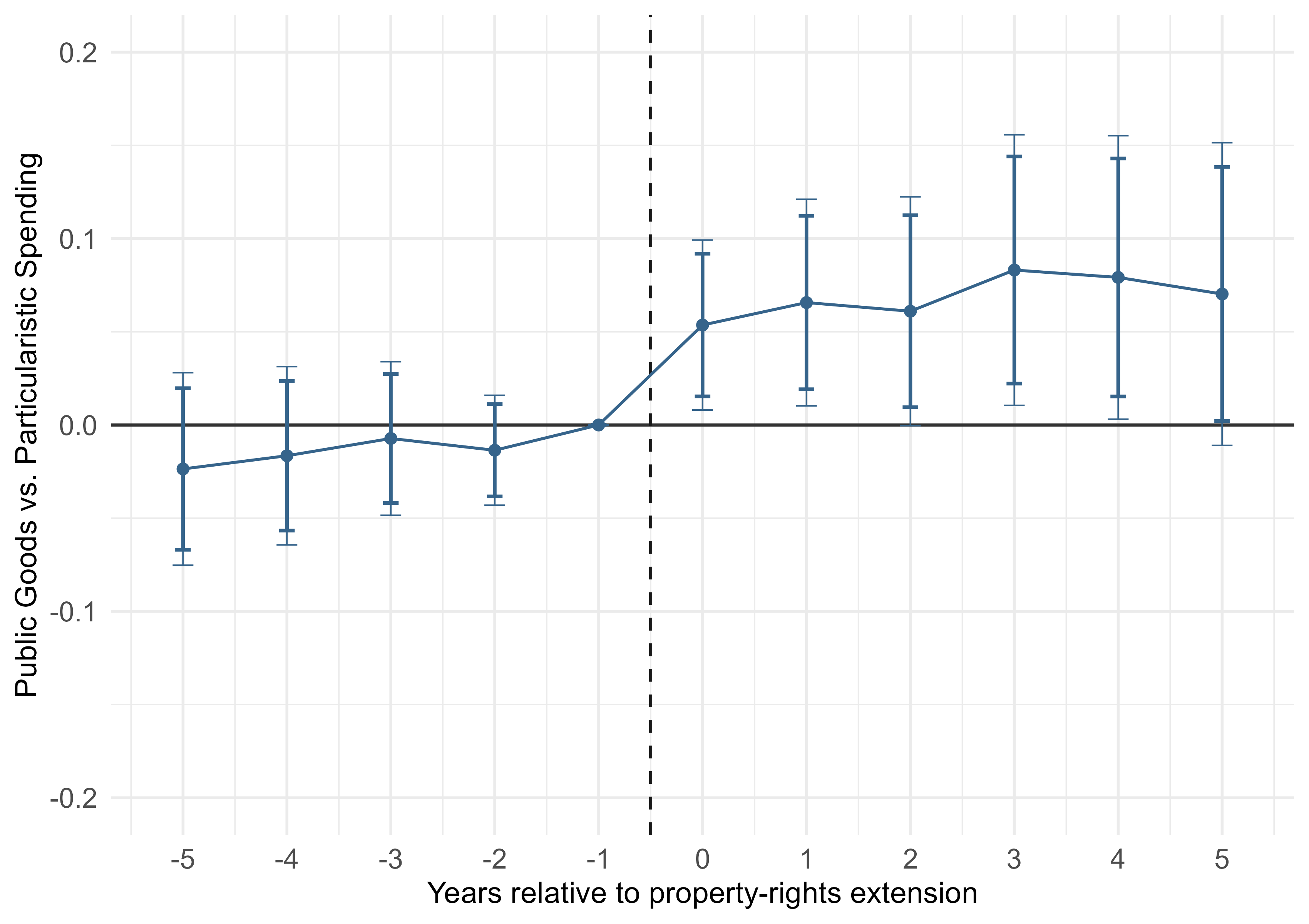}
    \end{subfigure}
\end{center}
\footnotesize{\emph{Note}: The figure plots the estimated coefficients $\hat{\beta}_k$ from equation~(\ref{eq:stacked}). Panel (a) traces changes in governments' tax revenues around unbundled property-rights expansions relative to the corresponding changes among control countries. Panel (b) traces changes in public-goods-oriented spending around unbundled property-rights expansions relative to the corresponding changes among control countries. Treatment is identified as a large increase in the property rights index, where `large' refers to at least one SD above the mean of the pooled distribution of year-on-year changes, with no `large' political-rights expansion of equal magnitude within $\pm$5 years. Control units are country-spells without a large property-rights expansion in a $\pm$5-year window. Bands denote 90\% and 95\% confidence intervals (standard errors clustered by country).}
\end{figure}
% Panel (a): 115 events in 62 countries, 127 countries in the estimation panel 
% Panel (b): 425 events in 143 countries, 175 in the estimation sample

%-----------------------------------
\paragraph{Results.} Figure \ref{fig:main_fig} presents the event study estimates for our two outcome variables. Panel (a) shows that there is a pronounced increase in collected tax revenues following large extensions of property rights. Panel (b) shows that, alongside the expansion of tax revenues, governments orient their spending towards public-good provision. For both outcomes, the pre-event coefficients provide no evidence of differential trends between treated and control units over the five years preceding the reform. In contrast, both tax revenues and the public-goods orientation rise immediately and persistently after the reform. 

%-----------------------------------  
These results are robust to including more restrictive fixed effects, including country-specific time trends, and further restricting the control group to countries that experienced neither property-rights nor political-rights extensions (see Panels a--c of Appendix Figures \ref{fig:robustness_tax} and \ref{fig:robustness_pg}). Exploiting the long-run availability of the public-goods data, we further show that the pattern is also present both before and after 1945 (Panel d of Appendix Figure \ref{fig:robustness_pg}), and that it also persists when we retain only the first reform event per country or focus on non-overlapping reform events (Appendix Figure \ref{fig:robustness2}). 

Finally, we find the same patterns when examining a broader set of public-goods outcomes. After property rights extensions, access to education and healthcare widens, economic resources are distributed more evenly across social groups, and fiscal policy reorients towards universalistic rules (Appendix Table \ref{tab_did_outcomes_stacked_uPR_NoLargePR_gg_i0_cp_c5_s1}). The empirical regularity that property-rights extensions are associated with a transition toward greater public good provision is consistent with the channel at the core of our formal model. 

%----------------------------------- 
\paragraph{Fiscal capacity and reform type.}
% So far, we have focused on unbundled extensions, which correspond to the model's central case in which property rights alone commit the elite to taxation and public-goods provision. 
The event-study evidence showed how fiscal outcomes behave around unbundled property-rights extensions. The model also distinguishes between extending property-rights alone or jointly with political rights. Proposition \ref{prop:1} demonstrates that this choice depends on the fiscal consequences of enfranchisement. When the revenue loss associated with moving one agent from insecure to secure is large relative to the per-unit cost of public-good provision, elites favour bundling over unbundling. Otherwise, they extend property rights in isolation.
Empirically, both types of reforms occur frequently in the data: %of the 843 large property-rights extensions, 
we observe 426 unbundled property-rights extensions, and 127 bundled extensions, where property-rights extensions coincided with a large political rights extension in the same year (see Appendix Table \ref{tab:rights-expansion-counts-gg-1s-i0-cp-c5}).\footnote{In Appendix Figure \ref{fig:unbundled_and_bundled}, we re-estimate equation \eqref{eq:stacked}, broadening the treatment definition to include bundled property-rights extensions (large property-rights extensions accompanied by a political-rights extension in the same year) alongside unbundled property-rights extensions. Control units hence consist of countries that experienced neither a large property-rights nor a large political-rights extension in the event window. Doing so does not change the qualitative insight.}

\begin{figure}[ht!]
\begin{center}
    \caption{Fiscal capacity and reform type}
    \label{fig:reform_type_fiscap}       
        \includegraphics[width=0.75\linewidth]{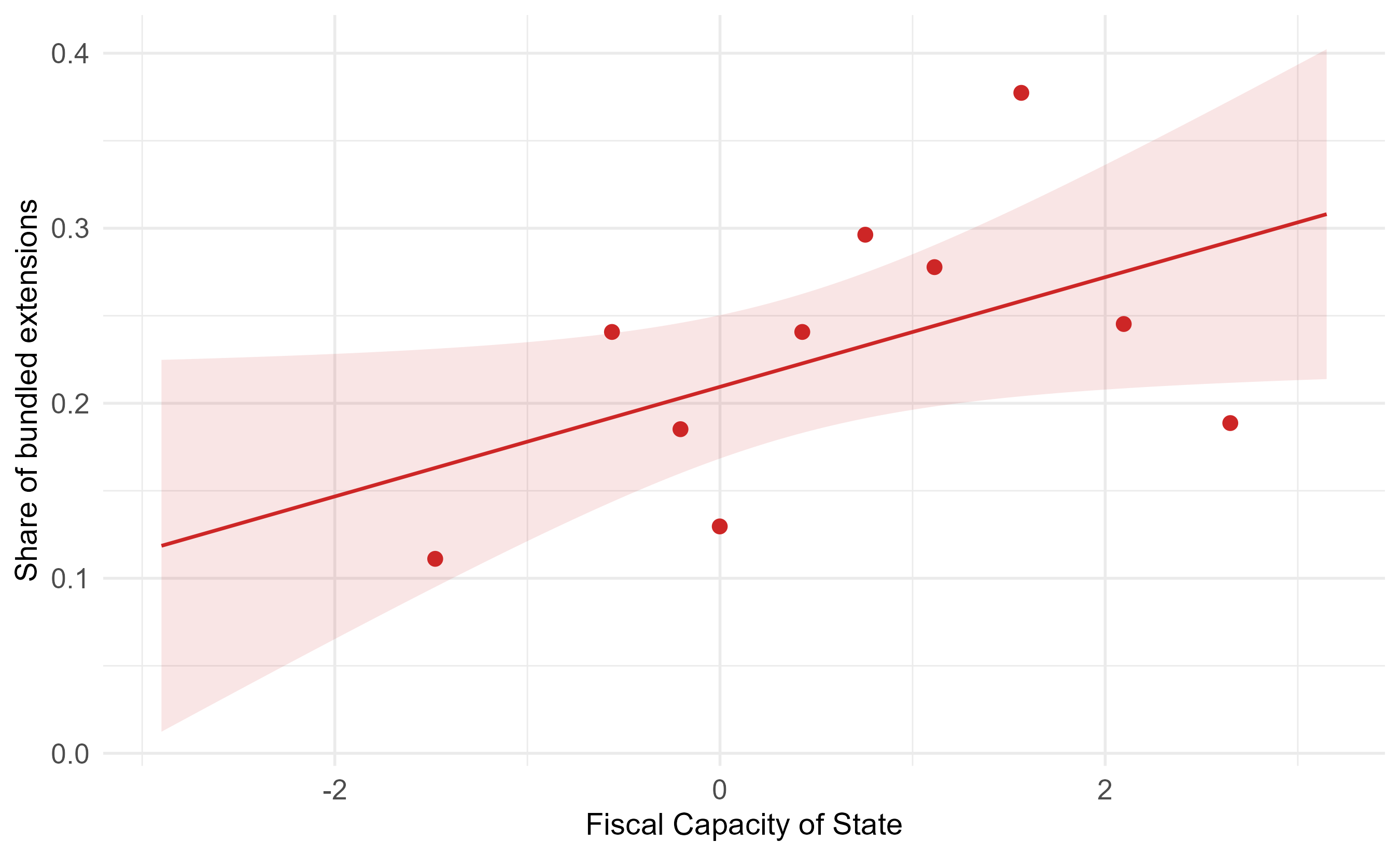}
\end{center}
\footnotesize{\emph{Note}: The figure presents a binned scatter plot of the share of bundled property-rights extensions against the fiscal capacity of the state (taken from V-Dem). The fiscal capacity variable measures how the state finances itself, ranging from an inability to raise any revenue to the reliance on taxes on transactions, income, and profits. The solid line and the 95\% confidence interval are obtained from a linear probability model, and standard errors are clustered by country. % The slope is 0.031 (s.e. 0.016) and is statistically significant at the 5\% level. 
The sample consists of 537 large property-rights extensions (414 unbundled, 123 bundled) in 157 countries, for which fiscal capacity is observed. 
}
\end{figure}

Motivated by this prediction, we examine whether the observed composition of rights reforms covaries with countries' fiscal capacity -- a proxy of the fiscal technology. Figure \ref{fig:reform_type_fiscap} plots the share of bundled extensions among all unbundled and bundled extensions against countries' fiscal capacity. We find -- consistent with the model's prediction -- that the share of bundled extensions is larger where fiscal capacity is higher.

\section{Case Studies}\label{sec:case_study}
This section provides evidence from two case studies, illustrating how ruling elites often treat economic and political rights as separate instruments of institutional inclusion and how they can use economic rights to unlock productive activity without simultaneously transferring political power. 

Our first case considers the economic rights reforms of married women in the United States and England. In both nations the coverture system was abolished, and women obtained rights over property, earnings, and economic activity well before being granted suffrage. Using the staggered adoption of these reforms across US states, we provide evidence that they increased economic activity, as measured by women's labour force participation.

Our second case examines China since the end of the Maoist era. In line with the model's proposed mechanism, the Communist Party gradually extended economic rights precisely to encourage investment and to spur growth. Importantly, these extensions were `unbundled' in the sense that throughout these reform periods, the ruling party never conceded political rights. 

Together, the cases show that unbundling can take the form of either group-specific and sequential inclusion, as in the case of women, or persistent economy-wide reform, as in China. In both cases, elites got the benefits of stronger economic incentives without sharing political power.

%---------------------------------------------
\subsection{Political and Economic Rights for Women in the US and England}\label{sec:case-study_women}
 In the nineteenth century, common-law jurisdictions such as Britain and the United States drew a sharp legal distinction between unmarried and married women. Unmarried adult women, \textit{femmes soles}, generally possessed an independent legal identity: they could own property, enter contracts, sue and be sued, and make wills. Under the doctrine of coverture, by contrast, a married woman became a \textit{feme covert}, and her separate legal personality was largely absorbed into that of her husband. This restricted her capacity to control property, enter into contracts, retain earnings, or litigate independently. The economic transformation of the nineteenth century put this system under strain. Reforms gradually gave married women independent rights over property, earnings, and legal action, thereby weakening the central features of coverture, securing their property rights, and giving them incentives to engage in new economic activities. 

The nineteenth and early twentieth centuries also saw a gradual expansion of women's political rights in both Britain and the United States. Crucially, as we will show, political rights expansions were separate (``unbundled'') reform processes. In most cases, economic rights came first, as restrictions rooted in coverture were loosened, while political rights followed later through local, state, and eventually national suffrage reforms.

\subsubsection{Unbundled Rights in the United States}
\begin{figure}[!p]
    \centering
    \caption{Women's Rights in U.S. States --- Geddes Measures}
    \includegraphics[width=0.75\linewidth]{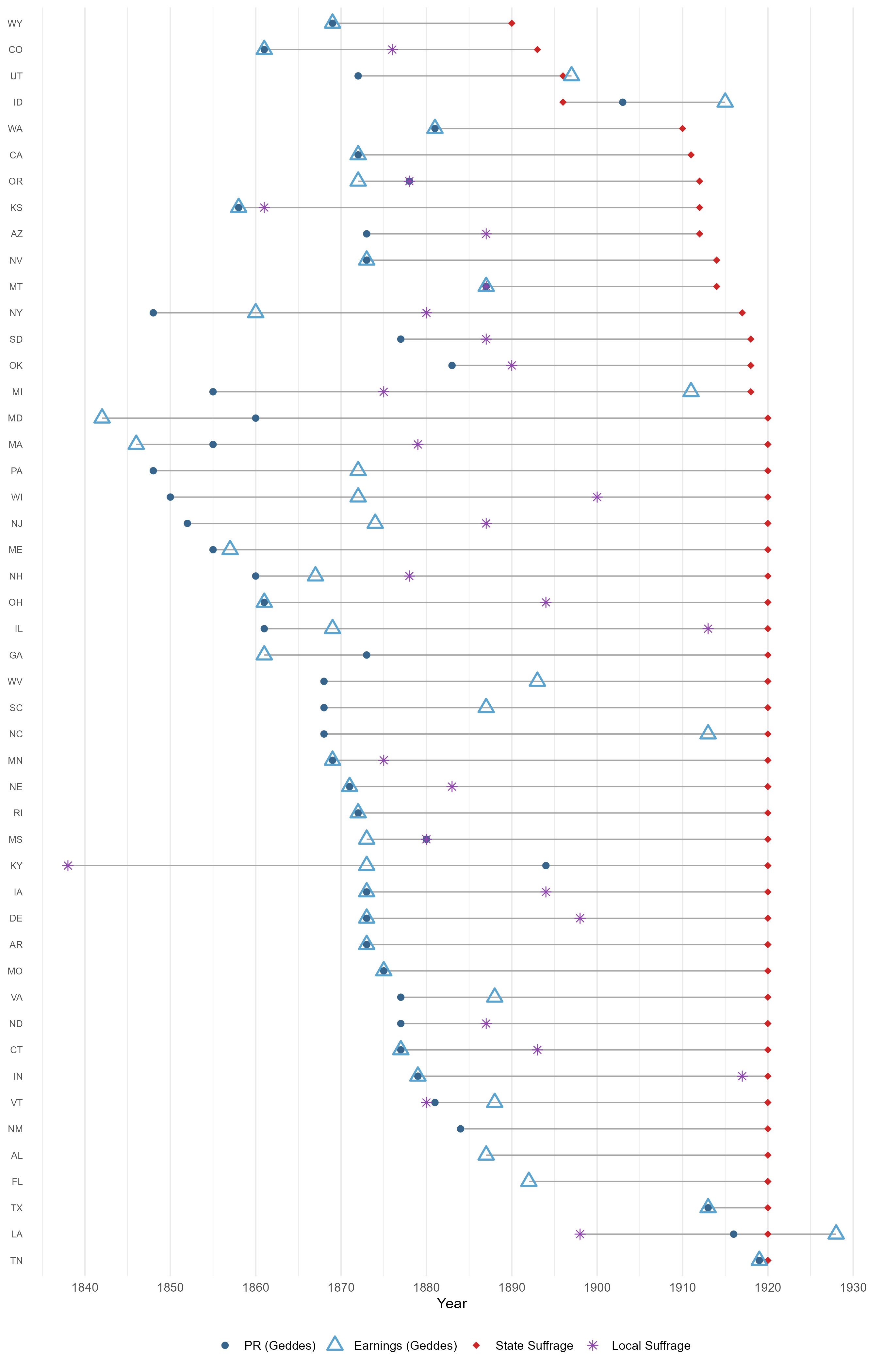}
    \label{fig:MWPA_Geddes}
    \justify
    \vspace{-0.5cm}
    \footnotesize{\emph{Note}: Each dot marks the year in which a US state first enacted a given legal provision for married women. Economic rights comprise property and earnings rights. Political rights include state-level and local suffrage (the earliest of school-district, municipal, or tax-related voting rights). States are ordered by the year in which state-suffrage was granted to women. Horizontal segments connect each state's earliest and latest recorded provision. Alaska and Hawaii are excluded for data reasons. %See Appendix Figure \ref{fig:MWPA_Khan} for a corresponding figure based on the coding of economic rights reforms by  \citet{Khan1996MarriedWomenProperty}. 
    \emph{Sources}: \citet{GeddesTennyson2013PassageMWPAs}, \citet{LottKenny1999SizeScopeGovernment}, \citet{Miller2008WomenSuffrage} and \citet{BjorkmanPorritt1917BlueBook}.}
\end{figure}

Figure \ref{fig:MWPA_Geddes} traces the process for the United States and its constituent states. Each horizontal line represents a state, and each dot marks the year in which a state first extended married women's economic rights---property ownership or earnings rights---or political (primarily voting) rights in state, municipal, school-district, or tax-related elections. %\citep{Khan1996MarriedWomenProperty,GeddesLueck2002SelfOwnership,McConnaughy2013WomanSuffrage,Nicholas2018SchoolSuffrage,BjorkmanPorritt1917BlueBook}.

We observe two clear patterns.  
First, economic rights were, in the vast majority of cases, extended before any rights to vote were granted to women.  The reform of economic rights proceeded state by state and usually through a sequence of related statutes rather than a single uniform reform \citep{Khan1996MarriedWomenProperty,GeddesTennyson2013PassageMWPAs}. The core measures were Married Women's Property Acts, which allowed married women to own and control property separately from their husbands; Earnings Acts, which gave wives rights over their own wages; and business provisions, which allowed married women to contract, trade, or run businesses, although often within narrow limits. The evolution of political rights followed a different timeline and was not synchronised with legislation granting women property rights. Before ratification of the Nineteenth Amendment in 1920, women's voting rights were controlled at the state level. This produced substantial cross-state variation in both timing and scope: some western states moved early to equal suffrage, while many eastern and southern states either resisted reform or adopted only partial forms of suffrage before 1920 \citep{McConnaughy2013WomanSuffrage,McCammonCampbell2001WinningVoteWest,BraunKvasnicka2013MenWomenBallot,Keyssar2000RightToVote}.

Second, local or sector-specific political rights often preceded full state suffrage. For example, many states allowed women to vote in school elections (``school suffrage'') before they could vote for governor or the state legislature. These intermediate rights reflected a narrower conception of women's political authority, tied to education and children \citep{Nicholas2018SchoolSuffrage,Pisapia2010AuthorityWomen}. Thus, women's political rights expanded unevenly before 1920. 

The fact that the evolution of political rights for women was unsynchronised with legislation granting women property rights, of course, does not mean that the two issues were totally compartmentalised. Women's rights groups agitated for economic and political rights throughout the nineteenth century, often as separate but overlapping projects. A good example of these complexities is the relationship between the 1848 New York Married Women's Property Act and the Seneca Falls Convention, a meeting of activists demanding political rights held in July of that year. While legal historians such as \citet{Basch1982EyesLaw} and \citet{Chused1982MarriedWomenProperty} treat the 1848 act as part of the dismantling of coverture, \citet{Wellman2004RoadSeneca} and \citet{McMillen2008SenecaFalls} have linked the two events more directly.\footnote{\citet{Wellman2004RoadSeneca} argues that the Seneca Falls Convention emerged from overlapping reform networks in upstate New York and that property rights formed part of the broader critique of women's civil and political subordination. \citet{McMillen2008SenecaFalls} goes one step further and places the convention within the origins of the organised women's rights movement, where property rights, legal personhood, and suffrage became linked claims.} 
Importantly, however, among those deciding on the laws, economic and political rights were not, in practice, connected in a systematic way, as is evident from the sequential pattern in Figure \ref{fig:MWPA_Geddes}.

The motives of male legislators who granted women economic rights often reflected the tension between men's interests as husbands and fathers of daughters \citep{Fernandez2014}. \citet{DoepkeTertilt2009} formalise this trade-off, showing how rising returns to human capital investment can induce men to support stronger economic rights for women, despite the loss of control over their own wives. Their mechanism, like ours, explains why those holding political power may voluntarily extend economic rights without granting political rights, although the underlying incentives differ. \citet{GeddesLueck2002SelfOwnership} interpret the expansion of women's rights as a move towards female self-ownership. In legislative debates, married women's property acts were commonly presented as a means of protecting family property, shielding wives' inheritances from husbands and husbands' creditors \citep{Chused1982MarriedWomenProperty}. The effects of the reforms were nevertheless potentially transformative, as we will show next. 

\paragraph{Women's economic rights and economic activity.} The staggered adoption of women's rights acts across the US states allows us to test a central part of our formal theory: strengthening property rights leads to an increase in economic activity.

We draw on the full-count US Census for the years 1860--1920 (less 1890), focusing on white non-Hispanic women between 16 and 31 years of age.\footnote{We further restrict the sample to women living in their state of birth, exclude states that had adopted a women's rights reform by their first observed census, and exclude Idaho, Tennessee and Utah, where the economic reforms coincided (within five years) with the introduction of women's suffrage in state, presidential, or federal elections.} Our main outcome is women's engagement in the formal economy, as measured by their labour force participation (reporting a gainful occupation). Using the variation in the timing of reforms across states, we estimate -- in the same spirit as in equation \eqref{eq:stacked} -- the following stacked event-study specification:
\begin{equation}\label{eq:MWPA}
Y_{satg} = \sum_{k \in \mathcal{K}} \beta_k  \mathds{1} \left[t - g = k\right] \times D_{sg} +\alpha_{sg}+ \gamma_{atg} + \varepsilon_{satg},  
\end{equation}
where $Y_{satg}$ is the share of women aged $a$ in state $s$ and census year $t$ who report a gainful occupation, and $g$ indexes the sub-experiments (stacks). The indicator $D_{sg}$ equals one for the states that reformed in decade $g$ and zero for the comparison states of stack $g$, which comprise all states that had not yet reformed.\footnote{We take the timing of the reforms from \cite{hazan2019women}, who date a reform by the year in which a state had granted married women both property and earnings rights based on \citet{GeddesLueck2002SelfOwnership}.
Following \cite{hazan2019women}, we round reform years up to the next census decade, so that no state is coded as treated before its reform.} 
The indicators $\mathds{1}[t-g=k]$ mark the event time $k$, the number of years between census year $t$ and the reform decade $g$, where we bin the end points at three decades. $\alpha_{sg}$ are state-by-stack fixed effects, and $\gamma_{atg}$ are age-by-census-year fixed effects specific to each stack, which absorb common shocks within a stack. The coefficients $\beta_k$ thus measure the change in the occupation share in reforming states $k$ years after the reform, relative to the last census before the reform, compared with women of the same age in the same census in states that had not yet reformed. We estimate equation \eqref{eq:MWPA} on cells of state, census year and single year of age, weighting each cell by its share of the women in its state and census year. Standard errors are clustered at the state level.

\begin{figure}[ht!]
    \caption{Women's economic rights and labour force participation}
    \label{fig:MWPA_stacked_young}

    \begin{subfigure}[t]{0.48\textwidth}
        \centering
   \caption{State-level variation}
    \includegraphics[width=\textwidth]{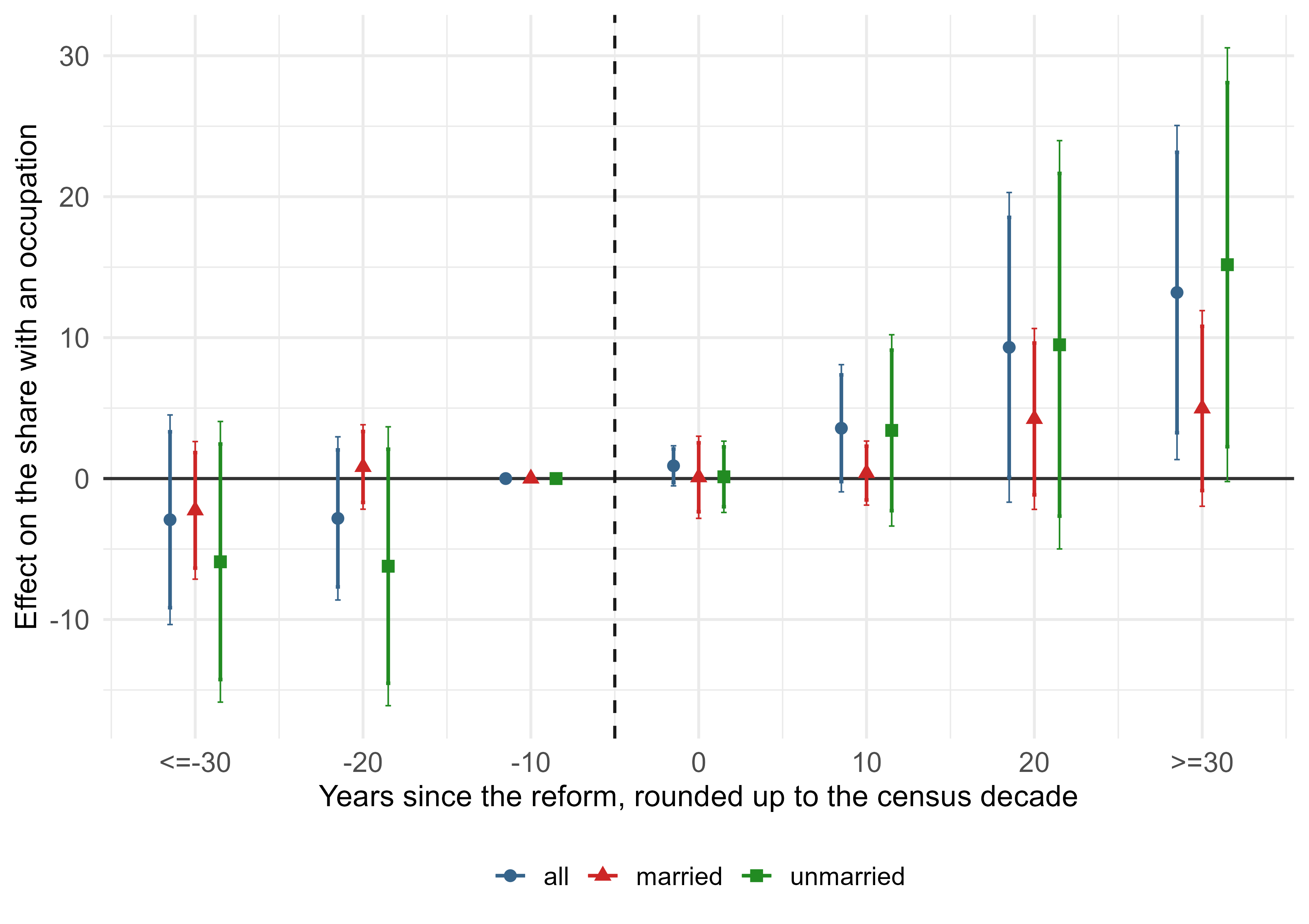}
    \end{subfigure}
    \hfill
    \begin{subfigure}[t]{0.48\textwidth}
        \centering
        \caption{County-border pair variation}
         \includegraphics[width=\textwidth]{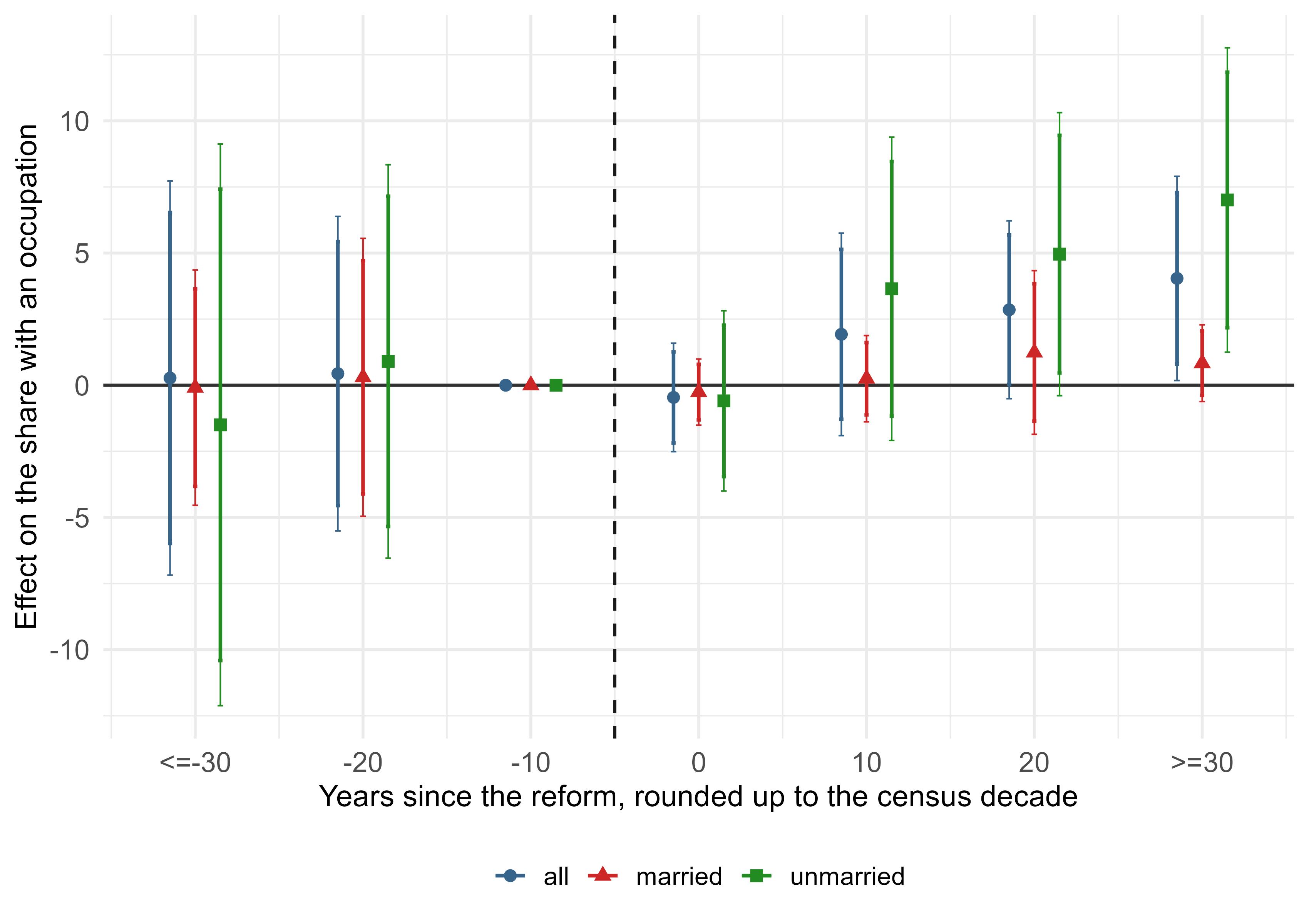}
    \end{subfigure}

    \vspace{0.5em}

\footnotesize{\textit{Notes:} The figure plots event-study coefficients with 90\% (thick) and 95\% (thin) confidence intervals from estimating equation (\ref{eq:MWPA}). Panel (a) shows the estimates using state-level variation. Panel (b) shows estimates using variation across contiguous counties on either side of a state border (following \citealp{dube2010minimum} and \citealp{hazan2026womena}). As a county appears once for every county it borders across a state line, observations are weighted by the number of women divided by the county's number of border pairs, as in \citet{hazan2026womena}. Standard errors are two-way clustered by state and border pair.}
\end{figure}

Figure \ref{fig:MWPA_stacked_young}, panel (a), shows the results for all young women, as well as separated by marriage status.\footnote{Appendix Figure \ref{fig:MWPA_stacked_all} shows that we obtain similar results when relaxing the age restriction, presenting results for all women (between 16 and 64).} We observe a pronounced increase in labour force participation among young women following the adoption of the reforms. This increase is driven primarily by unmarried women, consistent with women's labour force participation during that time being concentrated among single women \citep{goldin1980work}. Importantly, we find no evidence of differential pre-reform trends between states adopting the reforms at different points in time, consistent with the historical account. Although the reforms directly affected married women, they primarily increased unmarried women's incentives to work. Since many (young) unmarried women expected to marry, stronger property rights upon marriage meant that they could retain control over wealth accumulated beforehand. This increased the expected returns to working and saving before marriage.

To give these results a more causal interpretation, we follow the identification approach of \cite{dube2010minimum} and use county-border pairs, constructed as in \cite{hazan2026womena}, exploiting the introduction of women's rights as a natural experiment (from the perspective of an individual county). This approach includes county-by-pair and pair-by-age-by-census-year fixed effects, comparing changes in women's labour force participation in the county of the state that reforms first with changes among women of the same age in the neighbouring county across the state border, as long as the neighbouring county has not yet reformed. Figure \ref{fig:MWPA_stacked_young}, panel (b), shows that the qualitative results are unchanged when relying on this more restrictive variation. Thus, the reforms helped to unlock women's economic potential by giving them more secure claims over property, earnings, contracts, and commercial activity. Taken together, these findings provide empirical support for a central prediction of our model: stronger property rights foster economic activity.\footnote{These results complement a set of findings relying on the same variation. \citet{Khan1996MarriedWomenProperty} provides evidence that women's patenting increased significantly in states that adopted married women's property and earnings laws. Giving rights to married women also has been shown to lead to shifts in household portfolios \citep{hazan2019women} and reduced fertility \citep{hazan2026womena}.}

\subsubsection{Unbundled Rights in England and Wales}
In England and Wales, a series of reforms between 1832 and 1928 gave women economic and political rights (see Appendix Table \ref{tab:womens-rights-england} for details). The key property-rights reforms were the Married Women's Property Act 1870 and the Married Women's Property Act 1882 \citep{Erickson1995WomenProperty}. The 1870 Act was an important first step: it protected a married woman's earnings and some forms of inherited or invested property as her separate property. The 1882 Act went much further, allowing a married woman to own, acquire, dispose of, contract, sue, and be sued in relation to property as if she were unmarried \citep{Holcombe1983WivesProperty,Shanley1989FeminismMarriageLaw}.

Women's political rights expanded first at the local level and only later at the national level. The parliamentary franchise for the House of Commons was explicitly closed to women by the Reform Act 1832 and the later Reform Acts of 1867 and 1884 expanded male suffrage but left women excluded. The major early gains came instead through local government where property-owning female ratepayers, which initially meant unmarried women, could vote from 1869 \citep{KeithLucas1952EnglishLocalGovernmentFranchise}. At the national level, repeated attempts to enfranchise women before 1918---from John Stuart Mill's 1867 amendment, through Jacob Bright's bills in the 1870s, to the Conciliation Bills of 1910--12---won substantial support in the House of Commons, but failed because they became entangled in party strategy, or were blocked procedurally (see Appendix Table \ref{tab:commons-womens-suffrage-attempts} for details). The breakthrough came with the Representation of the People Act 1918, which enfranchised women aged thirty and over subject to property or local-government qualifications (7 \& 8 Geo. 5 c. 64, s.~4), and the Parliament (Qualification of Women) Act 1918, which allowed women to stand as MPs.\footnote{See \citet[chap.~3]{Teele2018ForgingFranchise} for an account of the political economy behind the reform.} Full equality in the parliamentary and local-government franchise came only with the Representation of the People (Equal Franchise) Act 1928 \citep{Pugh2000MarchWomen}.

The process of equalising property rights was, at least \textit{de jure}, completed by 1882 and with the 1893 amendment to the law, long before the ruling elite accepted including women in the parliamentary suffrage in 1918. The interplay between local political rights and economic rights is more complex because, until 1918, the basic principle defining the right to vote in local elections---in parishes, boroughs, education districts, poor-law unions, counties, and so on---was that the franchise should be restricted to residents with a local ``economic interest''. In practice, this meant being a local taxpayer, who paid the local property tax known as the rate. Since coverture restricted married women's ability to own property, this excluded married women from this suffrage until the late nineteenth century. Conversely, by getting rid of coverture \textit{de jure}, the Married Women's Property Act 1882 gave many married women the right to vote locally under the existing rules, although \textit{de facto} this was often challenged in the courts until 1907. Nonetheless, the pattern of English reform, as in the US case, shows that economic and political rights emerged not as a bundle, but separately. 

The unbundled nature of the reforms is mirrored in the demands of the mid-Victorian women's movement, within which there was a strategic tension over priority and sequence \citep[chap.~1]{Pugh2000MarchWomen}. The earliest organised campaigns led by Barbara Bodichon and others in the 1850s centred on married women's property, employment, education, and divorce reform. By 1865--66, many of the same women had moved into suffrage politics \citep{Caine1997EnglishFeminism}. Economic and legal reforms were often seen as  attainable goals, while suffrage, increasingly in the 1870s and 1880s, became the more elusive claim that would secure those rights politically \citep{Levine1987VictorianFeminism,Shanley1989FeminismMarriageLaw}.

\begin{table}[htbp]\centering
\caption{Topics in the Married Women's Property Rights Act Debates in the House of Commons and the House of Lords, 1870 and 1882}
\label{tab:mwpa-debate-coding}
\begin{threeparttable}
\small
\setlength{\tabcolsep}{3pt}
\renewcommand{\arraystretch}{1.12}

\begin{tabular}{%
  >{\raggedright\arraybackslash}p{1.70in}
  >{\raggedright\arraybackslash}p{0.78in}
  >{\centering\arraybackslash}p{0.30in}
  *{6}{>{\centering\arraybackslash}p{0.43in}}
}
\toprule
 & & & \multicolumn{2}{c}{Political-rights} & \multicolumn{2}{c}{Economic} & \multicolumn{2}{c}{Legal} \\
\cmidrule(lr){4-5}\cmidrule(lr){6-7}\cmidrule(lr){8-9}
Reform / debate & Date & Scope & Hits & Mem. & Hits & Mem. & Hits & Mem. \\
\midrule
Married Women's Property Bill, Commons second reading
& 18 May 1870
& S
& 2 & 2 & 71 & 8 & 18 & 4 \\

Married Women's Property Bill, Lords second reading
& 21 June 1870
& S
& 1 & 1 & 71 & 8 & 16 & 6 \\

Married Women's Property Bill, Lords second reading
& 7 March 1882
& S
& 0 & 0 & 9 & 2 & 10 & 1 \\

Married Women's Property Bill--Lords Bill 191, Commons second reading
& 8 June 1882
& L
& 0 & 0 & 2 & 1 & 6 & 1 \\
\bottomrule
\end{tabular}

\begin{tablenotes}[flushleft]\footnotesize
\item \textit{Note:} Hits are mechanical keyword counts using the short coding dictionary for political-rights, economic, and legal arguments. Members (Mem.) counts the number of distinct speakers using at least one keyword in the category. Coding dictionary: political-rights terms include vote, votes, voting, franchise, electoral, representation, ratepayer(s), political, Mill, rights of women. Economic terms include earnings, wages, poor women, working women, factory, labour/labor, support, family/families, property, legacy/legacies, saving(s), creditor(s), debt(s), thrift, industrious. Legal terms include coverture, feme sole, feme covert, separate property, contract(s/ed/ing), sue, be sued, trustee(s), liability/liabilities, husband and wife, unjust in principle, mischievous in practice, domestic life. LLM used: ChatGPT 5.5. S = substantive debate; L = limited, procedural debate.
\item \textit{Sources:} Hansard, HC Deb 18 May 1870, \textit{Married Women's Property Bill}, second reading; Hansard, HL Deb 21 June 1870, \textit{Married Women's Property Bill}, second reading; Hansard, HL Deb 7 March 1882, \textit{Married Women's Property Bill}, second reading; Hansard, HC Deb 8 June 1882, \textit{Married Women's Property Bill--Lords Bill 191}, second reading.
\end{tablenotes}
\end{threeparttable}
\end{table}

The parliamentary debates around the Married Women's Property Act 1870 and the Married Women's Property Act 1882 provide important insights into what motivated the male politicians to give economic rights to women. Table \ref{tab:mwpa-debate-coding} summarises a keyword-based analysis of the debates in the House of Commons and the Lords, as reported in Hansard. We report how many times words related to economic, legal, or political-rights issues were spoken, and by how many politicians. The pattern is clear. The 1870 reform was justified mainly through economic protection and legal justice. By 1882, the debate had shifted towards legal consolidation and legal personality. The Lords debate and the Commons Select Committee report \citep{selectcommittee1881marriedwomensproperty} framed the issue as how to make married women's separate property, contractual capacity, liability, and litigation rights coherent within the legal system. Political-rights language appears only at the margins in 1870---one MP observed that giving women economic rights might mean giving them political rights (Hansard, Commons, 18 May 1870)---and disappears entirely from the 1882 debates. The politicians who introduced these property-rights reforms did not view them as part of a broader package of political-rights reform.

As in the United States, the property-rights reforms were defended as measures of legal justice and family protection, and as a means of safeguarding women's earnings and property \citep{Holcombe1983WivesProperty,Griffin2003ClassGenderLiberalism}. This is consistent with the broader argument of \citet{DoepkeTertilt2009} that men may support extending women's economic rights without granting political rights, although the parliamentary debates emphasised legal and family protection rather than the human-capital considerations central to their theory. The Acts had nonetheless important economic consequences. The 1870 Act motivated married women to reallocate wealth from real to personal property, consistent with the stronger legal protection of their assets, and more broadly changed bargaining power and the allocation of resources within marriage \citep{Combs2005LegalIndependence,Combs2006CuiBono}. By reducing the risk that husbands could appropriate their assets, the reforms made women's saving and investment decisions more secure. Thus, in England and Wales as in the United States, reforms that could be motivated conservatively had potentially transformative effects: they encouraged economic activity.

\subsection{Gradual Economic-Rights Reform in China under Continued Political Control}\label{sec:case_study_china}
 \paragraph{Three waves of property rights reform.}  At the end of the Maoist era in the late 1970s, China operated a Soviet-style command economy organised around state ownership and administrative allocation of resources \citep{perkins1988reforming}. Individual rights -- both political rights and property rights -- were almost non-existent. Incentives to produce were weak, and the economy was performing poorly. 

\begin{figure}[ht!]
\begin{center}
        \caption{Property Rights and Political Rights in China since the 1970s}
\includegraphics[width=0.95\linewidth]{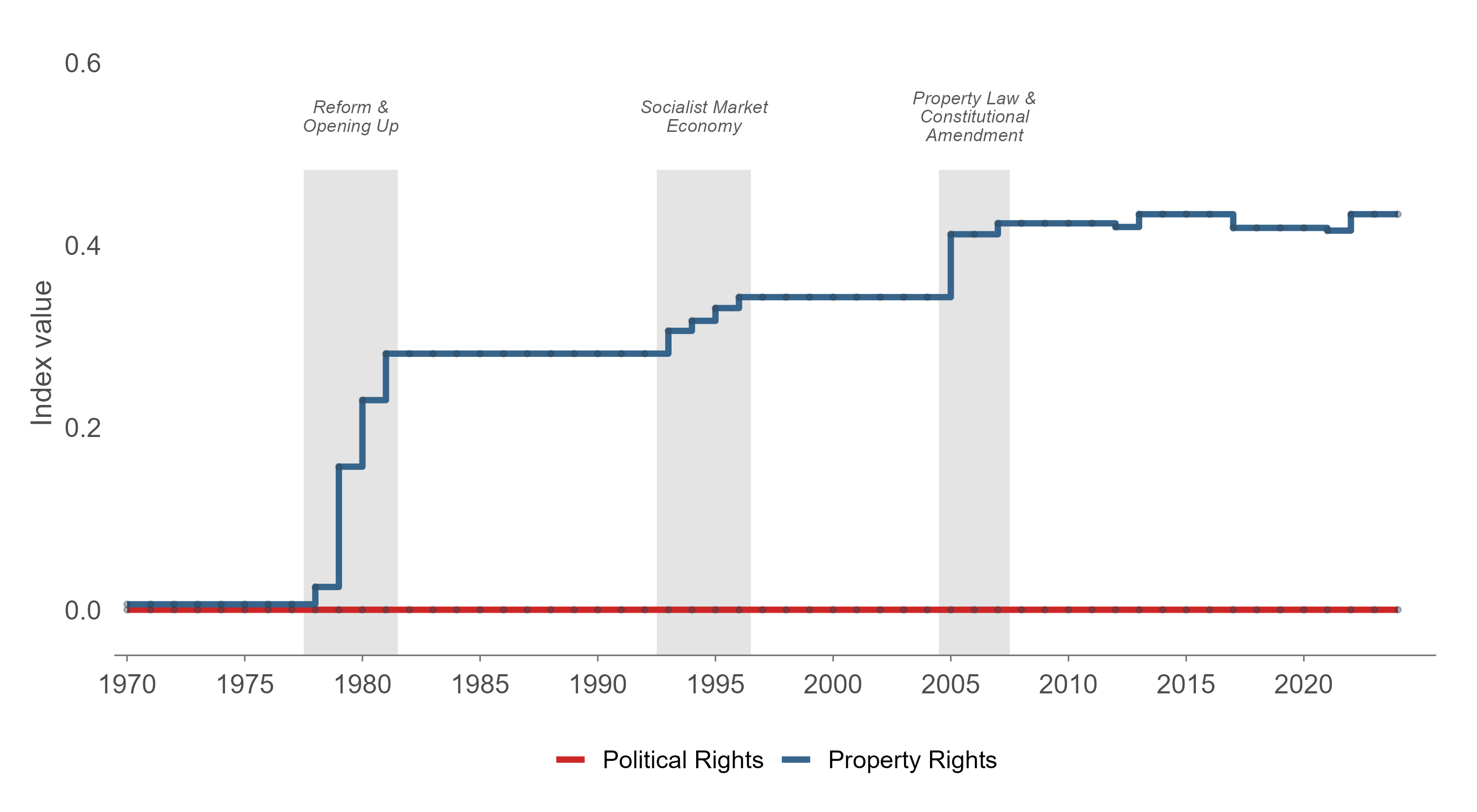}
    \label{fig:china_prop_pol}
    \end{center}
    \footnotesize{\emph{Note}: %The figure plots the V-Dem property-rights index and the combined political-rights measure for China from 1970 to 2024. 
    The figure illustrates the development of the %V-dem
    property and political rights index for China from 1970 to 2024. For details on the variables, see Appendix \ref{sec:AppB}.
    %Both series are normalised to the unit interval. 
    The shaded areas mark the three reform windows discussed in the text: Reform and Opening Up, the socialist market economy reforms, and the constitutional amendment plus Property Rights Law period. }
\end{figure}

Over the next four decades, China embarked on three major waves of reform -- expanding property rights in each wave. But none of these reforms affected political rights; political control remained with the Communist Party \citep{xu2011fundamental}. We can see these waves of property rights extensions -- along with the absence of any extensions in political rights -- clearly in the data. Figure~\ref{fig:china_prop_pol} plots the property rights index (blue line) and the political rights index (red line).

The first wave, the initial turn to `Reform and Opening Up', centred around an agricultural reform called the `Household Responsibility System' (HRS). This started in Anhui Province in 1978 and, after central authorisation in 1980, spread across rural China in the following years. While it did not change formal ownership, it strengthened households' residual claims on output, leading to much stronger incentives to produce \citep{mcmillan1989impact,Wang_2016}.

The institutional foundations of the second wave were laid by state-enterprise reforms during the 1980s. State enterprises remained formally state-owned, but reforms gave managers greater operational authority and linked their and workers' remuneration more closely to enterprise performance \citep{Naughton_1995, li1997impact}. In 1992 followed the leadership's commitment to establishing a ``Socialist Market Economy''. A broader reform package adopted in 1993 and implemented in 1994 addressed taxation and China's fiscal system. The package moved towards more equal treatment of ownership forms, although privatisation stayed constrained \citep{Naughton_1995}. % p. 288 & 289 , ch. 08.1

The third wave, from 2004 to 2007, strengthened the constitutional and statutory protection of private property. With the 2004 constitutional amendment, for the first time, citizens' private property became `inviolable' \citep{Wang_2016}.\footnote{The state could still expropriate private property in the public interest; however, it was required to provide compensation.} %p. 63-66
% enshrined property rights protections into law. The first constitutional protection of private property was adopted in 2004 \citep{xu2011fundamental}.% , p.~1077).
% \footnote{While the 1982 Constitution had already formalised citizens' right to own `legal property', it was only with the 2004 Amendment that private property became `inviolable' \citep{Wang_2016}. %p.63 & 66
%}  
The 2007 Property Law extended equal statutory protection to state, collective, and private property \citep{MarechalTekinGuliyeva2009}, although public ownership retained its constitutionally dominant position \citep{Wang_2016}. %p. 12- 18
It was an effort to reduce legal obstacles to secured lending and investment by widening the range of assets usable as collateral \citep{MarechalTekinGuliyeva2009}.
% By 2007, socialist public property and private property were explicitly put on equal legal footing, at least \emph{de jure} \citep{MarechalTekinGuliyeva2009}. %, pp.~1--5).
% These legal reforms were designed to reduce legal obstacles to investment, finance, and business development.

The pattern of reforms in China clearly illustrates the kind of unbundling that our theory seeks to explain: while the Communist authorities expanded property rights, political rights remained within the party elite. Importantly, as we show next, the motivation for this was a desire to unlock effort by citizens and to grow the economy. 

%------------------------------------------------------------------------
\paragraph{The motivation.} In his account of China's economic reforms, \citet{Naughton_1995} emphasises that it was an ``economic crisis that triggered the beginning of the reform era'' (ch.~6.1, p.~74), and that the desire to revive and expand the economy was central to the reform process. % \citet[][pp.~601--603]{perkins1988reforming} 
Similarly, \citet{perkins1988reforming} argues that the Communist leadership was increasingly focused on economic performance and came to believe that raising productivity required greater autonomy and a closer link between rewards and performance. In agriculture, \citet{Wang_2016} %\citet[][p.~49]{Wang_2016}
documents that improving farmers' incentives was an explicit rationale for the official acceptance of the HRS. This first wave of reform, however, did not follow a fully worked-out blueprint. Instead, ``[o]ne reform led on to another'' \citep[p.~601]{perkins1988reforming}. In the case of the HRS, for instance, policies were initially introduced in limited domains and extended only after they appeared to produce favourable results (see, e.g., \citealp{xu2021long}).

By the 1990s and 2000s, these motives had broadened. \citet{Wang_2016} %\citet[][pp.~85--87]{Wang_2016} 
emphasises that economic growth had become the party's central objective and that this led the state to support foreign direct investment, establish special industrial zones, and grant tax and land-use privileges to attract capital. In his account, local governments actively competed for investment by providing infrastructure, preferential tax treatment, and land-use rights, even though this often intensified expropriation pressures on farmers and urban residents. \citet{MarechalTekinGuliyeva2009} %\citet[p.~1]{MarechalTekinGuliyeva2009} 
describe the 2007 Property Rights Law in similar terms: the law sought to reduce obstacles to investment and business development and to make a wider range of assets available as collateral. By this stage, the objective was no longer simply to strengthen effort in agriculture or raise productivity in state-owned industry. It was also to improve the investment climate, deepen market exchange, and make the property-rights regime sufficiently predictable to attract substantial domestic and foreign capital.

The overall motivation of the Chinese state is captured by a well-known quote attributed to Deng Xiaoping: \emph{``Poverty is not socialism. To be rich is glorious.''} In short, the Communist state expanded property rights, while retaining its political monopoly, because it wanted to grow the economy, raise incomes, and create prosperity.

\section{Discussion}\label{sec:conclusion}
We conclude by briefly discussing how our framework can be extended to consider the role of identity groups and the implications of rights expansion for growth dynamics.

\paragraph{Identity groups.} People often belong to identity groups based on ethnicity, religion, or other characteristics. Moreover, there is substantial evidence of in-group bias \citep{bernhard2006group, yamagishi2008does}, which can manifest itself as altruism towards members of one's own group. We can incorporate this into our model by assuming that agents care about their own material payoffs (as in \Cref{sec:model}) and, in addition, place some weight on the material payoffs of other members of their `group'.

In the presence of identity groups that cross the boundaries between the elite, secure and insecure groups, the elite's choice of whether and how to extend rights depends on the identity-group composition of society. When the elite belong to a larger group that includes some agents who are initially insecure, they are more inclined to extend rights and provide public goods. This is because, through in-group altruism, the elite care about the insecure members of their group, who benefit from public good provision. To illustrate, consider two countries: one in which the elite belong to a minority group and another in which they belong to a majority group comprising both elite and many insecure members. The elite in the second country are more likely to extend rights than those in the first.\footnote{\citet{MukandRodrik2020}'s theory of unbundled political rights also emphasises societal cleavages (rich versus poor and majority versus minority ethnic groups). Ethnic cleavages, in particular, play a key role in the extension of civil rights and the establishment of liberal democracy. This is because the elite may have an incentive to extend civil rights to ethnic minority groups if those groups share the elite's preference for low taxation.}

However, while elites belonging to a larger identity group are more likely to extend rights, they need to extend rights to fewer people. The reason is that the elite extend rights only far enough to make their promise to provide public goods credible. When the elite care about some insecure agents because they belong to the same identity group, the promise to provide public goods is already more credible, reducing the number of agents who must be granted rights to induce the switch away from expropriation.

When rights are extended, they are naturally extended first to members of the elite's own identity group. Importantly, however, members of other identity groups also benefit from the resulting shift away from expropriation towards public good provision. This generalises a central insight from the baseline model: agents need not receive rights themselves to benefit from the extension of rights to others.

\paragraph{Growth dynamics.} The baseline model abstracts from technological progress and does not allow the productivity parameter, $A$, to depend on investment and evolve over time. It is, however, straightforward to embed our one-shot game in a finite- or infinite-horizon framework and allow $A$ to evolve over time through learning-by-doing \`a la \citet{romer1986increasing}, so that next period's value of $A$ depends on investment today.

In this setting, technology would initially grow slowly, before any rights are extended, because only the elite invest and there is therefore little learning-by-doing. If, over time, the technological growth that does occur nevertheless pushes society across one of the thresholds set out in \Cref{prop:main}, rights are expanded, and all agents start investing. This higher level of investment, in turn, accelerates technological progress. Thus, the expansion of rights increases the \emph{rate of output growth}, as well as the level of output.

An implication, then, is that there can be a symbiotic relationship between technology and institutions --- a society can have low growth because it has `bad' institutions, and have `bad' institutions that do little to protect property rights for most citizens because it has low productivity, generating an institutional-development trap \citep{gradstein2008institutional, besley2014causes}.

\paragraph{The extent of property rights.} Our model assumes that property rights provide absolute protection from expropriation. But it would be straightforward to instead assume that property rights protect a proportion $(1-\chi_s)$ of an agent's income from expropriation. So long as $\chi_s < \tau_s$, so secure agents keep more of their income under public good provision than under expropriation, the core mechanism of the model would be unchanged (implicitly, with $\chi_e = 0$). Secure agents would still be willing to invest, no matter what. This extension to $\chi_s \in (0,\tau_s)$ would therefore make public good provision relatively less attractive whenever there are secure agents. So any unbundled extension of property rights would need to be larger in order to be credible. In turn, this would make unbundled rights extensions less attractive to the elite -- narrowing the range of parameter values where they would be offered.%\footnote{We are very grateful to Mark Gradstein for suggesting this.}

\newpage
\singlespacing
\bibliographystyle{agsm} %abbrvnat}
\addcontentsline{toc}{section}{References}
\bibliography{bib}

\appendix
\onehalfspacing

% Appendix numbering for figures and tables
\renewcommand{\thefigure}{\Alph{section}.\arabic{figure}}
\renewcommand{\thetable}{\Alph{section}.\arabic{table}}

% Reset figure/table counters at the start of each appendix section
\makeatletter
\@addtoreset{figure}{section}
\@addtoreset{table}{section}
\makeatother

\newpage
\section{Proofs} \label{sec:proof}
We characterise equilibrium behaviour. Doing so proves the claims in \Cref{rem:1}, \Cref{prop:1}, and \Cref{prop:main}.

\paragraph{Setup.} We maintain Assumption~\ref{ass}: (i)~$\tau_d < 1-\tfrac1A$ and (ii)~$E_0<\tfrac{1}{G\tau_d}$ throughout. For convenience, define $E^{\dagger}\;:=\;\frac{1}{G\tau_d}$, so Assumption~\ref{ass}(ii) reads $E_0<E^{\dagger}$. We solve \Cref{prop:main} by backward induction. Remark~\ref{rem:1} and \Cref{prop:1} follow directly.

%---------------------------------------------------------------
\paragraph{Stage 3: the policy vote.}
The sizes of groups $(E,S,D)$, as well as investments, and hence incomes $(Y_e,Y_s,Y_d)$ are fixed. The payoff for a member of the elite is $\Pi_e = -I_e + Y_e + B \ G (D t_d Y_d + S t_s Y_s) + \tfrac{D}{E} (1-B) Y_d$.
%Elite payoffs from public goods and expropriation are, respectively, $\Pi_e^P=-I_e+Y_e+G(D \, t_d Y_d+S \, t_s Y_s)$ and $\Pi_e^X=-I_e+Y_e+\tfrac{D}{E}Y_d$. 
First, it is immediate that the elite pick the highest tax rate possible: so $t_d^* = \tau_d, t_s^* = \tau_s$. For convenience, we will impose this throughout the rest of the proof.  Then notice that $\Pi_e$ is linear in $B$, and recall our tie-breaking assumption that the elite allocate state capacity to the bureaucracy when indifferent. Then we have $B^* = 1$ if $\tfrac{d \Pi_e}{d B} = G(D\tau_d Y_d+S\tau_s Y_s) - \tfrac{D}{E}Y_d \geq 0$, and $B^* = 0$ otherwise.
This rearranges to: $B^* = 1$ if
\begin{align}\label{eq:public_goods_choice}
    GE\Big(\tau_d+\tau_s\,\tfrac{S}{D}\,\tfrac{Y_s}{Y_d}\Big)\;\ge\;1,
\end{align}
and $B^* = 0$ otherwise.\footnote{From here, we will divide through by $D$ in various places, and so exclude the case where $D=0$. In the $D=0$ case we trivially have $B^* = 1$, and do not need to determine $I_d^*$ (as there are no insecure agents). It is also straightforward to show that choosing $D=0$ cannot be optimal: because $\tau_d > \tau_s>\tau_e$, choosing $D=0$  is dominated by an allocation with some insecure and fewer secure (or fewer elite) agents.}

%---------------------------------------------------------------
\paragraph{Stage 2: investment.}
Elite agents always choose $I_e^*=1$ (since $A-1>0$). Secure agents always choose $I_s^*=1$ (as they face a marginal return of \emph{at least} $(1-\tau_s)A-1>0$).\footnote{This is their return if the elite choose $B=1, t_s = \tau_s$ in stage 3. With $B<1$ and/or $t_s < \tau_s$, the return to investment for secure agents would be higher.} 
Anticipating the stage 3 choices, insecure agents face a return to investment of $(1-\tau_d) B A - 1$. So $I^*_d = 1$ if they anticipate $B(1-\tau_d)> \tfrac{1}{A}$, $I^*_d = 0$ if $B(1-\tau_d) < \tfrac{1}{A}$, and $I^*_d \in [0,1]$ if it holds with equality. 

\noindent \textbf{Case (i)} Suppose $GE(\tau_d+\tfrac{S}{D}\tau_s)\ge 1$.
%\begin{align}\label{eq:stage2a}
%    GE(\tau_d+\tfrac{S}{D}\tau_s)\ge 1.
%\end{align}
Then $B^* = 1$ for all investment choices by the insecure agents.\footnote{Recall that $I_s^* = 1$, and hence $Y_s^* = A+M$. Therefore $\tfrac{Y_s}{Y_d} \in [1, \tfrac{A}{M}+1]$ is decreasing in $I_d$. So if this condition holds, then \Cref{eq:public_goods_choice} holds for all $I_d$.} 
So $I_d^* = 1$. 

\noindent \textbf{Case (ii)} Suppose $GE\left(\tau_d +\tfrac{S}{D}\tau_s \left(\tfrac{A}{M}+1\right)\right)< 1$.
%\begin{align}\label{eq:stage2b}
%    GE\left(\tau_d +\tfrac{S}{D}\tau_s \left(\tfrac{A}{M}+1\right)\right)< 1.
%\end{align} 
Then $B^* =0$ for all investment choices by the insecure agents. So $I_d^* = 0$. 

\noindent \textbf{Case (iii)} Suppose
\begin{align}\label{eq:stage2c}
GE(\tau_d+\tfrac{S}{D}\tau_s) < 1 \leq GE\left(\tau_d +\tfrac{S}{D}\tau_s \left(\tfrac{A}{M}+1\right)\right).
\end{align}
Here, we must have interior choices that `balance', leaving both the insecure and elite agents indifferent. To see this, first suppose that insecure agents make investment choices such that $GE(\tau_d+\tfrac{S}{D}\tau_s \tfrac{A+M}{Y_d}) < 1$ (which requires $I_d>0$ for at least some insecure agents). Then the current elite would choose $B=0$, leaving the insecure agents who made positive investments with a profitable deviation. Second, suppose that instead insecure agents make investment choices such that $GE(\tau_d+\tfrac{S}{D}\tau_s \tfrac{A+M}{Y_d}) \geq 1$ (which requires $I_d<1$ for at least some insecure agents). Then the current elite would choose $B=1$, leaving the insecure agents who made less than `full' investments with a profitable deviation.

So insecure agents must make investments such that the current elite are indifferent in stage 3, and so willing to choose $B \in (0,1)$. The unique (symmetric) value for this is:
%Then the unique (symmetric) value of $I_d$ that makes the current elite indifferent between expropriation and public good provision, and hence willing to mix in stage three is:
\begin{align*}
    I_d^{INT} = \frac{1}{A} \left[
\frac{GE\tau_s(S/D)(A+M)}{1-GE\tau_d} -M \right].
\end{align*}
This follows from rearranging \Cref{eq:public_goods_choice} when it holds with equality and with $Y_s = A+M$ (because the secure agents will always choose $I_s^* = 1$). Note that this does not require that the insecure agents actually play symmetrically at $I_d^{INT}$. Rather, it requires that they play like that \emph{on average}.

Given this, the current elite must also choose an interior value in order to make the insecure agents willing to play $I_d^{INT}$ (recall that we drop the third-stage tie-breaking assumption when failing to do so would prevent an equilibrium from existing). Recall from \Cref{eq:prefs}:
\begin{align*}
\frac{d \Pi_d}{d I_i} = B(1-\tau_d)A - 1.
\end{align*}
The unique value of $B$ that makes an insecure agent indifferent between different levels of investment is $B^{INT} = \frac{1}{A(1-\tau_d)}$.

%---------------------------------------------------------------
\paragraph{Stage 1: extending rights.}
The initial elite choose $(E,S)$ with $E\ge E_0$, $S\ge0$, $E+S\le1$, to maximise the (common) elite payoff, anticipating
stages 2 and 3. Choices of $(E,S)$ must satisfy the conditions in exactly one of cases (i), (ii), or (iii) above.

We consider \textbf{case (iii)} first. There, the `interior' continuation gets played. As the current elite is indifferent between all $B \in [0,1]$, its payoff can be evaluated using its expropriation payoff:
\[
\begin{aligned}
\Pi_e^{MIX} &= (A+M-1) + \frac{D}{E} \left(AI_d^{\mathrm{MIX}}+M\right)\\
&= (A+M-1) + \frac{GS\tau_s(A+M)}{1-GE\tau_d}.
\end{aligned}
\]
Holding $E$ fixed, $\Pi_e^{MIX}$ is strictly increasing in $S$. Any allocation of rights that results in the `interior' continuation cannot be optimal. The initial elite can increase $S$ to $\underline{S}(E)$ and obtain a strictly higher payoff.

\noindent \textbf{Case (ii)}, where $(E,S)$ yields the \emph{expropriation outcome} ($B^* = 0$ in stage~3). In the expropriation outcome, $I_d^* = 0$, and hence $\Pi_e^* = (A+M-1) + \frac{1-E-S}{E}M$. This is strictly decreasing in both $E$ and $S$. So the best expropriation outcome is at $(E,S) = (E_0,0)$. Notice that by \Cref{ass}, $GE_0\tau_d < 1$, then $GE\left(\tau_d +\tfrac{S}{D}\tau_s \left(\tfrac{A}{M}+1\right)\right)< 1$ holds, and $I_d^* = 0$ is consistent, and $B^*=0$ is indeed played.

\noindent \textbf{Case (i)}, where $(E,S)$ yields the \emph{public-good outcome} ($B^* = 1$ in stage~3). In the public goods outcome, $I_i^* = 1$ for all agents, and hence $\Pi_e^* = (A+M-1) + G(A+M)(D \tau_d + S\tau_s)$. Recalling that $D = 1 - E-S$ and $\tau_d > \tau_s$, it is clear that this $\Pi_e^*$ is strictly decreasing in $E$ and in $S$. However, to get investment by insecure agents in stage~2, we need $GE(\tau_d+\tfrac{S}{D}\tau_s)\ge 1$. So here, the elite chooses $(E,S)$ such that this binds, i.e., $GE(\tau_d+\tfrac{S}{D}\tau_s)=1$.

For any given $E$, let $\underline{S}(E)$ be the minimum value of $S\ge0$ such that $GE(\tau_d+\tfrac{S}{D}\tau_s)=1$. Some rearranging yields
\begin{align}\label{eq:S_lower_bound}
    \underline{S}(E) = 
    \begin{cases}
    (1-E)\dfrac{1-GE\tau_d}{1-GE(\tau_d-\tau_s)}, & E\leq E^{\dagger},\\
  0, & E > E^{\dagger}.   
    \end{cases}
\end{align}
For $E<E^{\dagger}$, we have clearly $\frac{d\underline{S}(E)}{dE} < 0$.
%\begin{align}
%\frac{d\underline{S}(E)}{dE}
%&=
%-\frac{
%(1-GE\tau_d)\left[1-GE(\tau_d-\tau_s)\right]
%+(1-E)G\tau_s
%}{
%\left[1-GE(\tau_d-\tau_s)\right]^2
%} < 0.
%\end{align}
%since $GE_0\tau_d < 1$.
So for the public goods outcome, the elite choose $S = \underline{S}(E)$, and the elite payoff is:
\begin{align}
    \Pi_e^* %&= (A+M-1) + G(A+M)(\tau_d (1 - E - \underline{S}(E)) + \tau_s \underline{S}(E)) \\
    &= (A+M-1) + G(A+M)(\tau_d (1 - E) - (\tau_d - \tau_s) \underline{S}(E)).
\end{align}
It immediately follows that $E > E^{\dagger}$ cannot be optimal. Then, consider values of $E \leq E^{\dagger}$. Substituting $\underline{S}(E)$ into the expression for $\Pi_e^*$, we have:
\begin{align}
    \Pi_e^* &= (A+M-1) + G(A+M)(1 - E)\left(\tau_d  - (\tau_d - \tau_s) \dfrac{1-GE\tau_d}{1-GE(\tau_d-\tau_s)}\right).
\end{align}
%The derivative with respect to the size of the elite is:
%\begin{align}\label{eq:payoff_derivative}
%   \frac{d\Pi_e}{dE} = G(A+M)\left[-\tau_d + (\tau_d-\tau_s)\frac{1-GE\tau_d}{1-GE(\tau_d-\tau_s)} + \frac{(1-E)(G)(\tau_s)(\tau_d-\tau_s)}{\big(1-GE(\tau_d-\tau_s)\big)^{2}},\right] 
%\end{align}
\noindent which can be simplified to 
\begin{align}
    \Pi_e^* &= (A+M-1) + G(A+M) \tau_s \left( \frac{1 - E}{1 - GE(\tau_d - \tau_s)}   \right)
\end{align}
\noindent and hence
\begin{align}\label{eq:payoff_derivative_simplified}
\frac{d\Pi_e^*}{dE}=
\frac{
G(A+M)\tau_s\left[G(\tau_d-\tau_s)-1\right]
}{
\left[1-GE(\tau_d-\tau_s)\right]^2
}.
\end{align}

\textbf{Signing the derivative.} From equation \eqref{eq:payoff_derivative_simplified}, we see that $\frac{d\Pi_e}{dE} \geq 0$ if and only if $G(\tau_d-\tau_s) \geq 1$, with equality if and only if $G(\tau_d-\tau_s) = 1$. %\footnote{This simply involves rearranging terms. We relegate this derivation to the Online Appendix.}
This implies that, within the public goods outcome, the elite prefers $(E,S) = (E^\dagger,0)$ if $G(\tau_d-\tau_s) \geq 1$, and prefers $(E,S) = (E_0,\underline{S}(E_0))$ if $G(\tau_d-\tau_s) < 1$. 

\paragraph{Comparing the outcomes.} All that remains is to compare the payoffs from the public goods outcome and the expropriation outcome. This yields the threshold conditions in Proposition \ref{prop:main}. Let $\Pi_e^X$ denote the elite's payoff in the `expropriation outcome', and $\Pi_e^P$ denote the elite's payoff in the `public goods outcome'. Then:

\textbf{Case (a): $G(\tau_d-\tau_s) < 1$.}
\begin{align*}
    \Pi_e^X &= (A+M-1) + \frac{1-E_0}{E_0}M, \\
    \Pi_e^P &= (A+M-1) + G(A+M)((1 - E_0 - \underline{S}(E_0))\tau_d + \underline{S}(E_0)\tau_s).
\end{align*}
%To compare these payoffs, note that the binding rights constraint does most of the work. Write $D_0 := 1 - E_0 - S(E_0)$ for the mass of insecure agents after the extension. 
By definition, the allocation $(E_0,\underline{S}(E_0))$ must give the elite the same payoff for all values of $B$ when the insecure agents invest ($I_d^* = 1$). So the elite payoff when providing public goods must be:
%Recall that $S(E_0)$ is defined by $GE_0\big(\tau_d + \tfrac{S}{1-S-E_0}\tau_s\big) = 1$. Multiplying through by $(1-S(E_0)-E_0)/(GE_0)$ gives $D_0\tau_d + S(E_0)\tau_s = (1-S(E_0)-E_0)/(GE_0)$. With all agents investing, so that $Y_s = Y_d = A+M$, total revenue is therefore $(A+M)(1-S(E_0)-E_0)/(GE_0)$ and
\begin{equation*}
  \Pi^P_e = (A + M - 1) + \frac{1-S(E_0)-E_0}{E_0}(A+M).
\end{equation*}
%This is simply the statement that, at an allocation where \Cref{eq:choose_PG} binds, the elite is indifferent between the two policies, so its public-goods payoff equals its expropriation payoff evaluated at the new allocation---where the insecure now invest. The comparison with $\Pi^X_e = (A + M - 1) + \tfrac{1-E_0}{E_0}M$ thus reduces to
So then we have $\Pi^P_e \geq \Pi^X_e$ if and only if $(A+M)\,(1-S(E_0)-E_0) \;\ge\; M\,(1-E_0)$.
%which has a transparent interpretation: extending rights is worthwhile if and only if the gain from a richer expropriable base (income per insecure agent rises from $M$ to $A+M$) outweighs the loss from a smaller one (their mass falls from $1-E_0$ to $D_0$).
Using \Cref{eq:S_lower_bound}, we have 
\begin{equation*}
  1-S(E_0)-E_0 = (1-E_0)\left[1 - \frac{1-GE_0\tau_d}{1-GE_0(\tau_d-\tau_s)}\right]
      = (1-E_0)\,\frac{GE_0\tau_s}{1-GE_0(\tau_d-\tau_s)},
\end{equation*}
where the denominator is strictly positive because $G(\tau_d-\tau_s)<1$ and
$E_0<1$. Substituting this in and cancelling $(1-E_0)>0$, the condition
becomes $(A+M)\,GE_0\tau_s \ge M\big[1-GE_0(\tau_d-\tau_s)\big]$. Further rearranging yields:
$GE_0\big[A\tau_s + M\tau_s + M\tau_d - M\tau_s\big] \ge M$. Finally, we have $\Pi^P_e \geq \Pi^X_e$ if and only if
\begin{align*}
     GE_0\Big(\tau_d+\tau_s\,\tfrac{A}{M}\Big)\ \ge\ 1,
\end{align*}
So we have $(E^*, S^*) = (E_0, \underline{S}(E_0))$ (where $\underline{S}(E_0)$ is defined in equation \ref{eq:S_lower_bound}) if and only if this condition holds, and $(E^*, S^*) = (E_0,0)$ otherwise.

\textbf{Case (b): $G(\tau_d-\tau_s) \geq 1$.}
\begin{align}
    \Pi_e^X &= (A+M-1) + \frac{1-E_0}{E_0}M, \\
    \Pi_e^P &= (A+M-1) + G(A+M)(1 - E^\dagger)\tau_d.
\end{align}
Then, by rearranging terms, we have $\Pi_e^P \geq \Pi_e^X$ if and only if $\tfrac{E_0}{1 - E_0}(\tfrac{A}{M}+1)(G\tau_d-1)\ge 1$. So we have $(E^*, S^*) = (E^\dagger,0)$ if and only if this condition holds, and $(E^*, S^*) = (E_0,0)$ otherwise.\footnote{Notice that in this case where $E^* = E^\dagger$, we must have $E^\dagger < 1$ (and hence feasible). This is because we have $G\tau_d \geq 1+G\tau_s>1$, by the restriction for case (b). And as $E^\dagger := \tfrac{1}{G\tau_d}$ we therefore have $E^\dagger < 1$.}

\newpage
\begin{center}
    \Huge Online Appendix
\end{center}

% % Restart appendix numbering
% \setcounter{section}{0}
% \renewcommand{\thesection}{\Alph{section}}

\section{Details on the Data}\label{sec:AppB}

%------------------------------- VDEM  
%\subsection{Data}
We use data from the Varieties of Democracy (V-Dem) project, version 15 \citep{vdem2025}. This dataset uses expert coding anchored in historical documentation to produce annual institutional measures for 175 countries over more than two centuries (coverage begins as early as 1789 for some countries). Our panel contains more than 25,000 country-year observations.
As a measure of economic (property) rights, we use V-Dem's property rights index (\texttt{v2xcl\_prpty}), which is a  Bayesian-IRT aggregate of expert assessments of whether citizens' property is protected by law and whether those guarantees are enforced in practice. It therefore captures both \emph{de jure} and \emph{de facto} protection. Year-on-year changes in this index thus reflect shifts in effective protection rather than purely constitutional wording.\footnote{Note that there are some gaps in the data. In this case, we perform our analysis only within \emph{continuous} country spells, defined as uninterrupted sequences of non-missing observations for a given country, to prevent artificial jumps at the boundaries of data gaps from contaminating our event definitions.}

\begin{figure}[H]
\begin{center}
    \caption{Property Rights, Suffrage, and Combined Political Rights in China and Russia}
    \label{fig:china_russia_levels}
    \begin{subfigure}{0.8\textwidth}
            \caption{China}
        \centering
        \includegraphics[width=\textwidth]{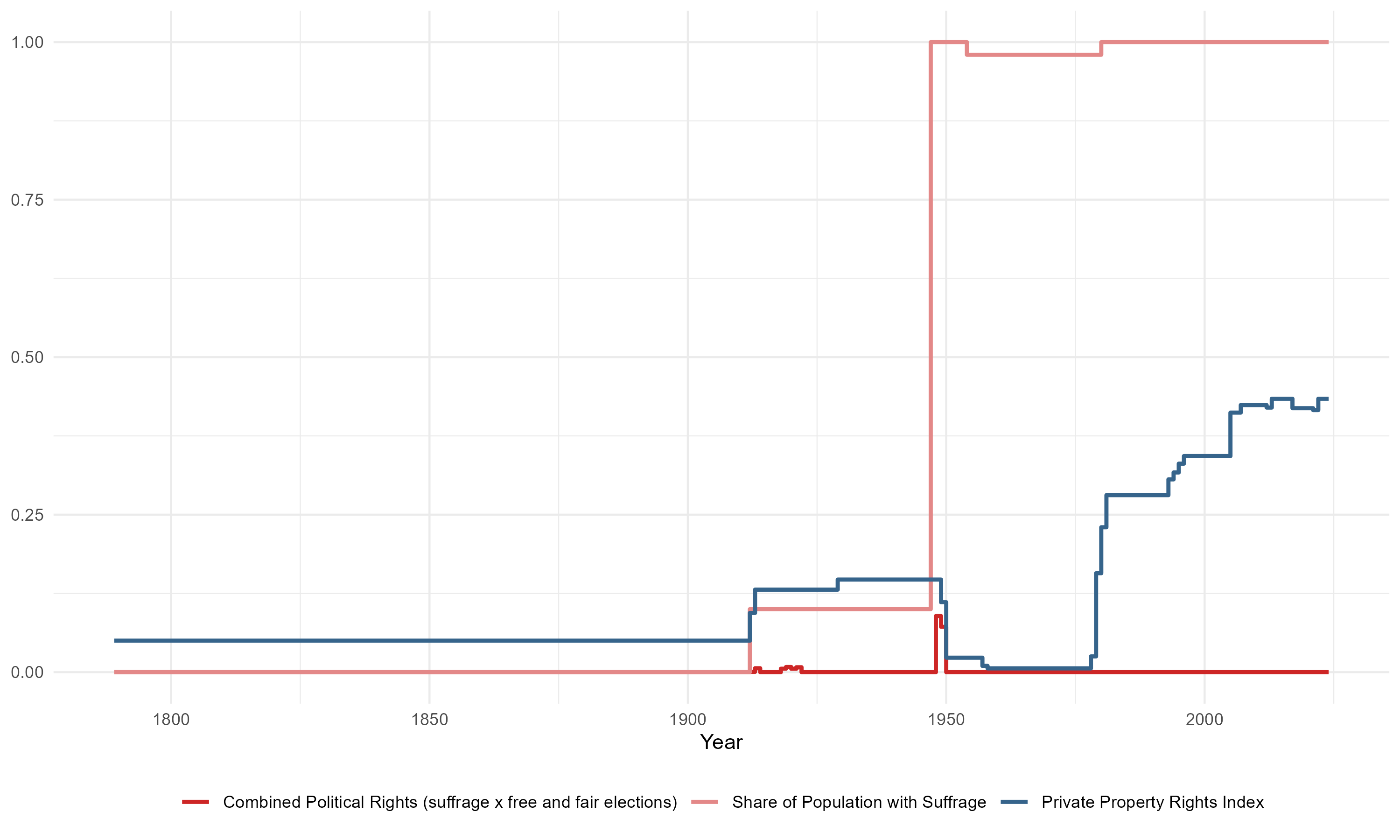}
        \label{fig:china}
    \end{subfigure}
    \vspace{0.5cm}
    \begin{subfigure}{0.8\textwidth}
            \caption{Russia}
        \centering
        \includegraphics[width=\textwidth]{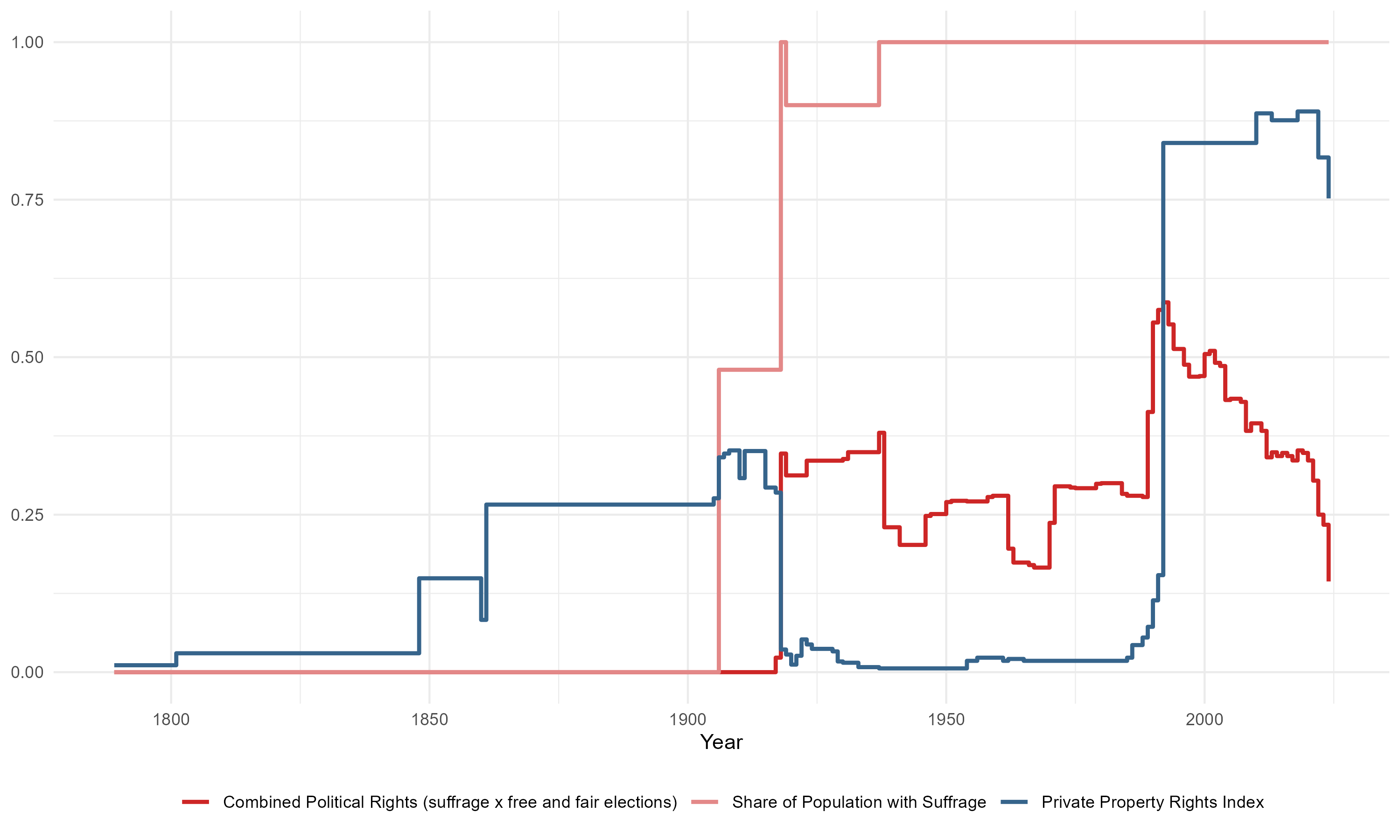}
        \label{fig:russia}
    \end{subfigure}
\end{center}

\footnotesize{\emph{Note}: The figure plots three V-Dem series for China and Russia: the private property-rights index; the suffrage share; and our combined political-rights measure, defined as suffrage share multiplied by the free-and-fair-elections index. \textit{Source:} Own calculations based on V-Dem \citep{vdem2025}.}

\end{figure}

As a measure of political rights, we use the product of V-Dem's suffrage share (\texttt{v2x\_suffr}) and the free-and-fair-elections index (\texttt{v2xel\_frefair}). Conceptually, this combined measure maps closely into the distinction between formal access to the franchise and effective participation in politics.\footnote{For instance, suffrage alone would classify the post-1989 transitions in parts of Eastern Europe as politically unchanged, because the franchise had long been formally universal under one-party rule, while electoral competitiveness alone would miss the nineteenth-century waves of enfranchisement that define the modern European polity.} 
We use the product because formal access to the franchise and effective electoral competition need not move together. Suffrage on its own misses changes in settings where voting rights remain broad on paper while elections cease to be genuinely competitive. The free and fair election index on its own in turn would scarcely register a franchise extension since it scores the quality of elections rather than the breadth of the electorate. To give an intuitive example, in Figure \ref{fig:china_russia_levels} we plot the combined political rights and suffrage alongside the property rights index for China and Russia. In both cases, the combined measure tracks changes in meaningful political inclusion more closely than suffrage alone, and the main text accordingly defines decoupling with respect to it. 

Our fiscal outcome in Section \ref{sec:descriptive_evidence} comes from the OECD's Global Revenue Statistics database \citep{oecd_grs}, which harmonises government revenue data for OECD members, as well as for a large number of Latin American, Caribbean, African, and Asia-Pacific economies. We use total tax revenue of the general government, that is, of all levels of government, expressed as a percentage of GDP. The total includes social security contributions, whereas non-tax revenue (e.g., tax from state-owned enterprises) is excluded.
The series covers 142 countries from 1990 to 2024 (3,906 country-years), of which 128 countries (3,598 country-years) can be matched to our V-Dem panel.

For our main public-goods measure, we take V-Dem's indicator of whether social and infrastructure expenditure in the national budget is primarily public-goods-oriented, or particularistic (\texttt{v2dlencmps}). Higher values indicate that spending is less narrowly targeted to specific firms, sectors, regions, parties, or social groups, and more broadly oriented toward benefitting all groups within society.
\footnote{More specifically, this variable is derived by country experts who are instructed to consider the entire social and infrastructure budget and the relative value of the two types of expenditure on an ordinal scale, ranging from 0 to 4. V-Dem aggregates the underlying ordinal assessments using a Bayesian item-response theory measurement model. Consequently, \texttt{v2dlencmps} is neither the percentage of the budget allocated to public goods nor the original ordinal response.  For our analysis, we use V-Dem's measurement-model estimate. 
}

For our supplementary analysis in Appendix Table \ref{tab_did_outcomes_stacked_uPR_NoLargePR_gg_i0_cp_c5_s1}, we consider alternative V-Dem variables that capture related dimensions of public-goods provision. These include measures of whether high-quality basic education and health are guaranteed broadly across society (\texttt{v2peedueq} and \texttt{v2pehealth}, respectively), and whether welfare policies are universalistic rather than means-tested (\texttt{v2dlunivl}).\footnote{Like our main outcome, these three indicators are based on ordinal country-expert assessments that V-Dem transforms into standardised interval-scale estimates.} 
We additionally use V-Dem's equal distribution of resources index (\texttt{v2xeg\_eqdr}), a composite measure of distributive equality that incorporates public-goods-oriented spending, universalistic welfare policy, education, healthcare, and broader inequalities in access to resources. Higher values represent a more equal distribution of (in)tangible resources.

%----------------------------------- Two selected countries

\clearpage

%-----------------------------------
% \newpage
% \input{Extra/Combined_vs_Suffrage}

%-----------------------------------
\section{Additional Figures}

%----------------------------------- Tax revenue - Robustness (Incl. add. FEs and more restrictive controls) 
\begin{figure}[H]
\begin{center}

        \caption{Property-Rights Extensions and Tax Revenue ---Robustness}
            \label{fig:robustness_tax}

    % Row 1
    \begin{subfigure}[t]{0.48\linewidth}
        \centering
         \caption{Adding cohort-specific region$\times$year FEs}
        \includegraphics[width=\linewidth]{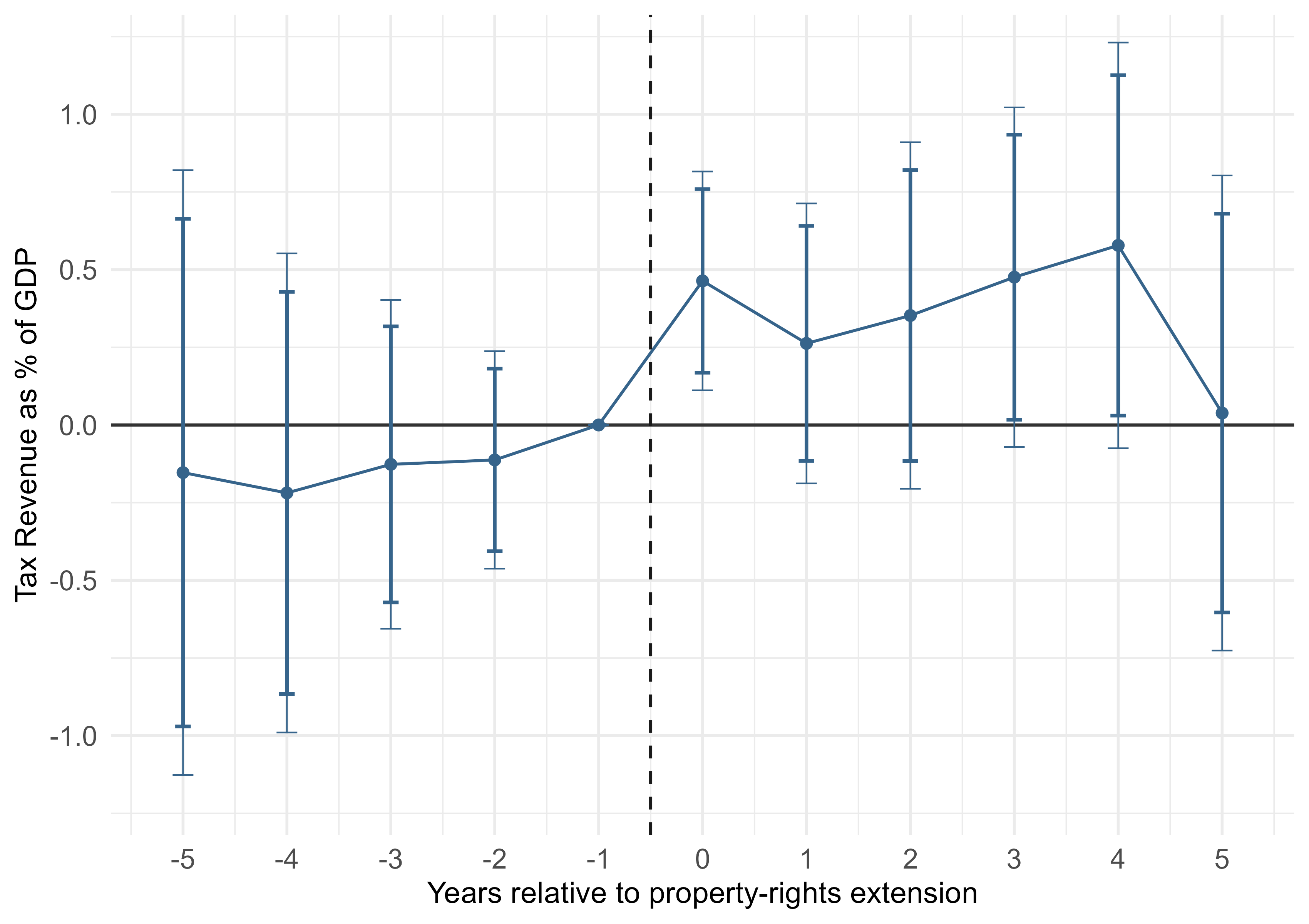}
    \end{subfigure}
    \hfill
    \begin{subfigure}[t]{0.48\linewidth}
        \vspace{0pt}
        \centering
        \caption{Adding country-specific linear time trends}
        \includegraphics[width=\linewidth]{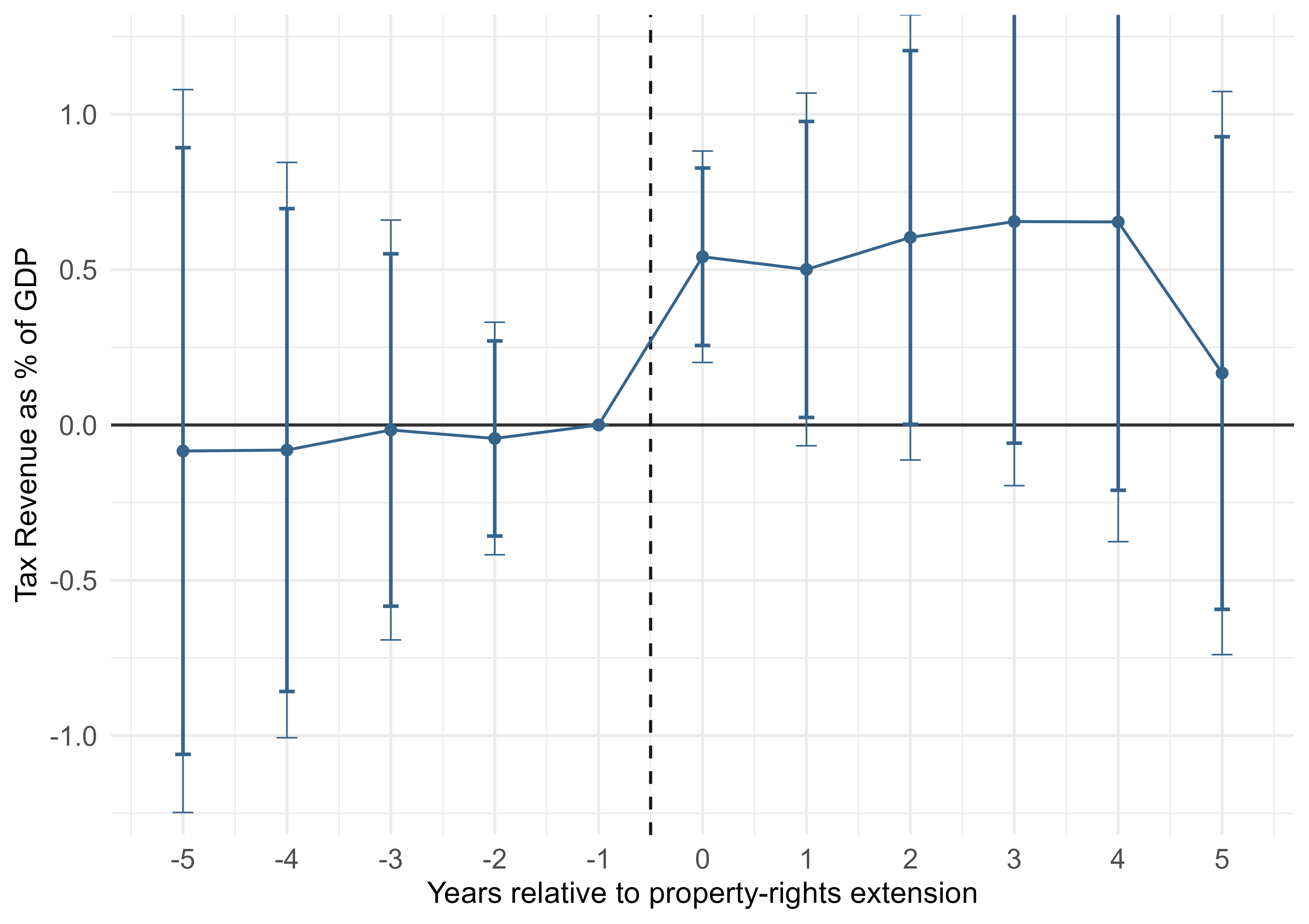}
    \end{subfigure}
    \vspace{1em}

    % Row 2
    \begin{subfigure}[t]{0.48\linewidth}
        \vspace{0pt}
        \centering
        \caption{More restrictive control units}
        \includegraphics[width=\linewidth]{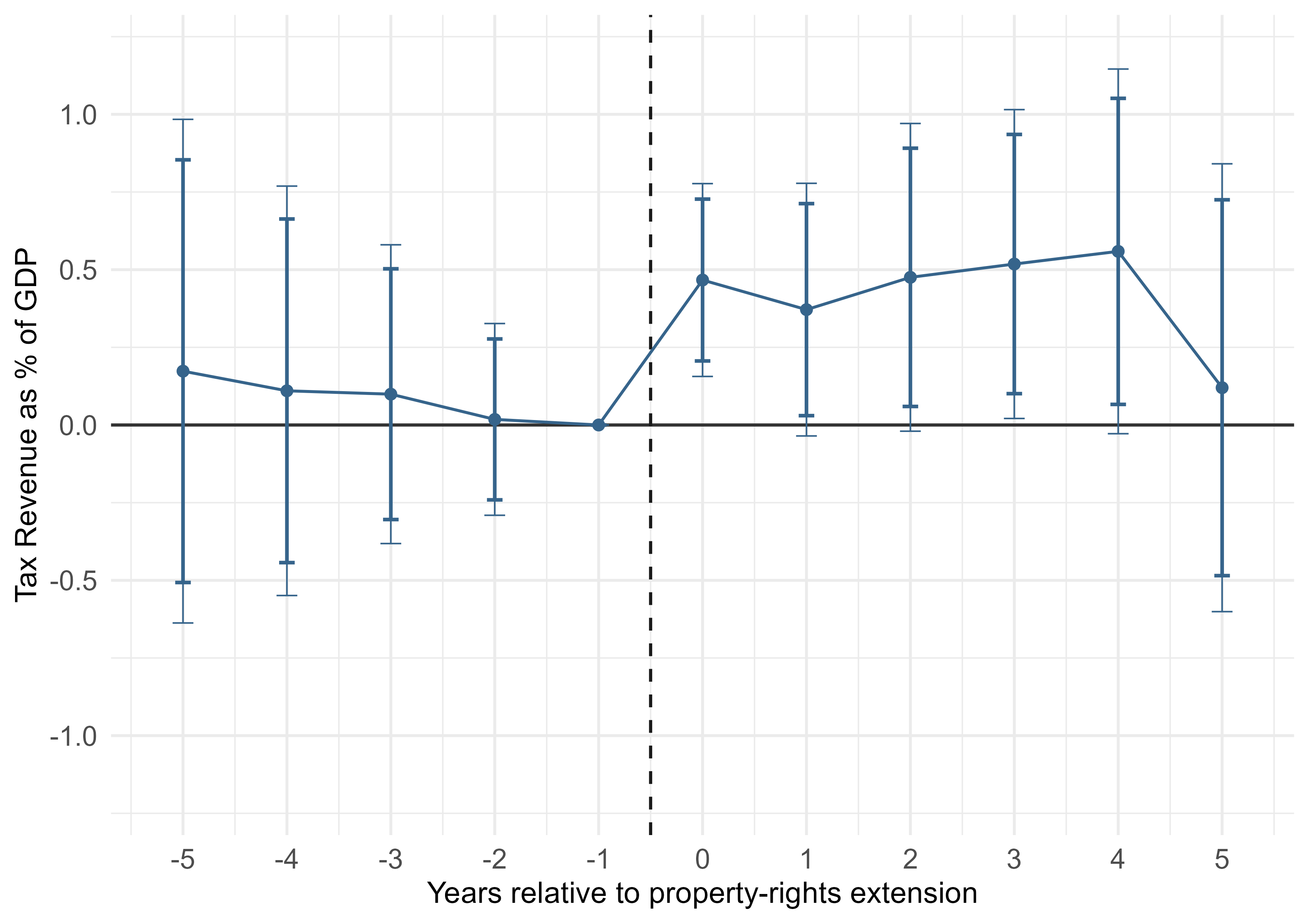}
    \end{subfigure}

\end{center}

\footnotesize{\emph{Note}: All panels use the baseline stacked difference-in-differences design where treated units are country-spells with a large decoupled property-rights extension (at least one SD above the mean year-on-year change), and the event window spans $\pm5$ years around the reform, normalised to zero at $t=-1$. Shaded bands show 90\% and 95\% cluster-robust confidence intervals (clustered on the country level). 
Panel (a) replaces the cohort$\times$year fixed effects with cohort$\times$region$\times$year fixed effects, absorbing time-varying shocks common to all countries within the same geographic region in each calendar year. 
Panel (b) augments the baseline specification with country-specific linear time trends. 
Panel (c) restricts the control group to country-spells that experienced neither a large property-rights expansion nor a large political-rights expansion in a $\pm5$-year window around the focal event.
}
\end{figure}

\clearpage

%------------------------------- Incl. add. FEs, and era split 
\begin{figure}[H]
\begin{center}

        \caption{Property-Rights Extensions and Public Good Spending---Robustness}
            \label{fig:robustness_pg}

    % Row 1
    \begin{subfigure}[t]{0.48\linewidth}
        \centering
         \caption{Adding cohort-specific region$\times$year FEs}
        \includegraphics[width=\linewidth]{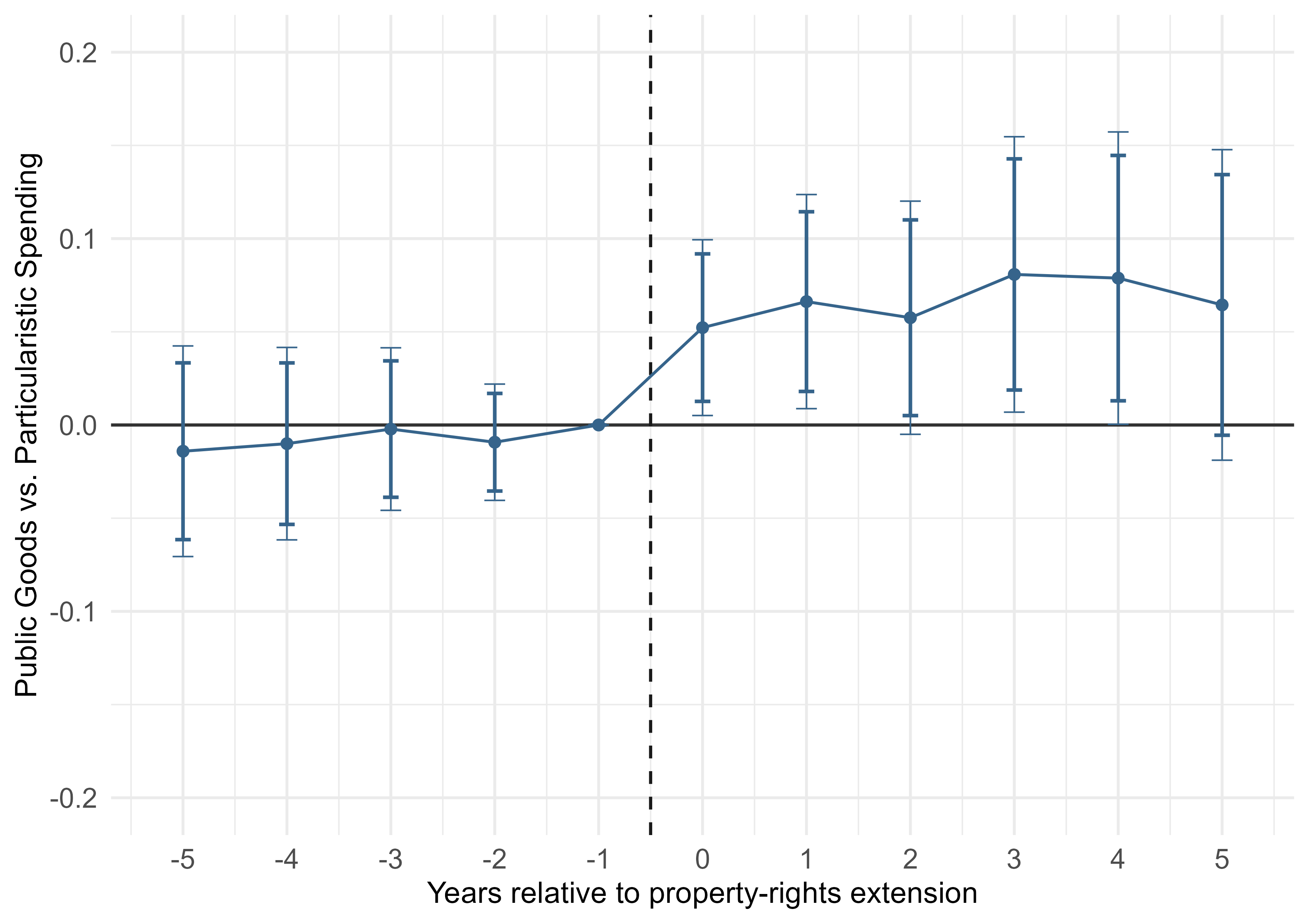}
    \end{subfigure}
    \hfill
    \begin{subfigure}[t]{0.48\linewidth}
        \vspace{0pt}
        \centering
        \caption{Adding country-specific linear time trends}
        \includegraphics[width=\linewidth]{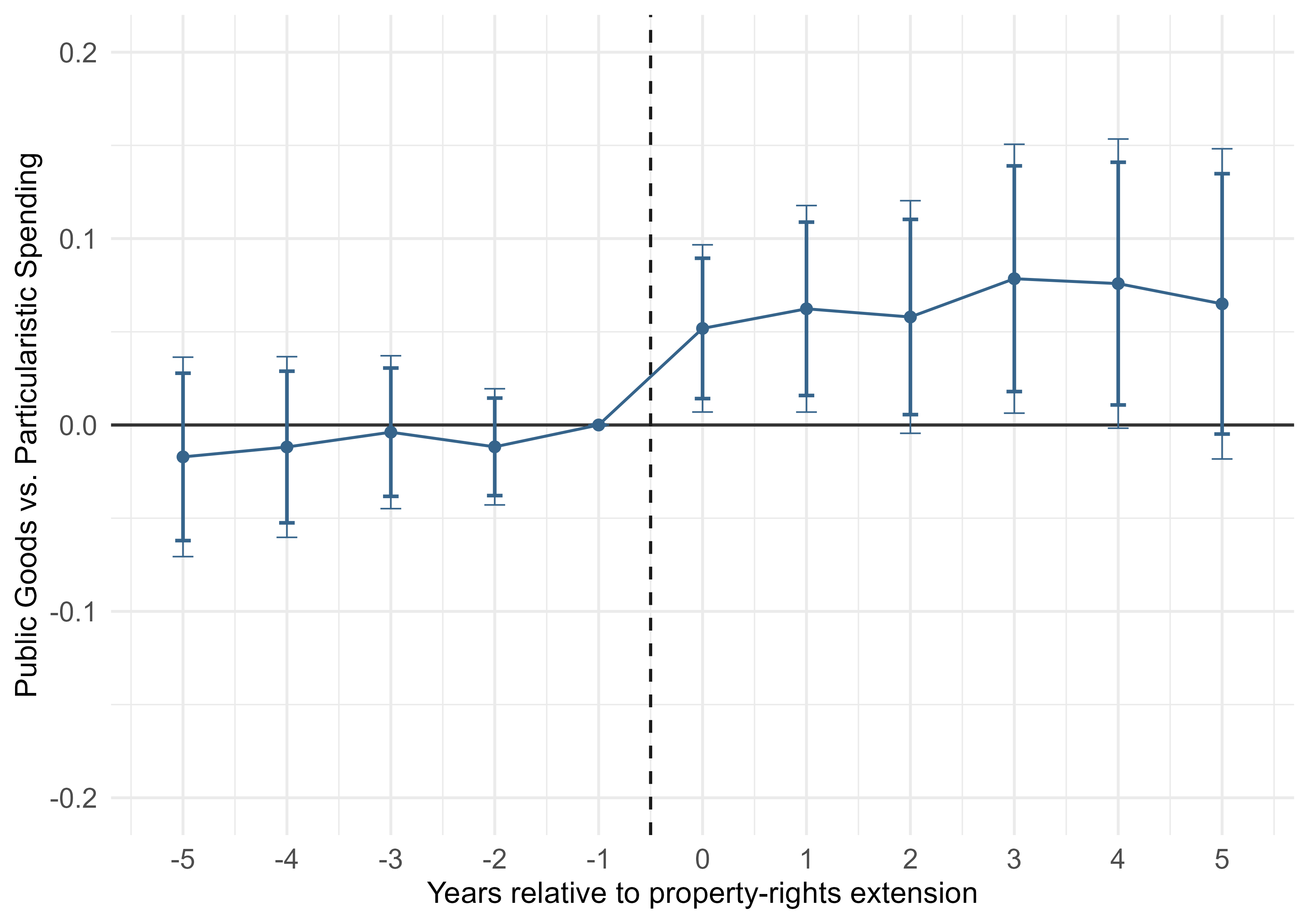}
    \end{subfigure}
    \vspace{1em}

    % Row 2
    \begin{subfigure}[t]{0.48\linewidth}
        \vspace{0pt}
        \centering
        \caption{More restrictive control units}
        \includegraphics[width=\linewidth]{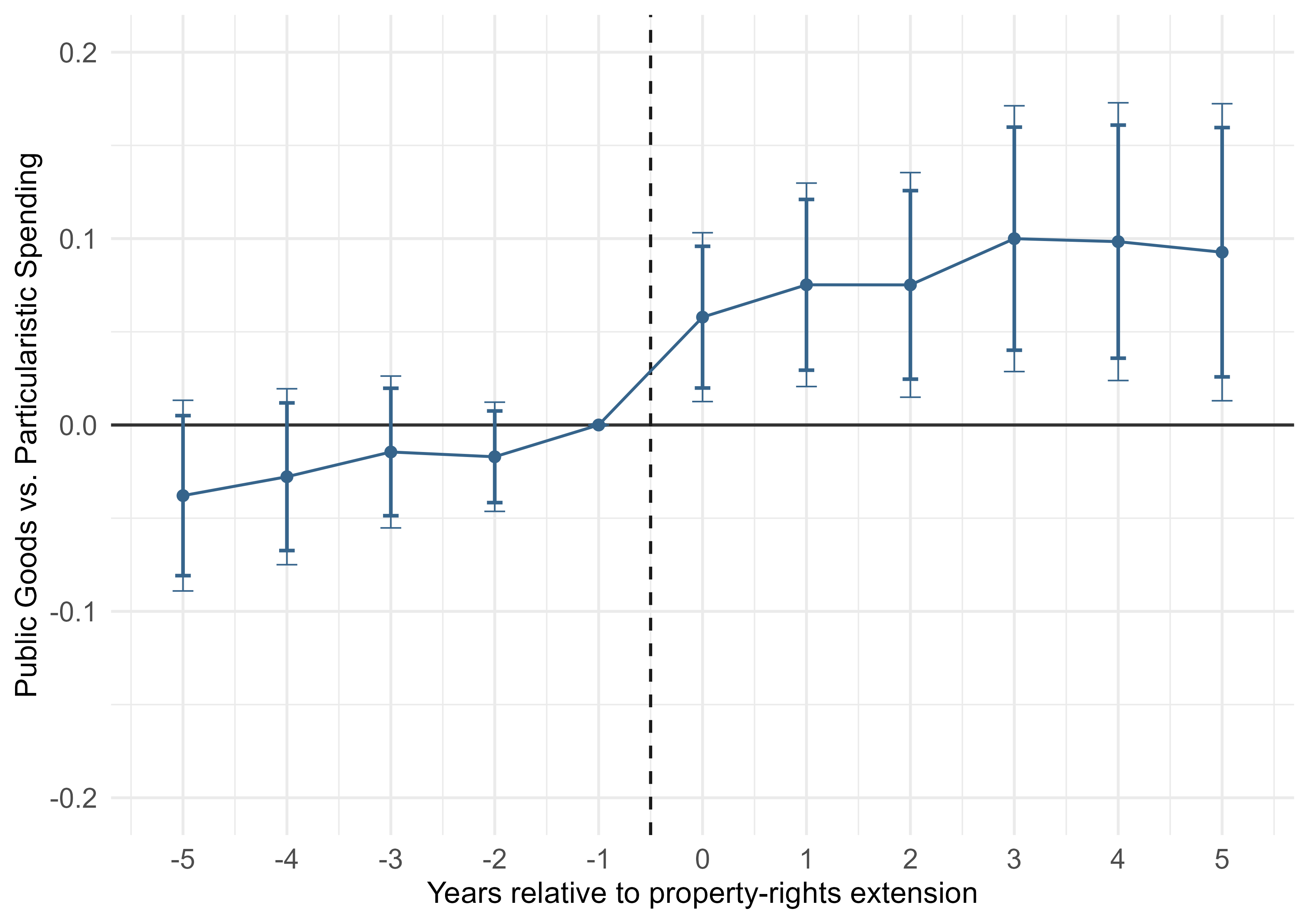}
    \end{subfigure}
    \hfill
    \begin{subfigure}[t]{0.48\linewidth}
        \vspace{0pt}
        \centering
    \caption{Pre and Post 1945}
        \includegraphics[width=\linewidth]{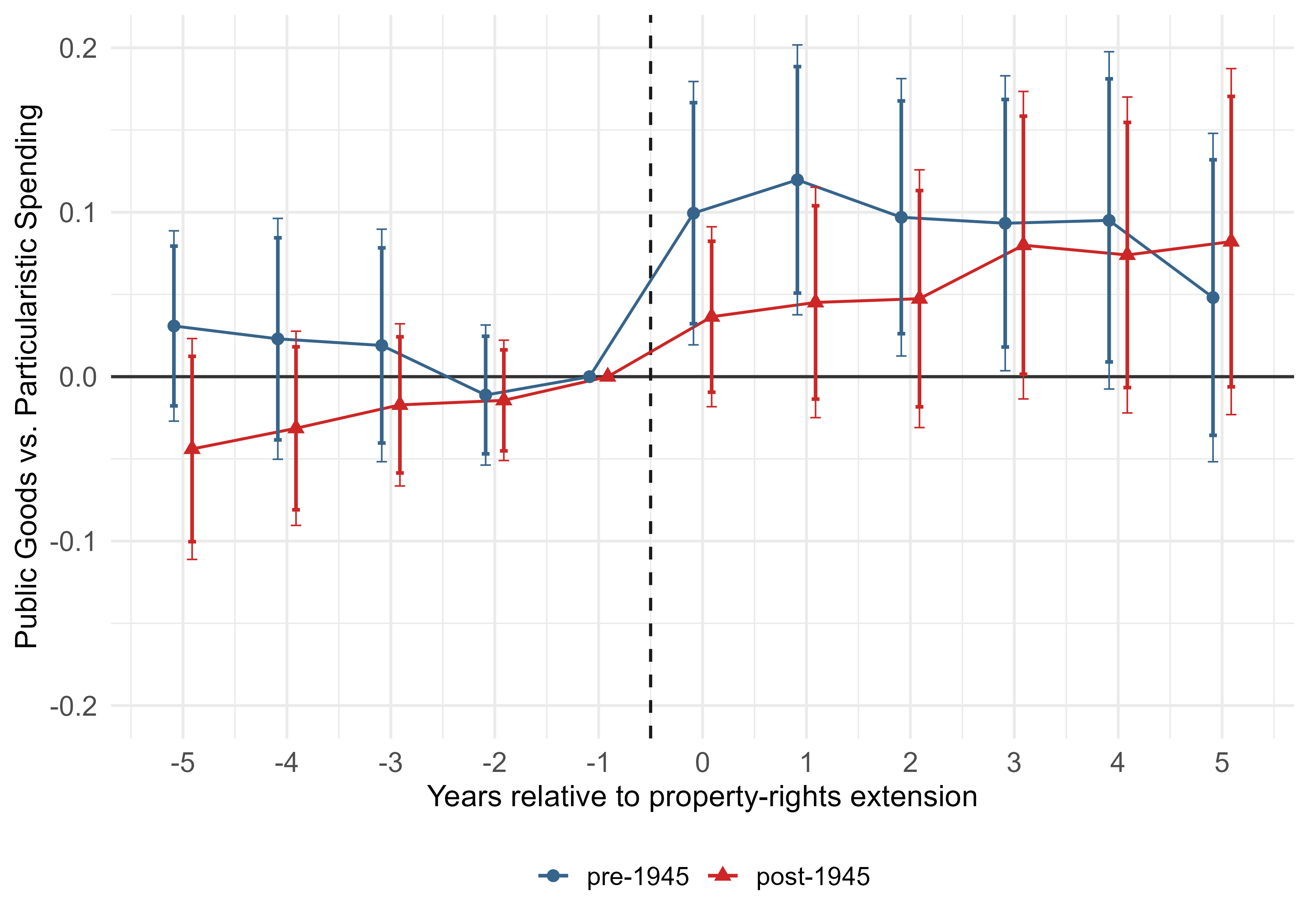}
    \end{subfigure}
\end{center}

\footnotesize{\emph{Note}: All panels use the baseline stacked difference-in-differences design where treated units are country-spells with a large decoupled property-rights extension (at least one SD above the mean year-on-year change), and the event window spans $\pm5$ years around the reform, normalised to zero at $t=-1$. Shaded bands show 90\% and 95\% cluster-robust confidence intervals (clustered on the country level). 
Panel (a) replaces the cohort$\times$year fixed effects with cohort$\times$region$\times$year fixed effects, absorbing time-varying shocks common to all countries within the same geographic region in each calendar year. 
Panel (b) augments the baseline specification with country-specific linear time trends. 
Panel (c) restricts the control group to country-spells that experienced neither a large property-rights expansion nor a large political-rights expansion in a $\pm5$-year window around the focal event. %, where `large' is defined symmetrically as one SD above the mean year-on-year change.  
Panel (d) splits the baseline sample by era, estimating the effect separately for expansions occurring before and after 1945.}
\end{figure}

\clearpage

%------------------------------- First Event only + Isolated Events 

\begin{figure}[H]

\begin{center}

        \caption{Property-Rights Extensions and Public Good Spending---Event Restrictions}
            \label{fig:robustness2}

    \begin{subfigure}[t]{0.48\linewidth}
        \centering
         \caption{First qualifying reform event}
        \includegraphics[width=\linewidth]{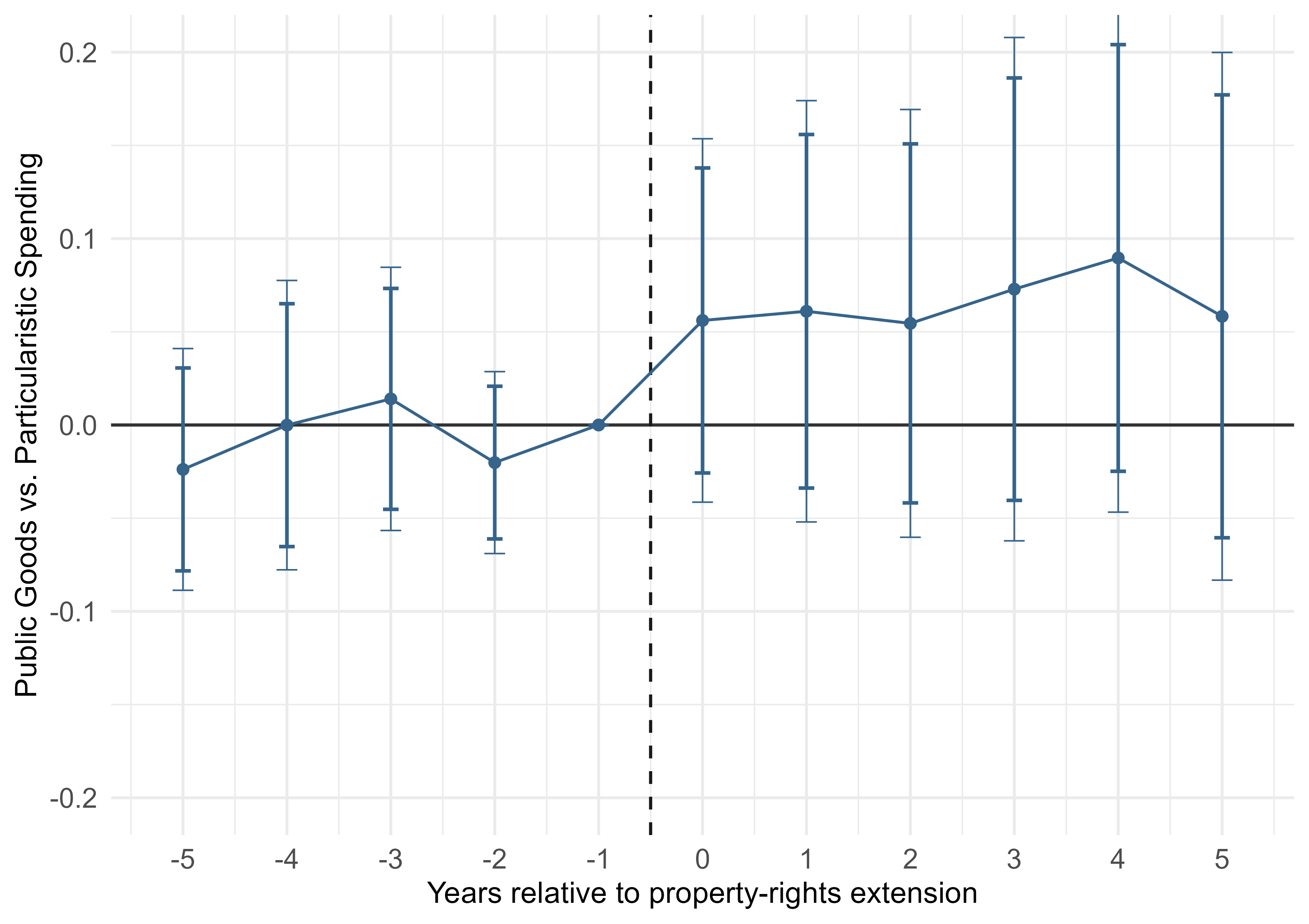}
    \end{subfigure}
    \hfill
    \begin{subfigure}[t]{0.48\linewidth}
        \vspace{0pt}
        \centering
        \caption{Non-overlapping treatment events}
        \includegraphics[width=\linewidth]{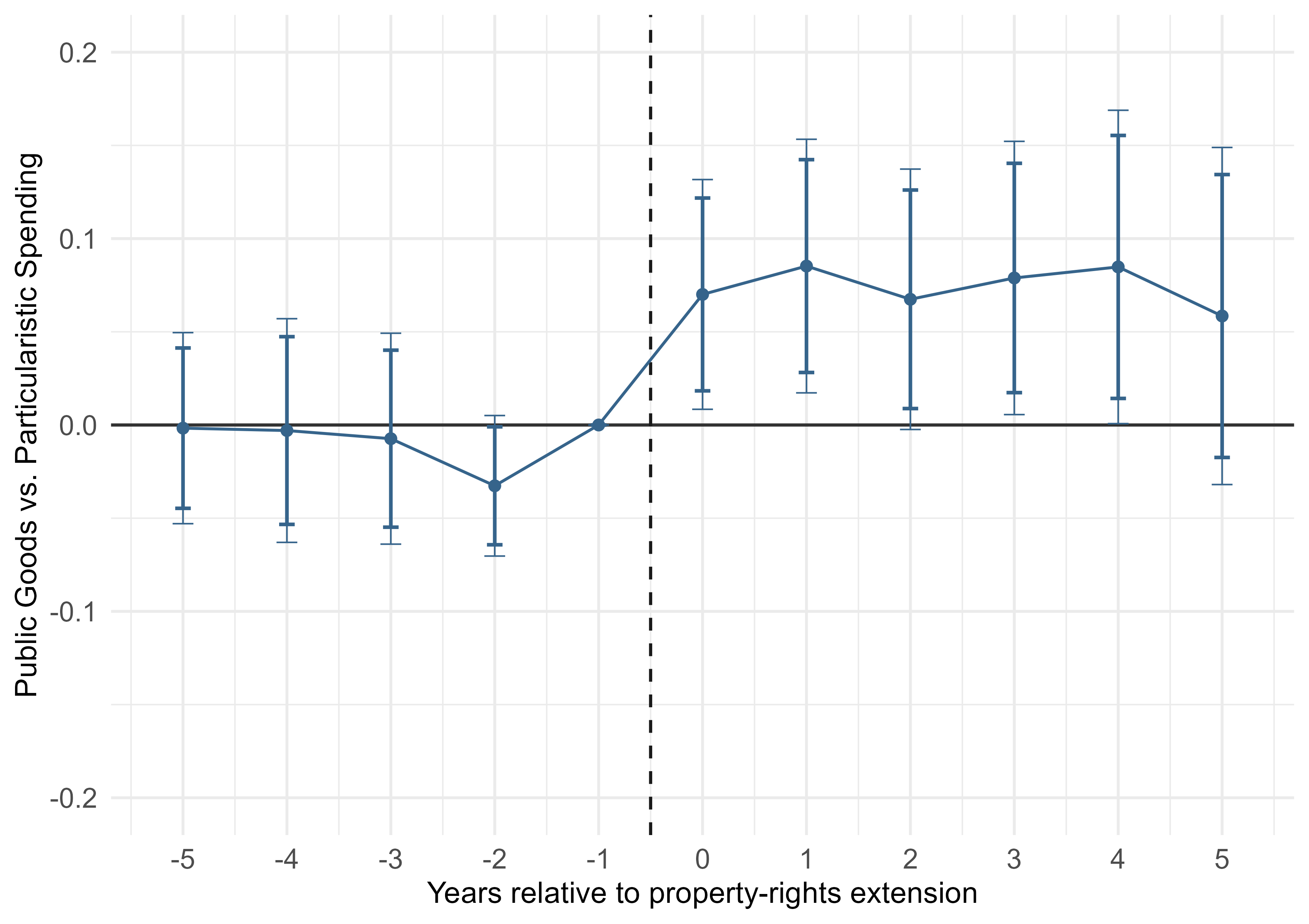}
    \end{subfigure}
    \vspace{1em}

\end{center}

\footnotesize{\emph{Note}: All panels use the baseline stacked difference-in-differences design where treated units are country-spells with a large decoupled property-rights extension (at least one SD above the mean year-on-year change), and the event window spans $\pm5$ years around the reform, normalised to zero at $t=-1$. Shaded bands show 90\% and 95\% cluster-robust confidence intervals (clustered on the country level). 
Panel (a) retains only the first qualifying event in each country. Panel (b) retains qualifying extensions only when there is no other large property-rights extension in the same country within $\pm10$ of the focal event. %Thus, the event windows in Panel (b) do not overlap within countries.
}
\end{figure}

%------------------------------- UNBUNDLED + SAME YEAR BUNDLED EXTENSIONS  
\begin{figure}[H]
\begin{center}
        \caption{Fiscal Outcomes around Unbundled and Bundled Extensions}
        \label{fig:unbundled_and_bundled}

    \begin{subfigure}[t]{0.48\linewidth}
        \centering
         \caption{Tax revenue}
        \includegraphics[width=\linewidth]{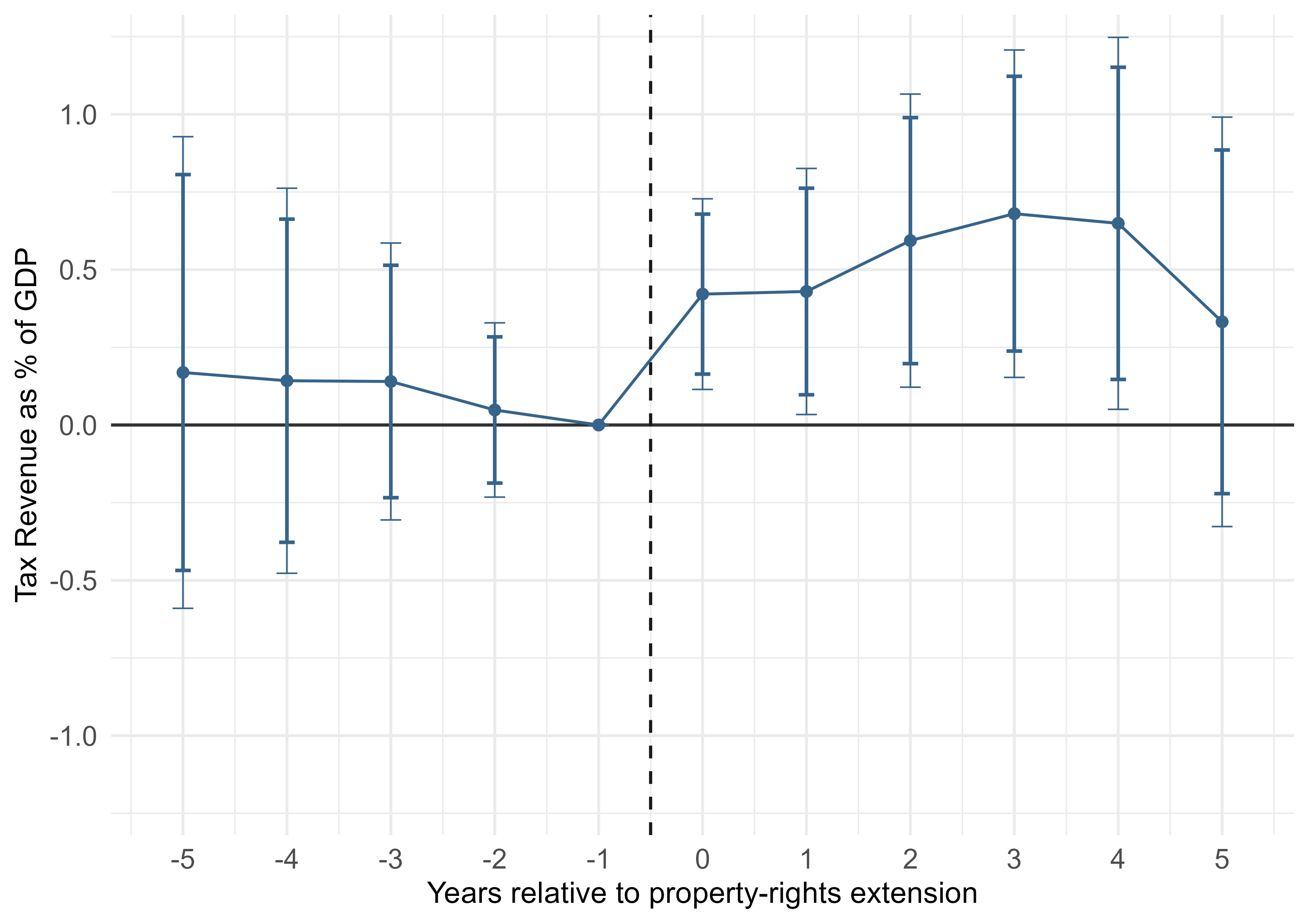}
    \end{subfigure}
    \hfill
    \begin{subfigure}[t]{0.48\linewidth}
        \vspace{0pt}
        \centering
        \caption{Public-goods spending}
        \includegraphics[width=\linewidth]{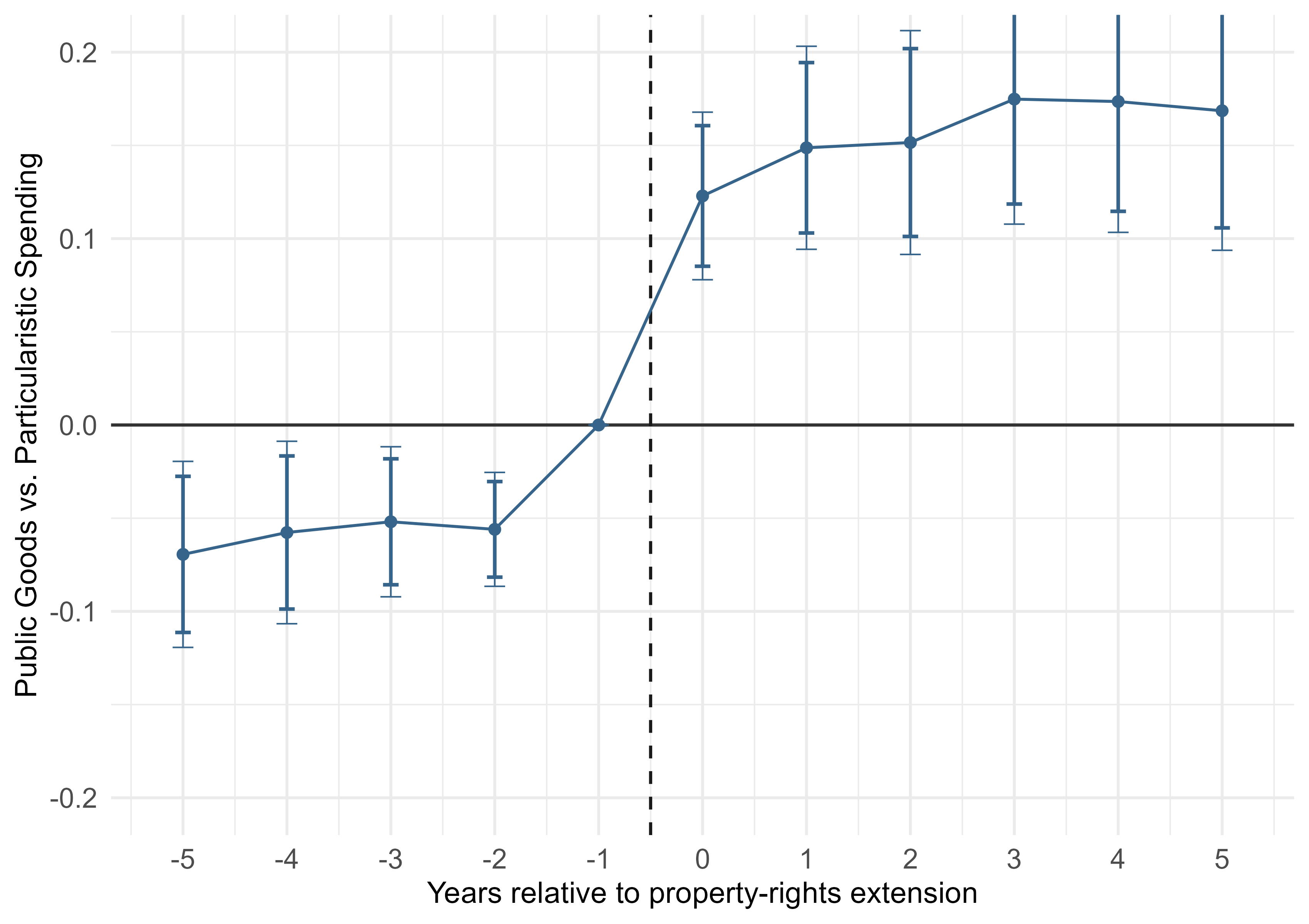}
    \end{subfigure}
    \vspace{1em}
\end{center}

\footnotesize{\emph{Note}: The figure plots the estimated coefficients $\hat{\beta}_k$ from equation~(\ref{eq:stacked}), tracing changes in tax revenue and public-goods-oriented spending around property-rights expansions relative to the corresponding changes among control countries. Treated events comprise unbundled property-rights extensions and bundled extensions, for which a large political-rights extension occurs in the same calendar year as the property-rights extensions. An extension is classified as `large' when the year-on-year change is at least one SD above the mean of the distribution of year-on-year changes in property rights. Control observations are country spells with neither a large property-rights nor a large political-rights extension within the corresponding $\pm5$-year window. 
% Treatment is identified as a large increase in the property rights index that coincided with a large extension in political-rights at the same year, where `large' refers to at least one SD above the mean of the distribution of year-on-year changes. Control units are country-spells with neither a large property-rights nor a large political-rights extension. 
Bands denote 90\% and 95\% confidence intervals (standard errors clustered by country).
}
\end{figure}

%\clearpage

%----------------------------------------------------------------------------------- 
% MWPA Occupation Event-Study Robustness

\begin{figure}[H]
    \caption{Women's economic rights and labour force participation (women aged 16--64)}
    \label{fig:MWPA_stacked_all}

    \begin{subfigure}[t]{0.48\textwidth}
        \centering
   \caption{State-level variation}
    \includegraphics[width=\textwidth]{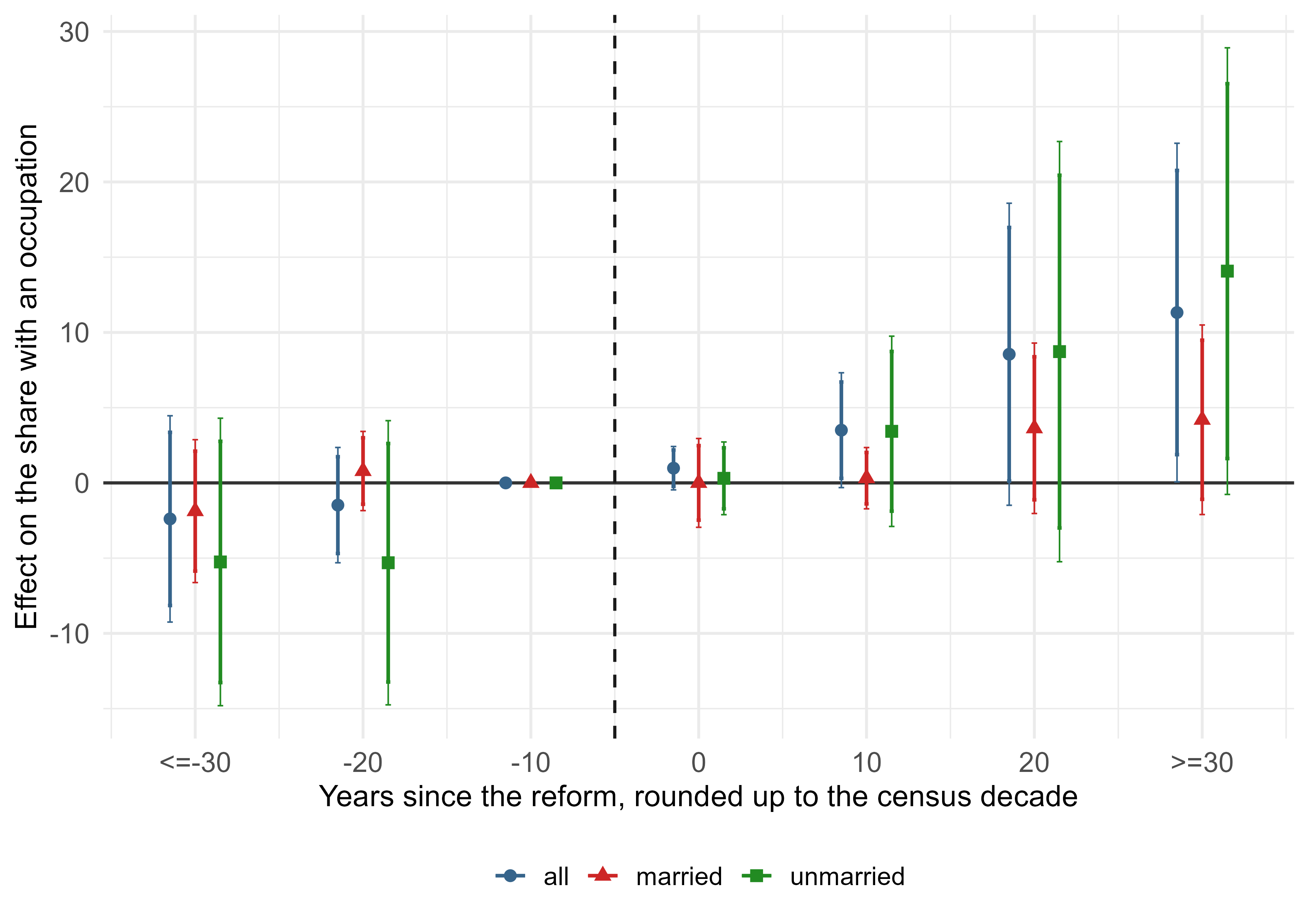}
    \end{subfigure}
    \hfill
    \begin{subfigure}[t]{0.48\textwidth}
        \centering
        \caption{County-border pair variation}
     \includegraphics[width=\textwidth]{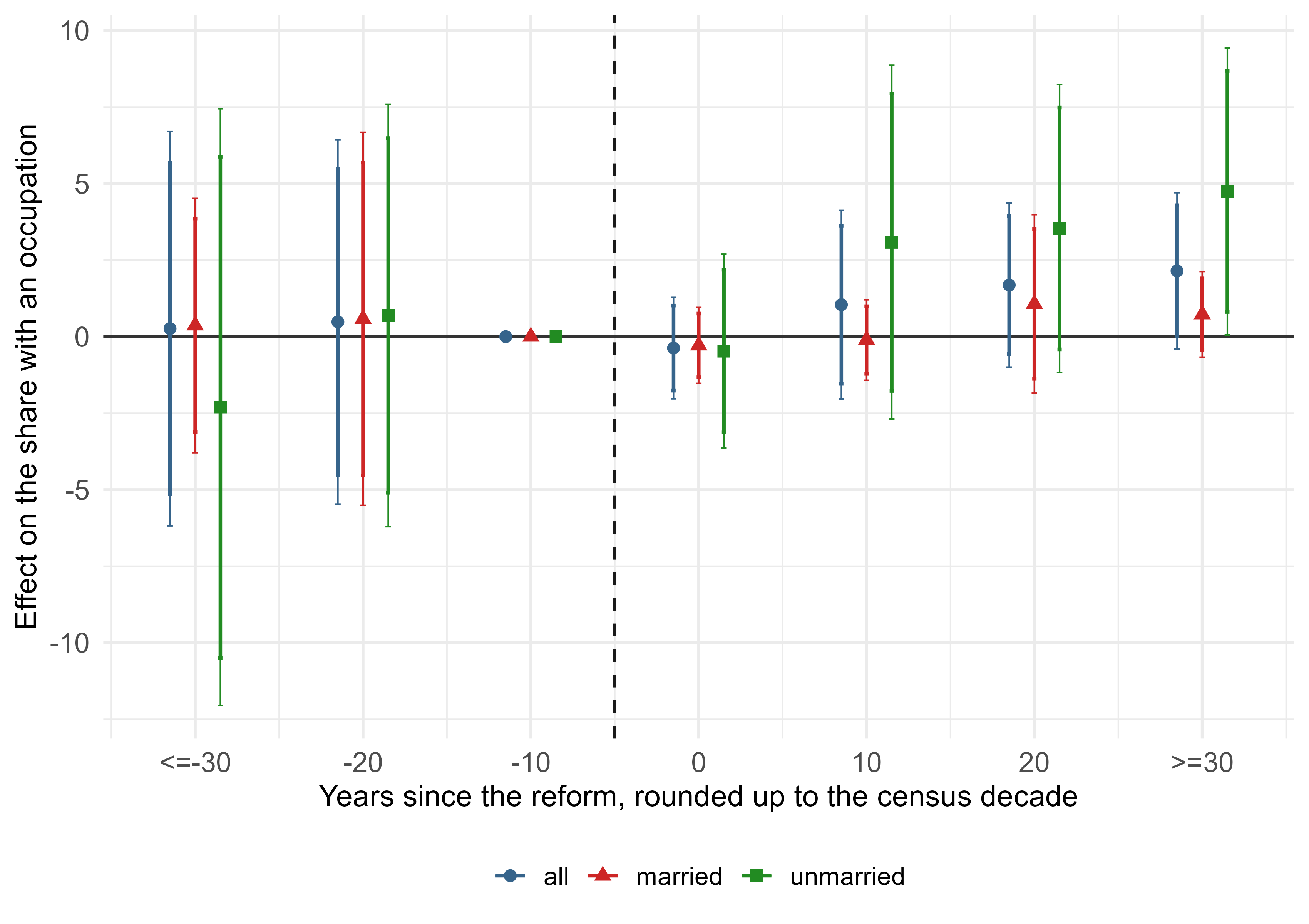}
    \end{subfigure}

    \vspace{0.5em}

\footnotesize{\textit{Notes:} The figure repeats the analysis of Figure \ref{fig:MWPA_stacked_young} for women aged 16--64. Panel (a) shows the stacked event-study estimates from estimating Equation \ref{eq:MWPA} using state-level variation, Panel (b) shows the stacked event-study estimates across county-border pairs. Specifications, weights and inference are as in Figure \ref{fig:MWPA_stacked_young}.}

\end{figure}

\clearpage

\section{Additional Tables}

\begin{table}[!ht]
\centering
\small
\caption{Property-Rights Extensions on Alternative Public-Goods Outcomes}
\label{tab_did_outcomes_stacked_uPR_NoLargePR_gg_i0_cp_c5_s1}
\setlength{\tabcolsep}{4pt}
\renewcommand{\arraystretch}{1.15}

\begin{tabularx}{\textwidth}{
@{}l*{4}{>{\centering\arraybackslash}X}@{}
}
\toprule
% &
% {\small\shortstack[c]{Public-goods\\spending}}
&
{\small\shortstack[c]{Access to\\Basic Education}}
&
{\small\shortstack[c]{Access to\\Basic Healthcare}}
&
{\small\shortstack[c]{Policy\\Universalism}}
&
{\small\shortstack[c]{Equal Distribution\\of Resources}}
\\
\midrule

Post $\times$ Treated
%& 0.080\textsuperscript{*}
& 0.171\textsuperscript{***}
& 0.125\textsuperscript{***}
& 0.112\textsuperscript{***}
& 0.024\textsuperscript{***}
\\

%& (0.041)
& (0.033)
& (0.031)
& (0.036)
& (0.006)
\\

\midrule

Observations
%& 426,824
& 389,284
& 389,284
& 389,284
& 389,284
\\

Events % table counts calculation updated on Sept 16 (so that it counts the number of events truly counting in the estimation. Previously, it was only all identified events, thus,  426 across all outcomes. B
%& 425
& 365
& 365
& 365
& 365
\\

Event Countries & 136 & 136 & 136 & 136 \\

Countries (clusters) %these are all contributing countries to the stacked DiD Design. out of them, 143 had a treatment. 
%& 175
& 175
& 175
& 175
& 175
\\

\bottomrule
\end{tabularx}

\vspace{0.2cm}

\begin{minipage}{0.98\textwidth}
\footnotesize
\emph{Note:}
Each column reports a separate stacked difference-in-differences regression.
% The reported coefficient is the interaction between Post, which denotes event years 0--5, and an indicator for the focal-event country-spell. Focal events are large property-rights extensions with n large political-rights extensions within $\pm$5 years.
The reported coefficient is Post $\times$ Reform, where Post denotes event years 0--5, and Reform equals one for the country-spell experiencing a large property-rights extension with no large political-rights extension within $\pm$5 years. 
Controls are country-spells with no large property-rights extension within $\pm$5 years of the focal event year. % ; no restriction on political-rights movements. 
Large changes are at least the mean plus one SD of the sample distribution of year-on-year changes in property rights. Political rights are measured by the combined political-rights index.
Specifications include cohort-by-country and cohort-by-year fixed effects. Standard errors are clustered by country.  %Òbservations' counts rows in the cohort-stacked estimation panel, so an original country-year may enter more than one cohort stack. `Events' counts qualifying focal events, while `Event Countries' refers to countries with at least one such event. `Countries (clusters)' includes all event and comparison countries contributing to the estimation. The equal-resource-distribution index includes public-goods orientation, policy universalism, education equality, and health equality. 
$^{*}p<0.10$, $^{**}p<0.05$, $^{***}p<0.01$.
\end{minipage}
\end{table}

\clearpage

%------------------------------- EVENT COUNTS TABLE

%This table has same configuration, except for the fact that the distribution of y-o-y changes excludes negative changes and so mean and SD change 

\begin{table}[!ht]
\centering
\small
\caption{Large Rights Extensions by Type and Era}
\label{tab:rights-expansion-counts-gg-1s-i0-cp-c5}
\begin{tabular}{lrr}
\toprule
Event Type & Events & Event Countries \\  % & Share of all PR events \\
\midrule
\multicolumn{3}{l}{\textit{Panel A: Full sample (1789--2024)}} \\
Unbundled property-rights extensions & 426 & 143 \\ % & 50.5\% \\
Bundled property + political-rights extensions (same year) & 127 & 88 \\ % & 15.1\% \\
%Bundled property + political-rights extensions (within +/- 5 years) & 417 & 139 & 49.5\% \\
% Nearby, not same year: 290 --> in total 843
%Political-rights-only extensions & 405 & 141 &  \\
\midrule
\multicolumn{3}{l}{\textit{Panel B: Pre-1945 (1789--1944)}} \\
Unbundled property-rights extensions & 117 & 58 \\ % & 77.5\% \\
Bundled property + political-rights extensions (same year) & 9 & 7 \\ % & 6.0\% \\
%Bundled property + political-rights extensions (within +/- 5 years) & 34 & 27 & 22.5\% \\
%Political-rights-only extensions & 120 & 55 &  \\
\midrule
\multicolumn{3}{l}{\textit{Panel C: Post-1945 (1945--2024)}} \\
Unbundled property-rights extensions & 309 & 126 \\%  & 44.7\% \\
Bundled property + political-rights extensions (same year) & 118 & 83 \\ % & 17.1\% \\
%Bundled property + political-rights extensions (within +/- 5 years) & 383 & 130 & 55.3\% \\
%Political-rights-only extensions & 285 & 118 &  \\
\bottomrule
\end{tabular}

\begin{minipage}{0.98\textwidth}\footnotesize
\emph{Note:} Each large rights extension is classified by the V-Dem property-rights index and the combined political-rights measure. A change is ‘large’ if it is at least one SD above the mean of the distribution of year-on-year changes.
Unbundled = large property-rights extension with no large political-rights extension within $\pm$5 years. Bundled = large property-rights extension accompanied by a large political-rights extension in the focal year. 
% Bundled within-window requires a large political-rights expansion within $\pm$5 years, including the same-year cases. Political-rights-only is the symmetric political event with no observed large property-rights expansion in that window. 
`Events' counts country-years, and `Event Countries' counts distinct countries with at least one such event. Panel A pools all sample years, while Panels B and C partition the sample at 1945 into the pre-war ($<1945$) and post-war ($\geq 1945$) periods, respectively.
\end{minipage}
\end{table}

\clearpage

%------------------------------- CASE STUDIES

%\newpage
\begin{landscape}
\begin{table}[p]
\centering
\vspace*{-0.6cm}
\fontsize{7.8}{8.4}\selectfont
\setlength{\tabcolsep}{2pt}
\renewcommand{\arraystretch}{0.93}
\makebox[\linewidth][l]{\hspace*{-0cm}%
\begin{threeparttable}
\caption{Failed attempts to introduce women's parliamentary suffrage in the House of Commons before 1918}
\label{tab:commons-womens-suffrage-attempts}
\begin{tabular}{L{0.75cm} L{5.65cm} L{7.15cm} L{2.95cm} L{2.55cm} C{1.65cm}}
\toprule
\multicolumn{1}{C{0.75cm}}{Year} &
\multicolumn{1}{C{5.65cm}}{Bill / proposal} &
\multicolumn{1}{C{7.15cm}}{What it proposed} &
\multicolumn{1}{C{2.95cm}}{Sponsor} &
\multicolumn{1}{C{2.55cm}}{Party} &
\multicolumn{1}{C{1.65cm}}{Yes votes} \\
\midrule
1867 & Amendment to the Representation of the People Bill & Replace ``man'' with ``person'' so otherwise-qualified women could be parliamentary electors. & John Stuart Mill & Liberal & 73 \\
1870 & Women's Disabilities Bill / Bill to remove the Electoral Disabilities of Women & Parliamentary vote for women householders and property-qualified women on broadly the same property basis as men. & Jacob Bright & Liberal & \tabdash \\
1871 & Women's Suffrage Bill & Renewed Bright's bill for property-qualified women. & Jacob Bright & Liberal & 151 \\
1872 & Women's Disabilities Removal Bill & Parliamentary vote for women owners and occupiers of property; intended to enfranchise qualified women, not married women generally. & Jacob Bright & Liberal & 143 \\
1875 & Women's Disabilities Removal Bill & Removal of women's electoral disabilities, again framed around property-qualified women. & William Forsyth & Conservative & 152 \\
1876 & Women's Disabilities Removal Bill & Same general property-qualified women's parliamentary suffrage proposal. & William Forsyth & Conservative & 152 \\
1878 & Women's Disabilities Removal Bill & Parliamentary suffrage for qualified women. & Leonard Courtney & Liberal & 140 \\
1883 & Resolution: Parliamentary Franchise (Extension to Women) & Resolution that the parliamentary franchise should be extended to women with qualifications entitling men to vote and already voting locally; limited mainly to women ratepayers, especially spinsters and widows. & Hugh Mason & Liberal & 130 \\
1892 & Women's Suffrage Bill & Parliamentary suffrage bill based on municipal precedents; aimed at women householders / locally qualified women rather than adult suffrage. & Sir Albert Kaye Rollit & Conservative & 152 \\
1897 & Parliamentary Franchise (Extension to Women) Bill & Limited enfranchisement of qualified women; sponsor estimated about 500,000 women would be enfranchised. & Faithfull Begg & Conservative & 228 \\
1908 & Women's Enfranchisement Bill & Removal of the disability attaching to women at parliamentary elections; presented as a sex-disqualification-removal bill. & William Stanger & Liberal & 271 \\
1910 & Parliamentary Franchise (Women) Bill / first Conciliation Bill & Limited women's parliamentary suffrage, mainly for women householders; drafted by the all-party Conciliation Committee. & David Shackleton & Labour & 299 \\
1911 & Women's Enfranchisement Bill / second Conciliation Bill & Similar limited women's suffrage bill, with title altered to allow amendment and the \pounds 10 qualification removed. & Sir George Kemp & Liberal & 255 \\
1912 & Parliamentary Franchise (Women) Bill / third Conciliation Bill & Renewed limited parliamentary women's suffrage proposal, essentially the previous Conciliation Bill. & James Tynte Agg-Gardner & Conservative & 208 \\
1913 & Women's suffrage amendments to the government Franchise and Registration Bill & Proposed amendment route to include women in the government's franchise bill; Speaker Lowther ruled that such amendments would fundamentally alter the bill and create a new bill. & Group of pro-suffrage MPs & Liberal-led, cross-party support & \tabdash \\
1913 & Representation of the People (Women) Bill & Private Member's bill introduced after the failed amendment route; followed the Speaker's ruling on the 1913 Franchise Bill. & William Dickinson & Liberal & \tabdash \\
\bottomrule
\end{tabular}
\begin{tablenotes}[flushleft]
\fontsize{7.3}{7.8}\selectfont
\item \textit{Note:} Commons-only chronology of formal amendments, resolutions, and bills for parliamentary women's suffrage before the 1918 Act. Local-government measures are excluded. Yes votes refer to the principal pro-suffrage Commons division where identifiable; some entries passed second reading without a simple final division figure. All attempts failed.
\item \textit{Source:} Compiled from Hansard/parliamentary debates.
\end{tablenotes}
\end{threeparttable}%
}
\end{table}
\end{landscape}

\newpage
{
\newcommand{\rightsheader}{%
\toprule
\multicolumn{1}{C{0.85cm}}{Year} &
\multicolumn{1}{C{4.55cm}}{Bill} &
\multicolumn{1}{C{4.55cm}}{National political rights} &
\multicolumn{2}{C{9.10cm}}{Local political rights} &
\multicolumn{1}{C{4.55cm}}{Economic rights} \\
\cmidrule(lr){4-5}
& & &
\multicolumn{1}{C{4.55cm}}{Suffrage} &
\multicolumn{1}{C{4.55cm}}{Eligibility to serve} &
\\
\midrule
}

% Local compact format for this table only
\newcommand{\compacttableformat}{%
  \fontsize{8.5}{9.2}\selectfont
  \setlength{\tabcolsep}{2.6pt}%
  \renewcommand{\arraystretch}{1.00}%
}

% Local page style: moves page number 0.5cm to the left
\makeatletter
\newcommand{\ps@tablandscape}{%
  \renewcommand{\@oddhead}{}%
  \renewcommand{\@evenhead}{}%
  \renewcommand{\@oddfoot}{\hfil\hspace*{-0.5cm}\thepage\hfil}%
  \renewcommand{\@evenfoot}{\hfil\hspace*{-0.5cm}\thepage\hfil}%
}
\makeatother

\begin{landscape}

\begin{table}[p]
\thispagestyle{tablandscape}
\vspace*{-1cm}
\centering
\compacttableformat
\makebox[\linewidth][l]{\hspace*{-1cm}%
\begin{threeparttable}
\caption{English reforms related to women's political and economic rights, 1800--1928}
\label{tab:womens-rights-england}
\begin{tabular}{L{0.85cm} L{4.55cm} L{4.55cm} L{4.55cm} L{4.55cm} L{4.55cm}}
\rightsheader
1832 & Representation of the People Act 1832 / First Reform Act (2 \& 3 Will. IV c.45) & Formally excluded women from the parliamentary franchise by defining voters as ``male persons''. Before 1832, occasional women had voted where the franchise was property-based, but the Act closed this route. & \tabdash & \tabdash & \tabdash \\
1835 & Municipal Corporations Act 1835 (5 \& 6 Will. IV c.76) & \tabdash & Reformed municipal corporations and created elected town councils; the municipal electorate was closed to women. & Did not make women eligible as municipal councillors. & \tabdash \\
1867 & Representation of the People Act 1867 / Second Reform Act (30 \& 31 Vict. c.102) & Expanded the male parliamentary franchise only. & \tabdash & \tabdash & \tabdash \\
1869 & Municipal Corporation (Elections) Act 1869 / Municipal Franchise Act (32 \& 33 Vict. c.55) & \tabdash & Opened the municipal vote to women ratepayers. The Act provided that masculine words should include females. & Did not make women eligible as municipal councillors. & \tabdash \\
1870 & Elementary Education Act 1870 / Forster Act (33 \& 34 Vict. c.75) & \tabdash & Created elected school boards in England and Wales. Women could vote in school-board elections if qualified under the 1869 Act. & Women could stand for and serve on school boards. & \tabdash \\
1870 & Married Women's Property Act 1870 (33 \& 34 Vict. c.93) & \tabdash & \tabdash & \tabdash & Protected married women's earnings and some inherited property as separate property. It did not create full contractual or property equality. \\
1882 & Married Women's Property Act 1882 (45 \& 46 Vict. c.75) & \tabdash & \tabdash & \tabdash & A married woman could acquire, hold, and dispose of real and personal property as separate property, contract, sue, and be sued as if she were a \emph{feme sole}. \\
1884 & Representation of the People Act 1884 / Third Reform Act (48 \& 49 Vict. c.3) & Expanded the male parliamentary franchise; women remained excluded nationally. & \tabdash & \tabdash & \tabdash \\
\bottomrule
\end{tabular}
\begin{tablenotes}[flushleft]
\fontsize{8}{8.6}\selectfont
\item \textit{Continued on next page.}
\end{tablenotes}
\end{threeparttable}%
}
\end{table}

\clearpage

\begin{table}[p]
\thispagestyle{tablandscape}
\vspace*{-1cm}
\centering
\compacttableformat
\makebox[\linewidth][l]{\hspace*{-1cm}%
\begin{threeparttable}
\begin{tabular}{L{0.85cm} L{4.55cm} L{4.55cm} L{4.55cm} L{4.55cm} L{4.55cm}}
\toprule
1888 & Local Government Act 1888 (51 \& 52 Vict. c.41) & \tabdash & Women who qualified as local electors could vote for county councillors. & Did not make women eligible as county councillors. & \tabdash \\
1894 & Local Government Act 1894 (56 \& 57 Vict. c.73) & \tabdash & Created parish councils and reformed district councils and poor-law guardians. Women, including married women, property owners/local electors could vote in local elections. & Women could serve as parish councillors, district councillors, and poor-law guardians; sex and marriage were not to disqualify where otherwise qualified. & \tabdash \\
1902 & Education Act 1902 / Balfour Act (2 Edw. VII c.42) & \tabdash & Abolished elected school boards and transferred education to county and county-borough councils as Local Education Authorities; this removed a direct electoral route into education governance for women. & Women could still be appointed to education committees or bodies of managers; sex or marriage did not disqualify them from these roles. & \tabdash \\
1907 & Qualification of Women (County and Borough Councils) Act 1907 (7 Edw. VII c.33) & \tabdash & No new franchise. & Removed remaining doubts over women sitting on county and borough councils. & \tabdash \\
1918 & Representation of the People Act 1918 (7 \& 8 Geo. V c.64) & Women gained the parliamentary vote if aged 30+, not legally incapacitated, and locally qualified through occupation/property or married to a locally qualified husband. & Women could be local-government electors where they would have qualified if male; wives of qualified men could also be registered if aged 30+. & No parliamentary eligibility in this Act; local eligibility had already been substantially addressed by earlier statutes. & \tabdash \\
1918 & Parliament (Qualification of Women) Act 1918 (8 \& 9 Geo. V c.47) & Women became eligible to be elected, sit, and vote as MPs. Eligibility to stand was not limited to women aged 30+. & \tabdash & \tabdash & \tabdash \\
1919 & Sex Disqualification (Removal) Act 1919 (9 \& 10 Geo. V c.71) & \tabdash & \tabdash & Sex or marriage could no longer disqualify a person from exercising a public function or holding civil/judicial office. & Removed sex/marriage disqualification from civil professions, public office, incorporated societies, and jury service. \\
1928 & Representation of the People (Equal Franchise) Act 1928 (18 \& 19 Geo. V c.12) & Equalised the parliamentary franchise: women could vote on the same age terms as men, i.e. from age 21. & Assimilated the franchises for men and women for both parliamentary and local-government elections, with effect through the 1929 register. & No separate office-holding reform; eligibility had already been addressed by 1907, 1918, and 1919 measures. & \tabdash \\
\bottomrule
\end{tabular}
\begin{tablenotes}[flushleft]
\fontsize{8}{8.6}\selectfont
\item \textit{Note:} The table focuses on England and Wales unless the Act itself is UK-wide or otherwise noted.
\item \textit{Sources:} Primary legislation and official references: legislation.gov.uk; UK Parliament Living Heritage and Parliamentary Archives; Hansard. Secondary orientation: \cite{Holcombe1983WivesProperty, Hollis1987LadiesElect, Shanley1989FeminismMarriageLaw, Pugh2000MarchWomen}.
\end{tablenotes}
\end{threeparttable}%
}
\end{table}

\end{landscape}
}

\end{document}